\pdfoutput=1
\documentclass[longauth]{aa}
\usepackage{natbib,twoopt}
\usepackage{wasysym}
\usepackage[breaklinks=true]{hyperref}
\usepackage{mathtools}
\DeclarePairedDelimiter{\abs}{\lvert}{\rvert}
\usepackage{booktabs}
\usepackage[switch,columnwise]{}
\usepackage{graphicx}
\usepackage{txfonts}
\usepackage{listings}
\usepackage{subcaption}
\usepackage{caption}
\usepackage{placeins}

\bibpunct{(}{)}{;}{a}{}{,}           
\makeatletter
\newcommandtwoopt{\citeads}[3][][]{\href{http://adsabs.harvard.edu/abs/#3}
  {\def\hyper@linkstart##1##2{}
    \let\hyper@linkend\@empty\citealp[#1][#2]{#3}}}
\newcommandtwoopt{\citepads}[3][][]{\href{http://adsabs.harvard.edu/abs/#3}
  {\def\hyper@linkstart##1##2{}
    \let\hyper@linkend\@empty\citep[#1][#2]{#3}}}
\newcommandtwoopt{\citetads}[3][][]{\href{http://adsabs.harvard.edu/abs/#3}
  {\def\hyper@linkstart##1##2{}
    \let\hyper@linkend\@empty\citet[#1][#2]{#3}}}
\newcommandtwoopt{\citeyearads}[3][][]
{\href{http://adsabs.harvard.edu/abs/#3}
  {\def\hyper@linkstart##1##2{}
    \let\hyper@linkend\@empty\citeyear[#1][#2]{#3}}}
\renewcommand*\aa@pageof{, page \thepage{} of \pageref*{LastPage}}
\makeatother
\hypersetup{colorlinks=true,linkcolor=blue,citecolor=blue,urlcolor=blue}

\providecommand{\orcit}[1]{\protect\href{https://orcid.org/#1}{\protect\includegraphics[width=8pt]{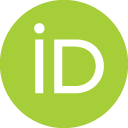}}}

\providecommand{\teff}{\ensuremath{T{\mathrm{_{eff}}}}\xspace} 

\providecommand{\logg}{\ensuremath{\log\,g}\xspace}

\providecommand{\bpminrp}{\ensuremath{G_\mathrm{BP}-G_\mathrm{RP}}\xspace}

\providecommand{\gmag}{\ensuremath{G}}

\providecommand\gmag{\ensuremath{G}}

\providecommand{\parallax}{\ensuremath{\varpi}}

\providecommand{\mas}{\ensuremath{\,\mathrm{mas}}\xspace}

\providecommand{\degree}{\ensuremath{^\circ}}

\providecommand\linabridged{3889\xspace} 
\providecommand\linfull{251\xspace}
\providecommand\ldrfour{11\xspace} 
\providecommand\ldrthree{3\xspace}
\providecommand\ldrnopi{61\xspace} 
\providecommand\ldrmultiid{30\xspace} 
\providecommand\lextra{326\xspace} 
\providecommand\ltotal{4215\xspace} 
\providecommand\NGUCDS{866\xspace} 
\providecommand\nbinary{426,179\xspace} 
\providecommand\nhigher{240,818\xspace}

\providecommand{\modulename}[1]{#1\xspace}

\providecommand{\gspphot}{\modulename{GSP-Phot}}

\providecommand{\gspspec}{\modulename{GSP-Spec}}

\providecommand{\espcs}{\modulename{ESP-CS}}
\providecommand{\espucd}{\modulename{ESP-UCD}}

\providecommand\gaia{\textit{Gaia}\xspace}

\providecommand\gdrthree{\textit{Gaia}~DR3\xspace}
\providecommand\gdrfour{\textit{Gaia}~DR4\xspace}
\providecommand\gdr[1]{\textit{Gaia}~DR#1\xspace}

\providecommand{\linktodoc}{https://gea.esac.esa.int/archive/documentation/GDR4}

\providecommand{\linktogstable}{\href{\linktodoc/Gaia_archive/chap_datamodel/sec_dm_main_source_catalogue/ssec_dm_gaia_source.html}{\fieldName{gaia_source}\xspace\xspace}}
\providecommand{\linktogspar}[1]{\href{\linktodoc/Gaia_archive/chap_datamodel/sec_dm_main_source_catalogue/ssec_dm_gaia_source.html/\#gaia_source-#1}{\fieldName{#1}\xspace}}
\providecommand{\linktospurioussignaltable}{\href{\linktodoc/Gaia_archive/chap_datamodel/sec_dm_main_source_catalogue/ssec_dm_spurious_ssignal.html}{\fieldName{spurious_signal}\xspace\xspace}}
\providecommand{\linktospurioussignalpar}[1]{\href{\linktodoc/Gaia_archive/chap_datamodel/sec_dm_main_source_catalogue/ssec_dm_spurious_signal.html/\#spurious_signal-#1}{\fieldName{#1}\xspace}}

\providecommand{\linktoallsourceastrometrytable}{\href{\linktodoc/Gaia_archive/chap_datamodel/sec_dm_all--source_catalogues/ssec_dm_all_source_astrometry.html}{\fieldName{all_source_astrometry}}}

\providecommand{\linktoallsourceastrometrypar}[1]{\href{\linktodoc/Gaia_archive/chap_datamodel/sec_dm_all--source_catalogues/ssec_dm_all_source_astrometry.html/\#all_source_astrometry-#1}{\fieldName{#1}\xspace}}

\providecommand{\linktoepochastrometrytable}{\href{\linktodoc/Gaia_archive/chap_datamodel/sec_dm_astrometry/ssec_dm_epoch_astrometry.html}{\fieldName{epoch_astrometry}\xspace\xspace}}
\providecommand{\linktoepochastrometrypar}[1]{\href{\linktodoc/Gaia_archive/chap_datamodel/sec_dm_astrometry/ssec_dm_epoch_astrometry.html/\#epoch_astrometry-#1}{\fieldName{#1}\xspace}}
 
\providecommand{\linktogsenvironmenttable}{\href{\linktodoc/Gaia_archive/chap_datamodel/sec_dm_source_environment/ssec_dm_gaia_source_environment.html}{\fieldName{gaia_source_environment}}}
\providecommand{\linktocrowdedfieldtable}{\href{\linktodoc/Gaia_archive/chap_datamodel/sec_dm_crowded_fields/ssec_dm_crowded_field_source.html}{\fieldName{crowded_field_source}}}

\providecommand{\linktogummwtable}{\href{\linktodoc/Gaia_archive/chap_datamodel/sec_dm_simulation/ssec_dm_gum_mw.html}{\fieldName{gum_mw}\xspace\xspace}}
\providecommand{\linktogssimtable}{\href{\linktodoc/Gaia_archive/chap_datamodel/sec_dm_simulation/ssec_dm_gaia_source_simulation.html}{\fieldName{gaia_source_simulation}\xspace\xspace}}

\providecommand{\linktoapxptable}{\href{\linktodoc/Gaia_archive/chap_datamodel/sec_dm_astrophysical_parameters/ssec_dm_ap_xp.html}{\fieldName{ap_xp}\xspace\xspace}}
\providecommand{\linktoapxppar}[1]{\href{\linktodoc/Gaia_archive/chap_datamodel/sec_dm_astrophysical_parameters/ssec_dm_ap_xp.html\#ap_xp-#1}{\fieldName{#1}\xspace}}
\providecommand{\linktoaprvstable}{\href{\linktodoc/Gaia_archive/chap_datamodel/sec_dm_astrophysical_parameters/ssec_dm_ap_rvs.html}{\fieldName{ap_rvs}\xspace\xspace}}
\providecommand{\linktoaprvspar}[1]{\href{\linktodoc/Gaia_archive/chap_datamodel/sec_dm_astrophysical_parameters/ssec_dm_ap_rvs.html\#ap_rvs-#1}{\fieldName{#1}\xspace}}
\providecommand{\linktoapemissionpar}[1]{\href{\linktodoc/Gaia_archive/chap_datamodel/sec_dm_astrophysical_parameters/ssec_dm_ap_emission.html\#ap_emission-#1}{\fieldName{#1}\xspace}}

\providecommand{\linktodrthreeneightable}{\href{\linktodoc/Gaia_archive/chap_datamodel/sec_dm_cross_match/ssec_dm_dr3_neighbourhood.html}{\fieldName{dr3_neighbourhood}\xspace\xspace}}
\providecommand{\linktodrthreeneighpar}[1]{\href{\linktodoc/Gaia_archive/chap_datamodel/sec_dm_cross_match/ssec_dm_dr3_neighbourhood.html\#dr3_neighbourhood-#1}{\fieldName{#1}\xspace}}
\providecommand{\linktonssacceltable}{\href{\linktodoc/Gaia_archive/chap_datamodel/sec_dm_non--single_stars/ssec_dm_nss_acceleration_astro.html}{\fieldName{nss_acceleration_astro}\xspace\xspace}}
\providecommand{\linktonsstbotable}{\href{\linktodoc/Gaia_archive/chap_datamodel/sec_dm_non--single_stars/ssec_dm_nss_two_body_orbit.html}{\fieldName{nss_two_body_orbit}\xspace\xspace}}
\providecommand{\linktonssresolvedpairtable}{\href{\linktodoc/Gaia_archive/chap_datamodel/sec_dm_non--single_stars/ssec_dm_nss_resolved_pair.html}{\fieldName{nss_resolved_pair}\xspace\xspace}}
\providecommand{\linktonssresolvedpairsupptable}{\href{\linktodoc/Gaia_archive/chap_datamodel/sec_dm_non--single_stars/ssec_dm_nss_resolved_pair_supp.html}{\fieldName{nss_resolved_pair_supp}\xspace\xspace}}
\providecommand{\linktoopticalpairtable}{\href{\linktodoc/Gaia_archive/chap_datamodel/sec_dm_non--single_stars/ssec_dm_optical_pair.html}{\fieldName{optical_pair}\xspace\xspace}}
\providecommand{\linktonssmultiplicitytable}{\href{\linktodoc/Gaia_archive/chap_datamodel/sec_dm_non--single_stars/ssec_dm_nss_multiplicity.html}{\fieldName{nss_multiplicity}\xspace\xspace}}

\providecommand{\linktogbmstable}{\href{\linktodoc/Gaia_archive/chap_datamodel/sec_dm_performance_verification/ssec_dm_gbms.html}{\fieldName{gbms}\xspace\xspace}}
\providecommand{\linktogbmspar}[1]{\href{\linktodoc/Gaia_archive/chap_datamodel/sec_dm_performance_verification/ssec_dm_gbms.html\#gbms-#1.html}{\fieldName{#1}\xspace}}

\providecommand{\linktomultiplestable}{\href{\linktodoc/Gaia_archive/chap_datamodel/sec_dm_performance_verification/ssec_dm_gbms_multiples.html}{\fieldName{gbms_multiples}\xspace\xspace}}

\providecommand{\linktoselectionfunctiontable}{\href{\linktodoc/Gaia_archive/chap_datamodel/sec_dm_performance_verification/ssec_dm_gbms_selection_function.html}{\fieldName{gbms_selection_function}\xspace\xspace}}

\providecommand{\linktorotmodtable}{\href{\linktodoc/Gaia_archive/chap_datamodel/sec_dm_variability/ssec_dm_vari_rotation_modulation.html}{\fieldName{vari_rotation_modulation}\xspace\xspace}}
\providecommand{\linktorotmodpar}[1]{\href{\linktodoc/Gaia_archive/chap_datamodel/sec_dm_variability/ssec_dm_vari_rotation_modulation.html\#vari_rotation_modulation-#1.html}{\fieldName{#1}\xspace}}

\providecommand{\linktoflaringtable}{\href{\linktodoc/Gaia_archive/chap_datamodel/sec_dm_variability/ssec_dm_vari_flaring_star.html}{\fieldName{vari_flaring_star}\xspace\xspace}}
\providecommand{\linktoflaringpar}[1]{\href{\linktodoc/Gaia_archive/chap_datamodel/sec_dm_variability/ssec_dm_vari_flaring_star.html\#vari_flaring_star-#1.html}{\fieldName{#1}\xspace}}

\makeatletter
\DeclareRobustCommand*{\fieldName}[1]{%
  \begingroup\@fieldName\scantokens{\texttt{\small {#1}}\noexpand}\endgroup}
\begingroup\lccode`\~=`\_\relax
   \lowercase{\endgroup\def\@fieldName{\catcode`\_=\active \let~\_}}
\makeatother

\makeatletter
\renewcommand*\maketitle{
  \thispagestyle{firstpage}
\begingroup
    \if@wideboxfn
    \setlength\bibindent{1.4\parindent}
    \else
    \setlength\bibindent{\parindent}
    \fi
    \renewcommand*\thefootnote{\@fnsymbol\c@footnote}
    \renewcommand\@makefntext[1]{
    \ifaa@longfn\hsize\textwidth\fi
    \noindent
    \hb@xt@\bibindent{\hss\@makefnmark\enspace}##1}
  \ifaa@twocolumn
  \begingroup
    \begin{aa@strip}
          \aa@maketitle
    \end{aa@strip}
    \@thanks
  \endgroup
  \else
    \begingroup
      \let\thanks\footnote
      \aa@maketitle
    \endgroup
  \fi
\endgroup
  \setcounter{footnote}{0}
}
\makeatother

\usepackage[normalem]{ulem}

\begin{document}

\title{\gaia\ Data Release 4: The bottom of the main sequence}

\author{
{\it Gaia} Collaboration
\and L\,M.~Sarro\orcit{0000-0002-5622-5191}\inst{\ref{inst:0001}}\corrauth{lsb@dia.uned.es}
\and R.\,L.~Smart\orcit{0000-0002-4424-4766}\inst{\ref{inst:0002},\ref{inst:0003}}
\and A.~Mohandasan\orcit{0000-0001-5182-0330}\inst{\ref{inst:0004}}
\and A.\,C.~Lanzafame\orcit{0000-0002-2697-3607}\inst{\ref{inst:0005},\ref{inst:0006}}
\and U.~Abbas\orcit{0000-0002-5076-766X}\inst{\ref{inst:0002}}
\and C.\,A.\,L.~Bailer-Jones\inst{\ref{inst:0008}}
\and A.~Castro-Ginard\orcit{0000-0002-9419-3725}\inst{\ref{inst:0009},\ref{inst:0010},\ref{inst:0011}}
\and O.\,L.~Creevey\orcit{0000-0003-1853-6631}\inst{\ref{inst:0012}}
\and E.~Distefano\orcit{0000-0002-2448-2513}\inst{\ref{inst:0005}}
\and M.~Schultheis\orcit{0000-0002-6590-1657}\inst{\ref{inst:0012}}
\and C.~Reyl\'{e}\orcit{0000-0003-2258-2403}\inst{\ref{inst:0004}}
\and H.~C\'{a}novas\orcit{0000-0001-7668-8022}\inst{\ref{inst:0016}}
\and M.~Dirk\orcit{0009-0000-5181-7924}\inst{\ref{inst:0017},\ref{inst:0002}}
\and G.~Kordopatis\orcit{0000-0002-9035-3920}\inst{\ref{inst:0012}}
\and R.~Sordo\orcit{0000-0003-4979-0659}\inst{\ref{inst:0020}}
\and J.\,K.~Faherty\orcit{0000-0001-6251-0573}\inst{\ref{inst:0021}}
\and F.~Di Giacomo\orcit{0000-0002-9180-1019}\inst{\ref{inst:0020}}
\and B.~Holl\orcit{0000-0001-6220-3266}\inst{\ref{inst:0023},\ref{inst:0024}}
\and M.~Dal Ponte\orcit{0000-0003-1056-2747}\inst{\ref{inst:0020}}
\and S.~Baig\orcit{0009-0004-8992-680X}\inst{\ref{inst:0003}}
\and A.\,G.\,A.~Brown\orcit{0000-0002-7419-9679}\inst{\ref{inst:0027}}
\and A.~Vallenari\orcit{0000-0003-0014-519X}\inst{\ref{inst:0020}}
\and J.~Sahlmann\orcit{0000-0001-9525-3673}\inst{\ref{inst:0029}}
\and J.\,H.\,J.~de Bruijne\orcit{0000-0001-6459-8599}\inst{\ref{inst:0030}}
\and T.~Prusti\orcit{0000-0003-3120-7867}\inst{\ref{inst:0031},\ref{inst:0030}}
\and F.~Arenou\orcit{0000-0003-2837-3899}\inst{\ref{inst:0033},\ref{inst:0034}}
\and C.~Babusiaux\orcit{0000-0002-7631-348X}\inst{\ref{inst:0035}}
\and J.~Bakker\inst{\ref{inst:0029}}
\and A.~Barbier\orcit{0009-0004-0983-931X}\inst{\ref{inst:0037}}
\and M.~Biermann\orcit{0000-0002-5791-9056}\inst{\ref{inst:0038}}
\and C.~Ducourant\orcit{0000-0003-4843-8979}\inst{\ref{inst:0039}}
\and D.\,W.~Evans\orcit{0000-0002-6685-5998}\inst{\ref{inst:0040}}
\and L.~Eyer\orcit{0000-0002-0182-8040}\inst{\ref{inst:0023}}
\and C.~Jordi\orcit{0000-0001-5495-9602}\inst{\ref{inst:0010},\ref{inst:0011},\ref{inst:0044}}
\and S.\,A.~Klioner\orcit{0000-0003-4682-7831}\inst{\ref{inst:0045}}
\and U.~Lammers\orcit{0000-0001-8309-3801}\inst{\ref{inst:0029}}
\and L.~Lindegren\orcit{0000-0002-5443-3026}\inst{\ref{inst:0047}}
\and X.~Luri\orcit{0000-0001-5428-9397}\inst{\ref{inst:0010},\ref{inst:0009},\ref{inst:0011}}
\and F.~Mignard\orcit{0000-0002-9525-6505}\inst{\ref{inst:0012}}
\and S.~Randich\orcit{0000-0003-2438-0899}\inst{\ref{inst:0052}}
\and P.~Sartoretti\orcit{0000-0002-6574-7565}\inst{\ref{inst:0033},\ref{inst:0034}}
\and R.~Smiljanic\orcit{0000-0003-0942-7855}\inst{\ref{inst:0055}}
\and P.~Tanga\orcit{0000-0002-2718-997X}\inst{\ref{inst:0012},\ref{inst:0052}}
\and D.~Teyssier\orcit{0000-0002-6261-5292}\inst{\ref{inst:0029},\ref{inst:0016}}
\and N.\,A.~Walton\orcit{0000-0003-3983-8778}\inst{\ref{inst:0040}}
\and C.~Aerts\orcit{0000-0003-1822-7126}\inst{\ref{inst:0061},\ref{inst:0062},\ref{inst:0008}}
\and U.~Bastian\orcit{0000-0002-8667-1715}\inst{\ref{inst:0038}}
\and M.~Cropper\orcit{0000-0003-4571-9468}\inst{\ref{inst:0065}}
\and R.~Drimmel\orcit{0000-0002-1777-5502}\inst{\ref{inst:0002}}
\and A.~Hutton\inst{\ref{inst:0029}}
\and F.~Jansen\inst{\ref{inst:0068}}
\and D.~Katz\orcit{0000-0001-7986-3164}\inst{\ref{inst:0034}}
\and M.\,G.~Lattanzi\orcit{0000-0003-0429-7748}\inst{\ref{inst:0002},\ref{inst:0071}}
\and C.~Nicolas\inst{\ref{inst:0037}}
\and C.~Soubiran\orcit{0000-0003-3304-8134}\inst{\ref{inst:0039}}
\and F.~Th\'{e}venin\orcit{0000-0002-5032-2476}\inst{\ref{inst:0012}}
\and F.~van Leeuwen\orcit{0000-0003-1781-4441}\inst{\ref{inst:0040}}
\and R.~Andrae\orcit{0000-0001-8006-6365}\inst{\ref{inst:0008},\ref{inst:0077}}
\and M.~Audard\orcit{0000-0003-4721-034X}\inst{\ref{inst:0023}}
\and R.~Blomme\orcit{0000-0002-2526-346X}\inst{\ref{inst:0079}}
\and J.~Casta\~{n}eda\orcit{0000-0001-7820-946X}\inst{\ref{inst:0080},\ref{inst:0010},\ref{inst:0011}}
\and F.~De Angeli\orcit{0000-0003-1879-0488}\inst{\ref{inst:0040}}
\and C.~Fabricius\orcit{0000-0003-2639-1372}\inst{\ref{inst:0011},\ref{inst:0010},\ref{inst:0009}}
\and M.~Fouesneau\orcit{0000-0001-9256-5516}\inst{\ref{inst:0008}}
\and Y.~Fr\'{e}mat\orcit{0000-0002-4645-6017}\inst{\ref{inst:0079}}
\and L.~Galluccio\orcit{0000-0002-8541-0476}\inst{\ref{inst:0012},\ref{inst:0090}}
\and A.~Guerrier\orcit{0009-0009-8218-5670}\inst{\ref{inst:0037}}
\and U.~Heiter\orcit{0000-0001-6825-1066}\inst{\ref{inst:0092}}
\and E.~Masana\orcit{0000-0002-4819-329X}\inst{\ref{inst:0011},\ref{inst:0010},\ref{inst:0009}}
\and R.~Messineo\inst{\ref{inst:0096}}
\and K.~Nienartowicz\orcit{0000-0001-5415-0547}\inst{\ref{inst:0097},\ref{inst:0024}}
\and F.~Pailler\orcit{0000-0002-4834-481X}\inst{\ref{inst:0037}}
\and P.~Panuzzo\orcit{0000-0002-0016-8271}\inst{\ref{inst:0033},\ref{inst:0034}}
\and W.~Roux\orcit{0000-0002-7816-1950}\inst{\ref{inst:0037}}
\and G.\,M.~Seabroke\orcit{0000-0003-4072-9536}\inst{\ref{inst:0065}}
\and G.~Gracia-Abril\orcit{0009-0002-3537-2982}\inst{\ref{inst:0104},\ref{inst:0038}}
\and A.~Mora\inst{\ref{inst:0016}}
\and J.~Portell\orcit{0000-0002-8886-8925}\inst{\ref{inst:0080},\ref{inst:0010},\ref{inst:0011}}
\and M.~Altmann\orcit{0000-0002-0530-0913}\inst{\ref{inst:0038},\ref{inst:0111}}
\and K.~Benson\inst{\ref{inst:0065}}
\and J.~Berthier\orcit{0000-0003-1846-6485}\inst{\ref{inst:0111}}
\and P.\,W.~Burgess\orcit{0009-0002-6668-4559}\inst{\ref{inst:0040}}
\and D.~Busonero\orcit{0000-0002-3903-7076}\inst{\ref{inst:0002}}
\and G.~Busso\orcit{0000-0003-0937-9849}\inst{\ref{inst:0040}}
\and J.\,M.~Carrasco\orcit{0000-0002-3029-5853}\inst{\ref{inst:0009},\ref{inst:0010},\ref{inst:0011}}
\and B.~Carry\orcit{0000-0001-5242-3089}\inst{\ref{inst:0012}}
\and A.~Cellino\orcit{0000-0002-6645-334X}\inst{\ref{inst:0002}}
\and N.~Cheek\inst{\ref{inst:0122}}
\and G.~Clementini\orcit{0000-0001-9206-9723}\inst{\ref{inst:0123}}
\and Y.~Damerdji\orcit{0000-0002-3107-4024}\inst{\ref{inst:0124},\ref{inst:0125},\ref{inst:0126}}
\and M.~Davidson\orcit{0000-0001-9271-4411}\inst{\ref{inst:0127}}
\and P.~de Teodoro\inst{\ref{inst:0029}}
\and L.~Delchambre\orcit{0000-0003-2559-408X}\inst{\ref{inst:0125}}
\and A.~Dell'Oro\orcit{0000-0003-1561-9685}\inst{\ref{inst:0052}}
\and E.~Fraile Garcia\orcit{0000-0001-7742-9663}\inst{\ref{inst:0131}}
\and D.~Garabato\orcit{0000-0002-7133-6623}\inst{\ref{inst:0132},\ref{inst:0133}}
\and P.~Garc\'{i}a-Lario\orcit{0000-0003-4039-8212}\inst{\ref{inst:0029}}
\and N.~Garralda Torres\inst{\ref{inst:0135}}
\and P.~Gavras\orcit{0000-0002-4383-4836}\inst{\ref{inst:0131}}
\and R.~Haigron\inst{\ref{inst:0033},\ref{inst:0034}}
\and N.\,C.~Hambly\orcit{0000-0002-9901-9064}\inst{\ref{inst:0127}}
\and D.\,L.~Harrison\orcit{0000-0001-8687-6588}\inst{\ref{inst:0040}}
\and D.~Hatzidimitriou\orcit{0000-0002-5415-0464}\inst{\ref{inst:0141}}
\and J.~Hern\'{a}ndez\orcit{0000-0002-0361-4994}\inst{\ref{inst:0029}}
\and S.\,T.~Hodgkin\orcit{0000-0002-5470-3962}\inst{\ref{inst:0040}}
\and S.~Jamal\orcit{0000-0002-3929-6668}\inst{\ref{inst:0008}}
\and G.~Jevardat de Fombelle\orcit{0000-0001-6166-8221}\inst{\ref{inst:0023}}
\and S.~Jordan\orcit{0000-0001-6316-6831}\inst{\ref{inst:0038}}
\and A.~Krone-Martins\orcit{0000-0002-2308-6623}\inst{\ref{inst:0147},\ref{inst:0148}}
\and A.~Lobel\orcit{0000-0001-5030-019X}\inst{\ref{inst:0079}}
\and W.~L\"{o}ffler\orcit{0009-0003-1319-5601}\inst{\ref{inst:0038}}
\and A.~Lorca\orcit{0000-0002-7985-250X}\inst{\ref{inst:0151}}
\and O.~Marchal\orcit{0000-0001-7461-8928}\inst{\ref{inst:0152}}
\and P.\,M.~Marrese\orcit{0000-0002-8162-3810}\inst{\ref{inst:0090},\ref{inst:0154}}
\and A.~Moitinho\orcit{0000-0003-0822-5995}\inst{\ref{inst:0155},\ref{inst:0156}}
\and P.~Montegriffo\orcit{0000-0001-5013-5948}\inst{\ref{inst:0123}}
\and K.~Muinonen\orcit{0000-0001-8058-2642}\inst{\ref{inst:0158},\ref{inst:0159}}
\and M.~Nu\~{n}ez Campos\inst{\ref{inst:0151}}
\and I.~Oreshina-Slezak\inst{\ref{inst:0012}}
\and P.~Osborne\orcit{0000-0003-4482-3538}\inst{\ref{inst:0040}}
\and E.~Pancino\orcit{0000-0003-0788-5879}\inst{\ref{inst:0052}}
\and T.~Pauwels\inst{\ref{inst:0079}}
\and A.~Recio-Blanco\orcit{0000-0002-6550-7377}\inst{\ref{inst:0012}}
\and M.~Riello\orcit{0000-0002-3134-0935}\inst{\ref{inst:0040}}
\and A.\,C.~Robin\orcit{0000-0001-8654-9499}\inst{\ref{inst:0004}}
\and T.~Roegiers\orcit{0000-0002-1231-4440}\inst{\ref{inst:0168}}
\and C.~Siopis\orcit{0000-0002-6267-2924}\inst{\ref{inst:0169},\ref{inst:0170}}
\and M.~Smith\inst{\ref{inst:0065}}
\and A.~Sozzetti\orcit{0000-0002-7504-365X}\inst{\ref{inst:0002}}
\and E.~Utrilla\inst{\ref{inst:0173}}
\and K.~Weingrill\orcit{0000-0002-8163-2493}\inst{\ref{inst:0174}}
\and H.~Zhao\orcit{0000-0003-2645-6869}\inst{\ref{inst:0175}}
\and P.~\'{A}brah\'{a}m\orcit{0000-0001-6015-646X}\inst{\ref{inst:0176},\ref{inst:0177}}
\and A.~Abreu Aramburu\orcit{0000-0003-3959-0856}\inst{\ref{inst:0178}}
\and S.~Ahmed\orcit{0000-0001-8304-5586}\inst{\ref{inst:0040}}
\and V.\,S.~Akhmetov\orcit{0000-0001-8824-9385}\inst{\ref{inst:0002},\ref{inst:0181},\ref{inst:0182}}
\and B.~Alessi\orcit{0000-0003-3900-0254}\inst{\ref{inst:0155}}
\and D.~Almeida\orcit{0009-0007-7230-1434}\inst{\ref{inst:0155},\ref{inst:0156},\ref{inst:0186}}
\and G.~Altavilla\orcit{0000-0002-9934-1352}\inst{\ref{inst:0090},\ref{inst:0154}}
\and M.\,A.~\'{A}lvarez\orcit{0000-0002-6786-2620}\inst{\ref{inst:0132},\ref{inst:0133}}
\and F.~Anders\orcit{0000-0003-4524-9363}\inst{\ref{inst:0010},\ref{inst:0009},\ref{inst:0011}}
\and R.\,I.~Anderson\orcit{0000-0001-8089-4419}\inst{\ref{inst:0194}}
\and E.~Anglada Varela\orcit{0000-0001-7563-0689}\inst{\ref{inst:0151}}
\and T.~Antoja\orcit{0000-0003-2595-5148}\inst{\ref{inst:0010},\ref{inst:0009},\ref{inst:0011}}
\and D.~Baines\orcit{0000-0002-6923-3756}\inst{\ref{inst:0029}}
\and S.\,G.~Baker\orcit{0000-0002-6436-1257}\inst{\ref{inst:0065}}
\and L.~Balaguer-N\'{u}\~{n}ez\orcit{0000-0001-9789-7069}\inst{\ref{inst:0011},\ref{inst:0010},\ref{inst:0009}}
\and Z.~Balog\orcit{0000-0003-1748-2926}\inst{\ref{inst:0038}}
\and C.~Barache\inst{\ref{inst:0111}}
\and A.~Barbieri\orcit{0009-0004-8303-0076}\inst{\ref{inst:0206},\ref{inst:0020},\ref{inst:0023}}
\and M.\,A.~Barstow\orcit{0000-0002-7116-3259}\inst{\ref{inst:0209}}
\and S.~Bartolom\'{e}\orcit{0000-0002-6290-6030}\inst{\ref{inst:0080},\ref{inst:0010},\ref{inst:0011}}
\and D.~Bashi\orcit{0000-0002-9035-2645}\inst{\ref{inst:0213},\ref{inst:0214},\ref{inst:0040}}
\and J.\,-L.~Bassilana\inst{\ref{inst:0216}}
\and N.~Baudeau\orcit{0009-0002-9116-3296}\inst{\ref{inst:0217}}
\and U.~Becciani\orcit{0000-0002-4389-8688}\inst{\ref{inst:0005}}
\and M.~Bellazzini\orcit{0000-0001-8200-810X}\inst{\ref{inst:0123}}
\and W.~Beordo\orcit{0000-0002-5094-1306}\inst{\ref{inst:0002},\ref{inst:0221}}
\and M.~Bernet\orcit{0000-0001-7503-1010}\inst{\ref{inst:0010},\ref{inst:0009},\ref{inst:0011}}
\and C.~Bertolotto\inst{\ref{inst:0096}}
\and S.~Bertone\orcit{0000-0001-9885-8440}\inst{\ref{inst:0002},\ref{inst:0227}}
\and L.~Bianchi\orcit{0000-0002-7999-4372}\inst{\ref{inst:0228}}
\and A.~Binnenfeld\orcit{0000-0002-9319-3838}\inst{\ref{inst:0229}}
\and J.~Bland-Hawthorn\orcit{0000-0001-7516-4016}\inst{\ref{inst:0230}}
\and T.~Boch\orcit{0000-0001-5818-2781}\inst{\ref{inst:0152}}
\and C.~Boeche\inst{\ref{inst:0020}}
\and F.~Boix Duran\orcit{0009-0000-6092-1256}\inst{\ref{inst:0011},\ref{inst:0010},\ref{inst:0009}}
\and A.~Bombrun\inst{\ref{inst:0236}}
\and D.~Bossini\orcit{0000-0002-9480-8400}\inst{\ref{inst:0206},\ref{inst:0020}}
\and S.~Bouquillon\inst{\ref{inst:0111}}
\and J.~Braine\orcit{0000-0003-1740-1284}\inst{\ref{inst:0039}}
\and L.~Bramante\inst{\ref{inst:0096}}
\and E.~Breedt\orcit{0000-0001-6180-3438}\inst{\ref{inst:0040}}
\and N.~Brouillet\orcit{0000-0002-3274-7024}\inst{\ref{inst:0039}}
\and B.~Bucciarelli\orcit{0000-0002-5303-0268}\inst{\ref{inst:0002},\ref{inst:0221}}
\and A.\,G.~Butkevich\orcit{0000-0002-4098-3588}\inst{\ref{inst:0002}}
\and R.~Buzzi\orcit{0000-0001-9389-5701}\inst{\ref{inst:0002}}
\and I.~Caballero\orcit{0000-0001-7675-7956}\inst{\ref{inst:0248}}
\and D.~Cabezas\inst{\ref{inst:0122}}
\and E.~Caffau\orcit{0000-0001-6011-6134}\inst{\ref{inst:0034}}
\and R.~Cancelliere\orcit{0000-0002-9120-3799}\inst{\ref{inst:0251}}
\and T.~Cantat-Gaudin\orcit{0000-0001-8726-2588}\inst{\ref{inst:0008}}
\and C.~Cantero Mitjans\orcit{0000-0003-2073-782X}\inst{\ref{inst:0023}}
\and D.~Capilla Guilarte\inst{\ref{inst:0040}}
\and R.~Carballo\orcit{0000-0001-7412-2498}\inst{\ref{inst:0255}}
\and M.\,I.~Carnerero\orcit{0000-0001-5843-5515}\inst{\ref{inst:0002}}
\and L.~Casamiquela\orcit{0000-0001-5238-8674}\inst{\ref{inst:0034}}
\and A.\,R.~Casey\orcit{0000-0003-0174-0564}\inst{\ref{inst:0258},\ref{inst:0259}}
\and M.~Castellani\orcit{0000-0002-7650-7428}\inst{\ref{inst:0090}}
\and V.~Cesare\orcit{0000-0003-1119-4237}\inst{\ref{inst:0261}}
\and S.~Chamarthi\inst{\ref{inst:0040}}
\and P.~Charlot\orcit{0000-0002-9142-716X}\inst{\ref{inst:0039}}
\and C.~Chaudet\orcit{0000-0003-2535-0202}\inst{\ref{inst:0024}}
\and L.~Chemin\orcit{0000-0002-3834-7937}\inst{\ref{inst:0265},\ref{inst:0152}}
\and A.~Chiavassa\orcit{0000-0003-3891-7554}\inst{\ref{inst:0012}}
\and N.~Chornay\orcit{0000-0002-8767-3907}\inst{\ref{inst:0024}}
\and D.~Chosson\orcit{0009-0009-2092-5514}\inst{\ref{inst:0033},\ref{inst:0034}}
\and M.~Chritin\inst{\ref{inst:0023}}
\and W.\,J.~Cooper\orcit{0000-0003-3501-8967}\inst{\ref{inst:0003},\ref{inst:0002}}
\and T.~Cornez\inst{\ref{inst:0216}}
\and A.~Couanon\inst{\ref{inst:0216}}
\and S.~Cowell\inst{\ref{inst:0040}}
\and N.~Cristi-Cambiaso\orcit{0009-0005-2053-1671}\inst{\ref{inst:0012},\ref{inst:0278}}
\and M.~Crosta\orcit{0000-0003-4369-3786}\inst{\ref{inst:0002},\ref{inst:0280}}
\and C.~Crowley\orcit{0000-0002-9391-9360}\inst{\ref{inst:0281}}
\and M.~Cruz Reyes\orcit{0000-0003-2443-173X}\inst{\ref{inst:0282}}
\and C.~Dafonte\orcit{0000-0003-4693-7555}\inst{\ref{inst:0132},\ref{inst:0133}}
\and M.~David\orcit{0000-0002-4172-3112}\inst{\ref{inst:0285}}
\and P.~de Laverny\orcit{0000-0002-2817-4104}\inst{\ref{inst:0012}}
\and R.~De March\orcit{0000-0003-0567-842X}\inst{\ref{inst:0096}}
\and J.~De Ridder\orcit{0000-0001-6726-2863}\inst{\ref{inst:0061}}
\and G.~De Somma\orcit{0000-0002-5819-3461}\inst{\ref{inst:0289},\ref{inst:0290}}
\and R.~de Souza\orcit{0009-0007-7669-0254}\inst{\ref{inst:0291}}
\and A.~de Torres\inst{\ref{inst:0281}}
\and E.\,F.~del Peloso\inst{\ref{inst:0038}}
\and M.~Delbo\orcit{0000-0002-8963-2404}\inst{\ref{inst:0012}}
\and A.~Delgado\inst{\ref{inst:0131}}
\and J.\,-B.~Delisle\orcit{0000-0001-5844-9888}\inst{\ref{inst:0023}}
\and L.~Denglos\inst{\ref{inst:0037}}
\and T.\,E.~Dharmawardena\orcit{0000-0002-9583-5216}\inst{\ref{inst:0008},\ref{inst:0259},\ref{inst:0258}}
\and C.~Diener\inst{\ref{inst:0040},\ref{inst:0302}}
\and C.~Dolding\orcit{0009-0003-7199-6108}\inst{\ref{inst:0065}}
\and I.~Dolgakov\orcit{0009-0009-8144-3789}\inst{\ref{inst:0045}}
\and K.~Dsilva\orcit{0000-0002-1476-9772}\inst{\ref{inst:0169},\ref{inst:0170}}
\and K.~El-Badry\orcit{0000-0002-6871-1752}\inst{\ref{inst:0307},\ref{inst:0008}}
\and H.~Enke\orcit{0000-0002-2366-8316}\inst{\ref{inst:0174}}
\and J.\,J.~Escribano\inst{\ref{inst:0016}}
\and P.~Esquej\inst{\ref{inst:0131}}
\and M.~Fabrizio\orcit{0000-0001-5829-111X}\inst{\ref{inst:0090},\ref{inst:0154}}
\and S.~Faes\orcit{0009-0005-3013-7774}\inst{\ref{inst:0033}}
\and S.~Faigler\orcit{0000-0002-8368-5724}\inst{\ref{inst:0315}}
\and M.~Fatovi\'{c}\orcit{0000-0003-1911-4326}\inst{\ref{inst:0316},\ref{inst:0317},\ref{inst:0289}}
\and G.~Fedorets\orcit{0000-0002-8418-4809}\inst{\ref{inst:0319}}
\and A.~Fernandez Centeno\inst{\ref{inst:0122}}
\and J.~Fern\'{a}ndez-Hern\'{a}ndez\inst{\ref{inst:0131}}
\and P.~Fernique\orcit{0000-0002-3304-2923}\inst{\ref{inst:0152}}
\and A.~Fienga\orcit{0000-0002-4755-7637}\inst{\ref{inst:0323},\ref{inst:0324}}
\and F.~Figueras\orcit{0000-0002-3393-0007}\inst{\ref{inst:0010},\ref{inst:0009},\ref{inst:0011}}
\and L.~Filipello\orcit{0009-0004-1059-5316}\inst{\ref{inst:0002},\ref{inst:0221}}
\and C.~Fouron\inst{\ref{inst:0217}}
\and M.~Gai\orcit{0000-0001-9008-134X}\inst{\ref{inst:0002}}
\and N.~Gaillard\orcit{0009-0007-9914-4109}\inst{\ref{inst:0029},\ref{inst:0333}}
\and M.~Galinier\orcit{0000-0001-7920-0133}\inst{\ref{inst:0334}}
\and A.~Garcia-Serrano\orcit{0009-0001-7124-2766}\inst{\ref{inst:0011},\ref{inst:0010},\ref{inst:0009}}
\and A.~Garofalo\orcit{0000-0002-5907-0375}\inst{\ref{inst:0123}}
\and E.~Gerlach\orcit{0000-0002-9533-2168}\inst{\ref{inst:0045}}
\and R.~Geyer\orcit{0000-0001-6967-8707}\inst{\ref{inst:0045}}
\and P.~Giacobbe\orcit{0000-0001-7034-7024}\inst{\ref{inst:0002}}
\and G.~Gilmore\orcit{0000-0003-4632-0213}\inst{\ref{inst:0040},\ref{inst:0343}}
\and S.~Girona\orcit{0000-0002-1975-1918}\inst{\ref{inst:0344}}
\and G.~Giuffrida\orcit{0000-0002-8979-4614}\inst{\ref{inst:0090}}
\and A.~Gomboc\orcit{0000-0002-0908-914X}\inst{\ref{inst:0346}}
\and A.~Gomez\orcit{0000-0002-3796-3690}\inst{\ref{inst:0132}}
\and J.~Gonz\'{a}lez-N\'{u}\~{n}ez\orcit{0000-0001-5311-5555}\inst{\ref{inst:0122},\ref{inst:0349}}
\and E.~Gosset\inst{\ref{inst:0125}}
\and M.~Granvik\orcit{0000-0002-5624-1888}\inst{\ref{inst:0158},\ref{inst:0352}}
\and V.~Gregori Barrera\inst{\ref{inst:0011},\ref{inst:0010},\ref{inst:0009}}
\and B.~Grieger\orcit{0000-0002-9420-4295}\inst{\ref{inst:0151}}
\and R.~Guerra\orcit{0000-0002-9850-8982}\inst{\ref{inst:0029}}
\and R.~Guti\'{e}rrez-S\'{a}nchez\orcit{0009-0003-1500-4733}\inst{\ref{inst:0358}}
\and S.~Harnqvist\orcit{0000-0002-6315-5531}\inst{\ref{inst:0127}}
\and M.~Haywood\orcit{0000-0003-0434-0400}\inst{\ref{inst:0034}}
\and A.~Helmi\orcit{0000-0003-3937-7641}\inst{\ref{inst:0361}}
\and S.\,L.~Hidalgo\orcit{0000-0002-0002-9298}\inst{\ref{inst:0362},\ref{inst:0363}}
\and T.~Hilger\orcit{0000-0003-1646-0063}\inst{\ref{inst:0045}}
\and D.~Hobbs\orcit{0000-0002-2696-1366}\inst{\ref{inst:0047}}
\and C.~Hottier\orcit{0000-0002-3498-3944}\inst{\ref{inst:0033}}
\and H.\,E.~Huckle\inst{\ref{inst:0065}}
\and P.~Huijse\orcit{0000-0003-3541-1697}\inst{\ref{inst:0061},\ref{inst:0369}}
\and J.~Hurtado Moreno\inst{\ref{inst:0080},\ref{inst:0010},\ref{inst:0011}}
\and M.~Illingworth\inst{\ref{inst:0127}}
\and \'{O}.~Jim\'{e}nez-Arranz\orcit{0000-0001-7434-5165}\inst{\ref{inst:0047}}
\and A.~Jorissen\orcit{0000-0002-1883-4578}\inst{\ref{inst:0169},\ref{inst:0170}}
\and J.~Juaristi Campillo\inst{\ref{inst:0038}}
\and T.~Juhasz\inst{\ref{inst:0176}}
\and Z.~Kaczmarek\orcit{0009-0007-4089-5012}\inst{\ref{inst:0038}}
\and I.\,N.~Kallimanis\orcit{0009-0003-9842-7087}\inst{\ref{inst:0020},\ref{inst:0206}}
\and P.~Kervella\orcit{0000-0003-0626-1749}\inst{\ref{inst:0034},\ref{inst:0383}}
\and S.~Khanna\orcit{0000-0002-2604-4277}\inst{\ref{inst:0002}}
\and A.\,J.~Korn\orcit{0000-0002-3881-6756}\inst{\ref{inst:0092}}
\and \'{A}.~K\'{o}sp\'{a}l\orcit{0000-0001-7157-6275}\inst{\ref{inst:0176}}
\and Z.~Kostrzewa-Rutkowska\inst{\ref{inst:0027},\ref{inst:0135}}
\and K.~Kruszy\'{n}ska\orcit{0000-0002-2729-5369}\inst{\ref{inst:0389},\ref{inst:0390}}
\and V.~Lainey\orcit{0000-0003-1618-4281}\inst{\ref{inst:0111}}
\and S.~Lambert\orcit{0000-0001-6759-5502}\inst{\ref{inst:0392}}
\and A.\,F.~Lanza\orcit{0000-0001-5928-7251}\inst{\ref{inst:0005}}
\and C. F. P.~Laporte\inst{\ref{inst:0034},\ref{inst:0395}}
\and A.~Latorre\inst{\ref{inst:0010}}
\and J.\,-F.~Le Campion\inst{\ref{inst:0039}}
\and Y.~Lebreton\orcit{0000-0002-4834-2144}\inst{\ref{inst:0034},\ref{inst:0399}}
\and T.~Lebzelter\orcit{0000-0002-0702-7551}\inst{\ref{inst:0177}}
\and S.~Leccia\orcit{0000-0001-5685-6930}\inst{\ref{inst:0289}}
\and N.~Leclerc\orcit{0009-0001-5569-6098}\inst{\ref{inst:0033},\ref{inst:0034}}
\and I.~Lecoeur-Taibi\orcit{0000-0003-0029-8575}\inst{\ref{inst:0024}}
\and G.~Lecoutre\inst{\ref{inst:0004}}
\and S.~Liao\orcit{0000-0002-9346-0211}\inst{\ref{inst:0071},\ref{inst:0002},\ref{inst:0408}}
\and L.~Liberato\orcit{0000-0003-3433-6269}\inst{\ref{inst:0012}}
\and E.~Licata\orcit{0000-0002-5203-0135}\inst{\ref{inst:0002}}
\and T.\,A.~Lister\orcit{0000-0002-3818-7769}\inst{\ref{inst:0389}}
\and Z.~Liu\orcit{0009-0004-6815-5794}\inst{\ref{inst:0111}}
\and J.~L\'{o}pez-Miralles\orcit{0000-0002-6187-2713}\inst{\ref{inst:0248}}
\and C.~Loup\inst{\ref{inst:0152}}
\and M.~Madar\'{a}sz\orcit{0009-0005-4037-5506}\inst{\ref{inst:0176},\ref{inst:0416}}
\and L.~Mahy\orcit{0000-0003-0688-7987}\inst{\ref{inst:0079}}
\and K.~Makan\orcit{0000-0003-3157-1191}\inst{\ref{inst:0174}}
\and H.~Manche\inst{\ref{inst:0111}}
\and R.~Manick\orcit{0000-0001-7633-7038}\inst{\ref{inst:0033}}
\and R.\,G.~Mann\orcit{0000-0002-0194-325X}\inst{\ref{inst:0127}}
\and M.~Manteiga\orcit{0000-0002-7711-5581}\inst{\ref{inst:0132},\ref{inst:0133}}
\and C.\,P.~Marcellino\orcit{0009-0004-1508-1218}\inst{\ref{inst:0005}}
\and J.\,M.~Marchant\orcit{0000-0002-3678-3145}\inst{\ref{inst:0425}}
\and M.~Marconi\orcit{0000-0002-1330-2927}\inst{\ref{inst:0289}}
\and D.~Mar\'{i}n Pina\orcit{0000-0001-6482-1842}\inst{\ref{inst:0010},\ref{inst:0011},\ref{inst:0429}}
\and S.~Marinoni\orcit{0000-0001-7990-6849}\inst{\ref{inst:0090},\ref{inst:0154}}
\and D.\,J.~Marshall\orcit{0000-0003-3956-3524}\inst{\ref{inst:0432}}
\and J.~Mart\'{i}n Lozano\orcit{0009-0001-2435-6680}\inst{\ref{inst:0122}}
\and L.~Martin Polo\inst{\ref{inst:0122}}
\and J.\,M.~Mart\'{i}n-Fleitas\orcit{0000-0002-8594-569X}\inst{\ref{inst:0151}}
\and G.~Marton\orcit{0000-0002-1326-1686}\inst{\ref{inst:0176}}
\and C.~Mas\inst{\ref{inst:0023}}
\and D.~Mascarenhas\orcit{0000-0003-1574-4304}\inst{\ref{inst:0216}}
\and A.~Masip\orcit{0000-0003-1419-0020}\inst{\ref{inst:0080},\ref{inst:0010},\ref{inst:0011}}
\and S.~Massalkhi\orcit{0000-0002-7387-9787}\inst{\ref{inst:0442}}
\and T.~Mazeh\orcit{0000-0002-3569-3391}\inst{\ref{inst:0315}}
\and P.\,J.~McMillan\orcit{0000-0002-8861-2620}\inst{\ref{inst:0209}}
\and J.~Meichsner\orcit{0000-0002-9900-7864}\inst{\ref{inst:0045}}
\and J.~Merc\orcit{0000-0001-6355-2468}\inst{\ref{inst:0446},\ref{inst:0362}}
\and S.~Messina\orcit{0000-0002-2851-2468}\inst{\ref{inst:0005}}
\and Sz.~M\'{e}sz\'{a}ros\orcit{0000-0001-8237-5209}\inst{\ref{inst:0176},\ref{inst:0450}}
\and N.\,R.~Millar\inst{\ref{inst:0040}}
\and A.~Mints\orcit{0000-0002-8440-1455}\inst{\ref{inst:0174}}
\and D.~Mohamed\inst{\ref{inst:0453}}
\and D.~Molina\orcit{0000-0003-4814-0275}\inst{\ref{inst:0009},\ref{inst:0010},\ref{inst:0011}}
\and R.~Molinaro\orcit{0000-0003-3055-6002}\inst{\ref{inst:0289}}
\and L.~Moln\'{a}r\orcit{0000-0002-8159-1599}\inst{\ref{inst:0176},\ref{inst:0459}}
\and G.~Monari\orcit{0000-0002-6863-0661}\inst{\ref{inst:0152}}
\and M.~Mongui\'{o}\orcit{0000-0002-4519-6700}\inst{\ref{inst:0010},\ref{inst:0462}}
\and A.~Montero\inst{\ref{inst:0122}}
\and L.~Monti\orcit{0000-0002-2087-0535}\inst{\ref{inst:0123}}
\and S.~Moreira\orcit{0009-0008-5421-9979}\inst{\ref{inst:0155},\ref{inst:0156}}
\and D.~Morris\orcit{0000-0002-1952-6251}\inst{\ref{inst:0127}}
\and N.~Mowlavi\orcit{0000-0003-1578-6993}\inst{\ref{inst:0023}}
\and R.~Mudimadugula\inst{\ref{inst:0174}}
\and T.~Muraveva\orcit{0000-0002-0969-1915}\inst{\ref{inst:0123}}
\and C.~Murphy\inst{\ref{inst:0029}}
\and I.~Musella\orcit{0000-0001-5909-6615}\inst{\ref{inst:0289}}
\and Z.~Nagy\orcit{0000-0002-3632-1194}\inst{\ref{inst:0176}}
\and N.~Nardetto\orcit{0000-0002-7399-0231}\inst{\ref{inst:0012}}
\and C.~Navarrete\orcit{0000-0002-4777-9934}\inst{\ref{inst:0012},\ref{inst:0476}}
\and B.~O'Brien\orcit{0009-0004-2026-9952}\inst{\ref{inst:0127}}
\and A.~Ogden\inst{\ref{inst:0040}}
\and J.~Oliveira\inst{\ref{inst:0248}}
\and C.~Ordenovic\inst{\ref{inst:0012}}
\and O.~Orenstein\orcit{0009-0008-5052-6226}\inst{\ref{inst:0315},\ref{inst:0482}}
\and I.~Ortiz de Landaluce\orcit{0000-0003-4899-1184}\inst{\ref{inst:0016}}
\and C.~Pagani\orcit{0000-0001-5477-4720}\inst{\ref{inst:0209}}
\and I.~Pagano\orcit{0000-0001-9573-4928}\inst{\ref{inst:0005}}
\and J.~Palacios Calatayud\inst{\ref{inst:0122}}
\and L.~Palaversa\orcit{0000-0003-3710-0331}\inst{\ref{inst:0317}}
\and P.\,A.~Palicio\orcit{0000-0002-7432-8709}\inst{\ref{inst:0012},\ref{inst:0362},\ref{inst:0363}}
\and L.~Pallas-Quintela\orcit{0000-0001-9296-3100}\inst{\ref{inst:0132},\ref{inst:0133}}
\and M.~Pawlak\orcit{0000-0002-5632-9433}\inst{\ref{inst:0047}}
\and S.~Payne-Wardenaar\inst{\ref{inst:0038}}
\and S.~Pearson\inst{\ref{inst:0027}}
\and A.~Penttil\"{a}\orcit{0000-0001-7403-1721}\inst{\ref{inst:0158}}
\and X.~P\'{e}rez-Couto\orcit{0000-0001-5797-252X}\inst{\ref{inst:0132},\ref{inst:0133}}
\and S.~Perina\orcit{0000-0001-6189-3883}\inst{\ref{inst:0002}}
\and J.~Phillips\inst{\ref{inst:0040}}
\and M.~Pinamonti\orcit{0000-0002-4445-1845}\inst{\ref{inst:0002}}
\and F.\,-X.~Pineau\orcit{0000-0002-2335-4499}\inst{\ref{inst:0152}}
\and E.~Plachy\orcit{0000-0002-5481-3352}\inst{\ref{inst:0176}}
\and G.~Plum\inst{\ref{inst:0504}}
\and E.~Poggio\orcit{0000-0003-3793-8505}\inst{\ref{inst:0002}}
\and A.~Polidoro\inst{\ref{inst:0216}}
\and D.~Pourbaix$^\dagger$\orcit{0000-0002-3020-1837}\inst{\ref{inst:0169},\ref{inst:0508}}
\and A.~Pr\v{s}a\orcit{0000-0002-1913-0281}\inst{\ref{inst:0509}}
\and L.~Pulone\orcit{0000-0002-5285-998X}\inst{\ref{inst:0090}}
\and M.~Rainer\orcit{0000-0002-8786-2572}\inst{\ref{inst:0511}}
\and C.\,M.~Raiteri\orcit{0000-0003-1784-2784}\inst{\ref{inst:0002}}
\and P.~Ramos\orcit{0000-0002-5080-7027}\inst{\ref{inst:0513},\ref{inst:0010},\ref{inst:0011}}
\and M.~Ramos-Lerate\orcit{0009-0005-4677-8031}\inst{\ref{inst:0016}}
\and M.~Ratajczak\orcit{0000-0002-3218-2684}\inst{\ref{inst:0390}}
\and P.~Re Fiorentin\orcit{0000-0002-4995-0475}\inst{\ref{inst:0002}}
\and L.~Rimoldini\orcit{0000-0002-0306-585X}\inst{\ref{inst:0024}}
\and C.~Rios Diaz\inst{\ref{inst:0131}}
\and V.~Ripepi\orcit{0000-0003-1801-426X}\inst{\ref{inst:0289}}
\and A.~Riva\orcit{0000-0002-6928-8589}\inst{\ref{inst:0002}}
\and H.\,-W.~Rix\orcit{0000-0003-4996-9069}\inst{\ref{inst:0008}}
\and G.~Rixon\orcit{0000-0003-4399-6568}\inst{\ref{inst:0040}}
\and N.~Robichon\orcit{0000-0003-4545-7517}\inst{\ref{inst:0034}}
\and C.~Robin\inst{\ref{inst:0216}}
\and M.~Romero-G\'{o}mez\orcit{0000-0003-3936-1025}\inst{\ref{inst:0010},\ref{inst:0009},\ref{inst:0011}}
\and N.~Rowell\orcit{0000-0003-3809-1895}\inst{\ref{inst:0127}}
\and D.~Ruz Mieres\orcit{0000-0002-9455-157X}\inst{\ref{inst:0040}}
\and K.\,A.~Rybicki\orcit{0000-0002-9326-9329}\inst{\ref{inst:0390}}
\and G.~Sadowski\orcit{0000-0002-3411-1003}\inst{\ref{inst:0169},\ref{inst:0170}}
\and A.~S\'{a}ez N\'{u}\~{n}ez\orcit{0009-0001-6078-0868}\inst{\ref{inst:0011},\ref{inst:0010},\ref{inst:0009}}
\and A.~Sagrist\`{a} Sell\'{e}s\orcit{0000-0001-6191-2028}\inst{\ref{inst:0038}}
\and L.~Sairam\orcit{0000-0001-8102-3033}\inst{\ref{inst:0040}}
\and J.~Saiz Santos\inst{\ref{inst:0131}}
\and V.~Sanchez Gimenez\orcit{0000-0003-1797-3557}\inst{\ref{inst:0011},\ref{inst:0010},\ref{inst:0009}}
\and N.~Sanna\orcit{0000-0001-9275-9492}\inst{\ref{inst:0052}}
\and T.~Santana-Ros\orcit{0000-0002-0143-9440}\inst{\ref{inst:0545},\ref{inst:0010}}
\and M.~Sarasso\orcit{0000-0001-5121-0727}\inst{\ref{inst:0002}}
\and M.~Sch\"{o}lch\orcit{0009-0001-3227-2145}\inst{\ref{inst:0010},\ref{inst:0009},\ref{inst:0011}}
\and E.~Sciacca\orcit{0000-0002-5574-2787}\inst{\ref{inst:0005}}
\and D.~S\'{e}gransan\orcit{0000-0003-2355-8034}\inst{\ref{inst:0023}}
\and M.~Semczuk\orcit{0000-0002-8191-8918}\inst{\ref{inst:0010},\ref{inst:0009},\ref{inst:0011}}
\and E.~Serpell\orcit{0009-0005-2537-1793}\inst{\ref{inst:0556}}
\and S.~Shahaf\orcit{0000-0001-9298-8068}\inst{\ref{inst:0557}}
\and A.~Siebert\orcit{0000-0001-8059-2840}\inst{\ref{inst:0152},\ref{inst:0559}}
\and L.~Siltala\orcit{0000-0002-6938-794X}\inst{\ref{inst:0158},\ref{inst:0561}}
\and E.~Slezak\inst{\ref{inst:0012}}
\and O.\,N.~Snaith\orcit{0000-0003-1414-1296}\inst{\ref{inst:0504},\ref{inst:0564},\ref{inst:0565}}
\and E.~Solano\orcit{0000-0003-1885-5130}\inst{\ref{inst:0358}}
\and T.~Soler-Terricabras\orcit{0009-0004-1989-9754}\inst{\ref{inst:0010},\ref{inst:0009},\ref{inst:0011}}
\and F.~Solitro\inst{\ref{inst:0096}}
\and D.~Souami\orcit{0000-0003-4058-0815}\inst{\ref{inst:0034},\ref{inst:0572}}
\and F.~Spoto\orcit{0000-0001-7319-5847}\inst{\ref{inst:0573}}
\and L.\,A.~Squillante\orcit{0009-0007-6460-9279}\inst{\ref{inst:0096}}
\and I.\,A.~Steele\orcit{0000-0001-8397-5759}\inst{\ref{inst:0425}}
\and H.~Steidelm\"{u}ller\inst{\ref{inst:0045}}
\and M.~Stuhlinger\inst{\ref{inst:0122}}
\and L.~Szabados\orcit{0000-0002-2046-4131}\inst{\ref{inst:0176}}
\and M.~Szil\'{a}gyi\orcit{0000-0002-3648-433X}\inst{\ref{inst:0176}}
\and F.~Taris\inst{\ref{inst:0111}}
\and M.\,B.~Taylor\orcit{0000-0002-4209-1479}\inst{\ref{inst:0581}}
\and R.~Teixeira\orcit{0000-0002-6806-6626}\inst{\ref{inst:0291}}
\and T.~Tepper-Garcia\orcit{0000-0002-1081-883X}\inst{\ref{inst:0230}}
\and L.~Tolomei\orcit{0000-0002-3541-3230}\inst{\ref{inst:0096}}
\and N.~Tonello\orcit{0000-0003-0550-1667}\inst{\ref{inst:0344}}
\and F.~Torra\orcit{0000-0002-8429-299X}\inst{\ref{inst:0131},\ref{inst:0010},\ref{inst:0011}}
\and G.~Torralba Elipe\orcit{0000-0001-8738-194X}\inst{\ref{inst:0132},\ref{inst:0591},\ref{inst:0133}}
\and M.~Trabucchi\orcit{0000-0002-1429-2388}\inst{\ref{inst:0206},\ref{inst:0020},\ref{inst:0023}}
\and E.~Trentin\orcit{0000-0002-3899-566X}\inst{\ref{inst:0289}}
\and M.~Tsantaki\orcit{0000-0002-0552-2313}\inst{\ref{inst:0052}}
\and C.~Turon\orcit{0000-0003-1236-5157}\inst{\ref{inst:0034}}
\and A.~Ulla\orcit{0000-0001-6424-5005}\inst{\ref{inst:0599},\ref{inst:0600}}
\and N.~Unger\orcit{0000-0003-3993-7127}\inst{\ref{inst:0023}}
\and M.~van Leeuwen\orcit{0000-0001-9698-2392}\inst{\ref{inst:0040}}
\and O.~Vanel\orcit{0000-0002-7898-0454}\inst{\ref{inst:0033},\ref{inst:0034}}
\and A.~Vecchiato\orcit{0000-0003-1399-5556}\inst{\ref{inst:0002}}
\and D.~Vicente\orcit{0000-0002-1584-1182}\inst{\ref{inst:0344}}
\and E.~Villar\orcit{0009-0004-9526-4224}\inst{\ref{inst:0135},\ref{inst:0010},\ref{inst:0011}}
\and S.~Voutsinas\inst{\ref{inst:0127}}
\and M.~Weiler\inst{\ref{inst:0011},\ref{inst:0010},\ref{inst:0009}}
\and M.~Wicker\orcit{0009-0006-7642-0943}\inst{\ref{inst:0390}}
\and \L{}.~Wyrzykowski\orcit{0000-0002-9658-6151}\inst{\ref{inst:0390},\ref{inst:0616}}
\and A.~Yoldas\inst{\ref{inst:0040}}
\and J.~Zorec\orcit{0000-0003-1257-6915}\inst{\ref{inst:0618}}
\and S.~Zucker\orcit{0000-0003-3173-3138}\inst{\ref{inst:0619},\ref{inst:0315}}
\and A.~\v{Z}upi\'{c}\orcit{0009-0002-0811-2931}\inst{\ref{inst:0132},\ref{inst:0133}}
}

\institute{
Departamento de Inteligencia Artificial, UNED, c/ Juan del Rosal 16, 28040 Madrid, Spain\label{inst:0001}
\and INAF - Osservatorio Astrofisico di Torino, via Osservatorio 20, 10025 Pino Torinese, Italy\label{inst:0002}
\and Centre for Astrophysics Research, University of Hertfordshire, College Lane, AL10 9AB, Hatfield, United Kingdom\label{inst:0003}
\and Universit\'{e} Marie et Louis Pasteur, CNRS, Observatoire des Sciences de l’Univers THETA Franche-Comt\'{e} Bourgogne, Institut UTINAM, Observatoire de Besan\c{c}on, BP~1615, 25010 Besan\c{c}on Cedex, France\label{inst:0004}
\and INAF - Osservatorio Astrofisico di Catania, via S. Sofia 78, 95123 Catania, Italy\label{inst:0005}
\and Dipartimento di Fisica e Astronomia "Ettore Majorana", Universit\`{a} di Catania, Via S. Sofia 64, 95123 Catania, Italy\label{inst:0006}
\and Max Planck Institute for Astronomy, K\"{o}nigstuhl 17, 69117 Heidelberg, Germany\label{inst:0008}
\and Departament de F\'{i}sica Qu\`{a}ntica i Astrof\'{i}sica (FQA), Universitat de Barcelona (UB), c. Mart\'{i} i Franqu\`{e}s 1, 08028 Barcelona, Spain\label{inst:0009}
\and Institut de Ci\`{e}ncies del Cosmos (ICCUB), Universitat  de  Barcelona  (UB), Mart\'{i} i  Franqu\`{e}s  1, 08028 Barcelona, Spain\label{inst:0010}
\and Institut d'Estudis Espacials de Catalunya (IEEC), c. Esteve Terradas 1, 08860 Castelldefels (Barcelona), Spain\label{inst:0011}
\and Universit\'{e} C\^{o}te d'Azur, Observatoire de la C\^{o}te d'Azur, CNRS, Laboratoire Lagrange, Bd de l'Observatoire, CS 34229, 06304 Nice Cedex 4, France\label{inst:0012}
\and Telespazio UK S.L. for European Space Agency (ESA), European Space Astronomy Centre (ESAC), Camino bajo del Castillo, s/n, 28692 Villanueva de la Ca\~{n}ada, 28692 Madrid, Spain\label{inst:0016}
\and University of Hertfordshire, Hertfordshire, United Kingdom\label{inst:0017}
\and INAF - Osservatorio astronomico di Padova, Vicolo Osservatorio 5, 35122 Padova, Italy\label{inst:0020}
\and Department of Astrophysics, American Museum of Natural History, New York, NY, USA\label{inst:0021}
\and Department of Astronomy, University of Geneva, Chemin Pegasi 51, 1290 Versoix, Switzerland\label{inst:0023}
\and Department of Astronomy, University of Geneva, Chemin d'Ecogia 16, 1290 Versoix, Switzerland\label{inst:0024}
\and Leiden Observatory, Leiden University, Einsteinweg 55, 2333 CC Leiden, The Netherlands\label{inst:0027}
\and European Space Agency (ESA), European Space Astronomy Centre (ESAC), Camino bajo del Castillo, s/n, 28692 Villanueva de la Ca\~{n}ada, 28692 Madrid, Spain\label{inst:0029}
\and European Space Agency (ESA), European Space Research and Technology Centre (ESTEC), Keplerlaan 1, 2201AZ Noordwijk, The Netherlands\label{inst:0030}
\and Department of Theoretical Physics and Astrophysics, Faculty of Science, Masaryk University, Kotl\'{a}\v{r}sk\'{a} 2, 611 37 Brno, Czechia\label{inst:0031}
\and UNIDIA, Observatoire de Paris, Universit\'{e} PSL, CNRS, 5 Place Jules Janssen, 92190 Meudon, France\label{inst:0033}
\and LIRA, Observatoire de Paris, Universit\'{e} PSL, Sorbonne Universit\'{e}, Universit\'{e} Paris Cit\'{e}, CY Cergy Paris Universit\'{e}, CNRS, 5 Place Jules Janssen, 92190 Meudon, France\label{inst:0034}
\and Univ. Grenoble Alpes, CNRS, IPAG, 38000 Grenoble, France\label{inst:0035}
\and CNES Centre Spatial de Toulouse, 18 avenue Edouard Belin, 31401 Toulouse Cedex 9, France\label{inst:0037}
\and Astronomisches Rechen-Institut, Zentrum f\"{u}r Astronomie der Universit\"{a}t Heidelberg, M\"{o}nchhofstr. 12-14, 69120 Heidelberg, Germany\label{inst:0038}
\and Laboratoire d'astrophysique de Bordeaux, Univ. Bordeaux, CNRS, B18N, all{\'e}e Geoffroy Saint-Hilaire, 33615 Pessac, France\label{inst:0039}
\and Institute of Astronomy, University of Cambridge, Madingley Road, Cambridge CB3 0HA, United Kingdom\label{inst:0040}
\and Institut d'Estudis Catalans (IEC), c. del Carme 47, 08001 Barcelona, Spain\label{inst:0044}
\and Lohrmann Observatory, Technische Universit\"{a}t Dresden, Mommsenstra{\ss}e 13, 01062 Dresden, Germany\label{inst:0045}
\and Lund Observatory, Division of Astrophysics, Department of Physics, Lund University, Box 118, 22100 Lund, Sweden\label{inst:0047}
\and INAF - Osservatorio Astrofisico di Arcetri, Largo Enrico Fermi 5, 50125 Firenze, Italy\label{inst:0052}
\and Nicolaus Copernicus Astronomical Center, Polish Academy of Sciences, ul. Bartycka 18, 00-716 Warsaw, Poland\label{inst:0055}
\and Institute of Astronomy, KU Leuven, Celestijnenlaan 200D, 3001 Leuven, Belgium\label{inst:0061}
\and Department of Astrophysics/IMAPP, Radboud University, P.O.Box 9010, 6500 GL Nijmegen, The Netherlands\label{inst:0062}
\and Mullard Space Science Laboratory, University College London, Holmbury St Mary, Dorking, Surrey RH5 6NT, United Kingdom\label{inst:0065}
\and European Space Agency (ESA, retired), European Space Research and Technology Centre (ESTEC), Keplerlaan 1, 2201AZ Noordwijk, The Netherlands\label{inst:0068}
\and Shanghai Astronomical Observatory, Chinese Academy of Sciences, 80 Nandan Road, Shanghai 200030, People's Republic of China\label{inst:0071}
\and Deutsches Zentrum f\"{u}r Astrophysik, Postplatz 1, 02826 G\"{o}rlitz, Germany\label{inst:0077}
\and Royal Observatory of Belgium, Ringlaan 3, 1180 Brussels, Belgium\label{inst:0079}
\and DAPCOM Data Services, Vilabella, 5-7, 08500 Vic, Barcelona, Spain\label{inst:0080}
\and INAF - Osservatorio Astronomico di Roma, Via Frascati 33, 00078 Monte Porzio Catone (Roma), Italy\label{inst:0090}
\and Observational Astrophysics, Division of Astronomy and Space Physics, Department of Physics and Astronomy, Uppsala University, Box 524, 751 20 Uppsala, Sweden\label{inst:0092}
\and ALTEC S.p.a, Corso Marche, 79,10146 Torino, Italy\label{inst:0096}
\and Sednai S\`{a}rl, Geneva, Switzerland\label{inst:0097}
\and Gaia DPAC Project Office, ESAC, Camino bajo del Castillo, s/n, Urbanizaci\'{o}n Villafranca del Castillo, Villanueva de la Ca\~{n}ada, 28692 Madrid, Spain\label{inst:0104}
\and LTE, Observatoire de Paris, Universit\'{e} PSL, Sorbonne Universit\'{e}, Universit\'{e} de Lille, LNE, CNRS, 61 avenue de l'Observatoire, Paris, 75014, France\label{inst:0111}
\and Serco Gesti\'{o}n de Negocios for European Space Agency (ESA), European Space Astronomy Centre (ESAC), Camino bajo del Castillo, s/n, 28692 Villanueva de la Ca\~{n}ada, 28692 Madrid, Spain\label{inst:0122}
\and INAF - Osservatorio di Astrofisica e Scienza dello Spazio di Bologna, via Piero Gobetti 93/3, 40129 Bologna, Italy\label{inst:0123}
\and CRAAG - Centre de Recherche en Astronomie, Astrophysique et G\'{e}ophysique, Route de l'Observatoire Bp 63 Bouzareah 16340 Algiers, Algeria\label{inst:0124}
\and Institut d'Astrophysique et de G\'{e}ophysique, Universit\'{e} de Li\`{e}ge, 19c, All\'{e}e du 6 Ao\^{u}t, B-4000 Li\`{e}ge, Belgium\label{inst:0125}
\and Research Center in Applied Mathematics, CRMA. Sidi Abdellah Scientific and Technological Hub, Algeria\label{inst:0126}
\and Institute for Astronomy, University of Edinburgh, Royal Observatory, Blackford Hill, Edinburgh EH9 3HJ, United Kingdom\label{inst:0127}
\and Starion for European Space Agency (ESA), European Space Astronomy Centre (ESAC), Camino bajo del Castillo, s/n, 28692 Villanueva de la Ca\~{n}ada, 28692 Madrid, Spain\label{inst:0131}
\and Universidade da Coru\~{n}a (UDC), Department of Computer Science and Information Technologies, Campus de Elvi\~{n}a s/n, 15071, A Coru\~{n}a, Galicia, Spain\label{inst:0132}
\and CIGUS CITIC, Centre for Information and Communications Technologies Research, Universidade da Coru\~{n}a, Campus de Elvi\~{n}a s/n, 15071 A Coru\~{n}a, Galicia, Spain\label{inst:0133}
\and ATG Europe for European Space Agency (ESA), European Space Astronomy Centre (ESAC), Camino bajo del Castillo, s/n, 28692 Villanueva de la Ca\~{n}ada, 28692 Madrid, Spain\label{inst:0135}
\and Department of Physics, Section of Astrophysics, Astronomy and Mechanics, National and Kapodistrian University of Athens, University Campus Zografos, GR 15784, Athens, Greece\label{inst:0141}
\and Donald Bren School of Information and Computer Sciences, University of California, Irvine, CA 92697, USA\label{inst:0147}
\and Instituto de Astrof\'{i}sica e Ci\^{e}ncias do Espa\c{c}o, Faculdade de Ci\^{e}ncias, Universidade de Lisboa, Campo Grande, 1749-016 Lisboa, Portugal\label{inst:0148}
\and Aurora Technology for European Space Agency (ESA), European Space Astronomy Centre (ESAC), Camino bajo del Castillo, s/n, 28692 Villanueva de la Ca\~{n}ada, 28692 Madrid, Spain\label{inst:0151}
\and Universit\'{e} de Strasbourg, CNRS, Observatoire astronomique de Strasbourg, UMR 7550,  11 rue de l'Universit\'{e}, 67000 Strasbourg, France\label{inst:0152}
\and Space Science Data Center - ASI, Via del Politecnico SNC, 00133 Roma, Italy\label{inst:0154}
\and Universidade de Lisboa - Faculdade de Ci\^{e}ncias, Campo Grande, 1749-016 Lisboa, Portugal\label{inst:0155}
\and LIP, Laboratory for Instrumentation and Experimental Particle Physics, Av. Prof. Gama Pinto 2, Lisbon 1649-003, Portugal\label{inst:0156}
\and Department of Physics, University of Helsinki, P.O. Box 64, 00014 Helsinki, Finland\label{inst:0158}
\and Finnish Geospatial Research Institute FGI, Vuorimiehentie 5, 02150 Espoo, Finland\label{inst:0159}
\and HE Space Operations BV for European Space Agency (ESA), European Space Research and Technology Centre (ESTEC), Keplerlaan 1, 2201AZ Noordwijk, The Netherlands\label{inst:0168}
\and Institut d'Astronomie et d'Astrophysique, Universit\'{e} Libre de Bruxelles CP 226, Avenue Franklin Roosevelt 50, 1050 Brussels, Belgium\label{inst:0169}
\and Brussels Laboratory of the Universe (BLU-ULB), Universit\'{e} libre de Bruxelles, Brussels, Belgium\label{inst:0170}
\and Aurora Technology for European Space Agency (ESA), European Space Astronomy Centre (ESAC), Camino bajo del Castillo, s/n, 28692 Villanueva de la Ca\~{n}ada, 28692 Madrid, Spain\label{inst:0173}
\and Leibniz Institute for Astrophysics Potsdam (AIP), An der Sternwarte 16, 14482 Potsdam, Germany\label{inst:0174}
\and Institute of Astronomy and Physics, Inner Mongolia University, Hohhot 010021, People's Republic of China\label{inst:0175}
\and Konkoly Observatory, HUN-REN Research Centre for Astronomy and Earth Sciences, MTA Centre of Excellence, H-1121, Konkoly Thege Mikl\'os \'ut 15-17, Budapest, Hungary\label{inst:0176}
\and University of Vienna, Department of Astrophysics, T\"{u}rkenschanzstra{\ss}e 17, A1180 Vienna, Austria\label{inst:0177}
\and Universidad Complutense de Madrid, Av. Complutense, s/n, Moncloa - Aravaca, 28040 Madrid, Spain\label{inst:0178}
\and Main Astronomical Observatory, National  Academy of Sciences of Ukraine, 27 Akademika Zabolotnoho St, 03143 Kyiv, Ukraine\label{inst:0181}
\and Institute of Astronomy, V.N.Karazin Kharkiv National University, Svobody sq. 4, 61022, Kharkiv, Ukraine\label{inst:0182}
\and CENTRA - Centro de Astrof\'{i}sica e Gravita\c{c}\~{a}o, IST, Universidade de Lisboa, 1049-001 Lisboa, Portugal\label{inst:0186}
\and Institut f\"ur Astrophysik und Geophysik, Georg-August-Universit\"at G\"ottingen, Friedrich-Hund-Platz 1, 37077 G\"ottingen, Germany\label{inst:0194}
\and Department of Physics and Astronomy G. Galilei, University of Padova, Vicolo dell'Osservatorio 3, 35122, Padova, Italy\label{inst:0206}
\and School of Physics and Astronomy, University of Leicester, University Road, Leicester LE1 7RH, United Kingdom\label{inst:0209}
\and Astrophysics Group, Cavendish Laboratory, University of Cambridge, JJ Thomson Avenue, Cambridge CB3 0HE, United Kingdom\label{inst:0213}
\and Department of Physics, Bar-Ilan University, Ramat Gan 5290002, Israel\label{inst:0214}
\and Thales Services for CNES Centre Spatial de Toulouse, 18 avenue Edouard Belin, 31401 Toulouse Cedex 9, France\label{inst:0216}
\and Telespazio for CNES Centre Spatial de Toulouse, 18 avenue Edouard Belin, 31401 Toulouse Cedex 9, France\label{inst:0217}
\and University of Turin, Department of Physics, Via Pietro Giuria 1, 10125 Torino, Italy\label{inst:0221}
\and University of Maryland, College Park, MD, USA\label{inst:0227}
\and EURIX S.r.l., Corso Vittorio Emanuele II 61, 10128, Torino, Italy\label{inst:0228}
\and Institute of Physics, Ecole Polytechnique F\'ed\'erale de Lausanne (EPFL), Observatoire de Sauverny, 1290 Versoix, Switzerland\label{inst:0229}
\and Sydney Institute for Astronomy, School of Physics, University of Sydney, NSW 2006, Australia\label{inst:0230}
\and bombrunbecker GmbH, Bergstr. 6, 69120 Heidelberg, Germany\label{inst:0236}
\and SSC Space for European Space Agency (ESA), European Space Astronomy Centre (ESAC), Camino bajo del Castillo, s/n, 28692 Villanueva de la Ca\~{n}ada, 28692 Madrid, Spain\label{inst:0248}
\and University of Turin, Department of Computer Sciences, Corso Svizzera 185, 10149 Torino, Italy\label{inst:0251}
\and Dpto. de Matem\'{a}tica Aplicada y Ciencias de la Computaci\'{o}n, Univ. de Cantabria, ETS Ingenieros de Caminos, Canales y Puertos, Avda. de los Castros s/n, 39005 Santander, Spain\label{inst:0255}
\and Monash University, 10 College Walk, Monash University, Clayton, VIC 3800, Australia\label{inst:0258}
\and Center for Computational Astrophysics, Flatiron Institute, 162 Fifth Ave, New York, NY 10010, USA\label{inst:0259}
\and IRA, Medicina Radio Astronomical Station, INAF, Via Fiorentina 3513, 40059, Medicina (BO), Italy\label{inst:0261}
\and Universidad Andres Bello, Facultad de Ciencias Exactas, Departamento de Ciencias F\'{\i}sicas - Instituto de Astrof\'{\i}sica, Fernandez Concha 700, Las Condes, Santiago, Chile\label{inst:0265}
\and Centre d’Etudes et de Recherche de Grasse (CERGA), ACRI-ST, Avenue Nicolas Copernic, Grasse, 06130, Provence-Alpes-C\^{o}te-d’Azur, France\label{inst:0278}
\and University of Turin, Mathematical Department "G.Peano", Via Carlo Alberto 10, 10123 Torino, Italy\label{inst:0280}
\and HE Space Operations BV for European Space Agency (ESA), European Space Astronomy Centre (ESAC), Camino bajo del Castillo, s/n, 28692 Villanueva de la Ca\~{n}ada, 28692 Madrid, Spain\label{inst:0281}
\and Department of Physics and Astronomy, Johns Hopkins University, Baltimore, MD 21218, USA\label{inst:0282}
\and University of Antwerp, Onderzoeksgroep Toegepaste Wiskunde, Middelheimlaan 1, 2020 Antwerp, Belgium\label{inst:0285}
\and INAF - Osservatorio Astronomico di Capodimonte, Via Moiariello 16, 80131, Napoli, Italy\label{inst:0289}
\and Istituto Nazionale di Fisica Nucleare (INFN) -- Sezione di Napoli, Complesso Universitario di Monte Sant'Angelo, Edificio G, Via Cinthia, 80126 Napoli, Italy\label{inst:0290}
\and Instituto de Astronomia, Geof\`{i}sica e Ci\^{e}ncias Atmosf\'{e}ricas, Universidade de S\~{a}o Paulo, Rua do Mat\~{a}o, 1226, Cidade Universitaria, 05508-900 S\~{a}o Paulo, SP, Brazil\label{inst:0291}
\and State Secretariat for Education, Research and Innovation (SERI), Switzerland\label{inst:0302}
\and Department of Astronomy, California Institute of Technology, 1200 E. California Blvd., Pasadena, CA 91125, USA\label{inst:0307}
\and School of Physics and Astronomy, Tel Aviv University, Tel Aviv 6997801, Israel\label{inst:0315}
\and Dipartimento di Fisica "Ettore Pancini'', Universit\`{a} di Napoli Federico II, Via Cintia 80126, Naples, Italy\label{inst:0316}
\and Ru{\dj}er Bo\v{s}kovi\'{c} Institute, Bijeni\v{c}ka cesta 54, 10000 Zagreb, Croatia\label{inst:0317}
\and Finnish Centre for Astronomy with ESO, University of Turku, FI-20014 Turku, Finland\label{inst:0319}
\and Universit\'{e} C\^{o}te d'Azur, Observatoire de la C\^{o}te d'Azur, CNRS, Laboratoire G\'{e}oazur, Bd de l'Observatoire, CS 34229, 06304 Nice Cedex 4, France\label{inst:0323}
\and IMCCE, Observatoire de Paris, Universit\'{e} PSL, CNRS, Sorbonne Universit{\'e}, Univ. Lille, 77 av. Denfert-Rochereau, 75014 Paris, France\label{inst:0324}
\and Forest, Nature and Landscape Unit, KU Leuven, Celestijnenlaan 200E, 3001 Leuven-Heverlee, Belgium\label{inst:0333}
\and Istituto di Astrofisica e Planetologia Spaziali, Istituto Nazionale di Astrofisica, via del Fosso del Cavaliere, 100, Rome, Italy\label{inst:0334}
\and Institute of Astrophysics, FORTH, Crete, Greece\label{inst:0343}
\and Barcelona Supercomputing Center (BSC), Pla\c{c}a Eusebi G\"{u}ell 1-3, 08034-Barcelona, Spain\label{inst:0344}
\and Center for Astrophysics and Cosmology, University of Nova Gorica, Vipavska 13, 5000 Nova Gorica, Slovenia\label{inst:0346}
\and Escola de Enxe\~{n}ar\'{i}a de Telecomunicaci\'{o}n, Universidade de Vigo, Campus Lagoas-Marcosende, 36310 Vigo, Galicia, Spain\label{inst:0349}
\and Asteroid Engineering Laboratory, Lule\aa{} University of Technology, Box 848, 981 28 Kiruna, Sweden\label{inst:0352}
\and Departamento de Astrof\'{i}sica, Centro de Astrobiolog\'{i}a (CSIC-INTA), ESA-ESAC. Camino Bajo del Castillo s/n. 28692 Villanueva de la Ca\~{n}ada, Madrid, Spain\label{inst:0358}
\and Kapteyn Astronomical Institute, University of Groningen, Landleven 12, 9747 AD Groningen, The Netherlands\label{inst:0361}
\and IAC - Instituto de Astrofisica de Canarias, Via L\'{a}ctea s/n, 38200 La Laguna S.C., Tenerife, Spain\label{inst:0362}
\and Department of Astrophysics, University of La Laguna, Via L\'{a}ctea s/n, 38200 La Laguna S.C., Tenerife, Spain\label{inst:0363}
\and Millennium Institute of Astrophysics, Nuncio Monse\~{n}or Sotero Sanz 100, Of. 104, Providencia, Santiago, Chile\label{inst:0369}
\and French-Chilean Laboratory for Astronomy, IRL 3386, CNRS and U. de Chile, Casilla 36-D, Santiago, Chile\label{inst:0383}
\and Las Cumbres Observatory, 6740 Cortona Drive Suite 102, Goleta, CA 93117, USA\label{inst:0389}
\and Astronomical Observatory, University of Warsaw, Al. Ujazdowskie 4, 00-478 Warszawa, Poland\label{inst:0390}
\and SYRTE, Observatoire de Paris, Universit\'{e} PSL, CNRS, Sorbonne Universit\'{e}, LNE, 61 avenue de l'Observatoire 75014 Paris, France\label{inst:0392}
\and Kavli IPMU (WPI), UTIAS, The University of Tokyo, Kashiwa, Chiba 277-8583, Japan\label{inst:0395}
\and Universit\'{e} Rennes, CNRS, IPR (Institut de Physique de Rennes) - UMR 6251, 35000 Rennes, France\label{inst:0399}
\and University of Chinese Academy of Sciences, No.19(A) Yuquan Road, Shijingshan District, Beijing 100049, People's Republic of China\label{inst:0408}
\and Department of Experimental Physics, Institute of Physics, University of Szeged, D\'{o}m t\'{e}r 9, 6720 Szeged, Hungary\label{inst:0416}
\and Astrophysics Research Institute, Liverpool John Moores University, 146 Brownlow Hill, Liverpool L3 5RF, United Kingdom\label{inst:0425}
\and Institut f\"{u}r Theoretische Astrophysik, Zentrum f\"{u}r Astronomie der Universit\"{a}t Heidelberg, M\"{o}nchhofstr. 12-14, 69120 Heidelberg, Germany\label{inst:0429}
\and Institut de Recherche en Astrophysique et Plan\'{e}tologie (IRAP), CNRS, CNES, Universit\'{e} de Toulouse, France\label{inst:0432}
\and Quasar Science Resources, S.L. for European Space Agency (ESA), European Space Astronomy Centre (ESAC), Camino bajo del Castillo, s/n, 28692 Villanueva de la Ca\~{n}ada, 28692 Madrid, Spain\label{inst:0442}
\and Astronomical Institute, Faculty of Mathematics and Physics, Charles University, V Hole\v{s}ovi\v{c}k{\'a}ch 2, 180 00 Prague, Czech Republic\label{inst:0446}
\and ELTE E\"{o}tv\"{o}s Lor\'and University, Gothard Astrophysical Observatory, 9700, Szombathely, Szent Imre H. st. 112, Hungary\label{inst:0450}
\and SII for CNES Centre Spatial de Toulouse, 18 avenue Edouard Belin, 31401 Toulouse Cedex 9, France\label{inst:0453}
\and Institute of Physics and Astronomy, ELTE E\"{o}tv\"{o}s Lor\'and University, H-1117, P\'azm\'any P\'eter s\'et\'any 1A, Budapest, Hungary\label{inst:0459}
\and Dribia Data Research S.L., Pg. de Gr\`acia, 55, 3r 4a, 08007 Barcelona\label{inst:0462}
\and Departamento de F\'{i}sica, Universidad T\'{e}cnica Federico Santa Mar\'{i}a, Vicu\~{n}a Mackenna 3939, San Joaqu\'{i}n, Santiago de Chile, Chile\label{inst:0476}
\and Department of Computer Science and Applied Mathematics, Weizmann Institute of Science, Rehovot 7610001, Israel\label{inst:0482}
\and GEPI, Observatoire de Paris, Universit\'{e} PSL, CNRS, 5 Place Jules Janssen, 92190 Meudon, France\label{inst:0504}
\and F.R.S.-FNRS, Rue d'Egmont 5, 1000 Brussels, Belgium\label{inst:0508}
\and Villanova University, Department of Astrophysics and Planetary Science, 800 E Lancaster Avenue, Villanova PA 19085, USA\label{inst:0509}
\and INAF - Osservatorio Astronomico di Brera, via E. Bianchi, 46, 23807 Merate (LC), Italy\label{inst:0511}
\and National Astronomical Observatory of Japan, 2-21-1 Osawa, Mitaka, Tokyo 181-8588, Japan\label{inst:0513}
\and Departamento de F\'{\i}sica, Ingenier\'{\i}a de Sistemas y Teor\'{\i}a de la Se\~{n}al, Universidad de Alicante, Carr. San Vicente del Raspeig, s/n, 03690 San Vicente del Raspeig, Alicante, Spain\label{inst:0545}
\and Telespazio Germany for European Space Agency (ESA), European Space Operations Centre (ESOC), Robert-Bosch Strasse 5, 64293 Darmstadt, Germany\label{inst:0556}
\and Department of Particle Physics and Astrophysics, Weizmann Institute of Science, Rehovot 7610001, Israel\label{inst:0557}
\and Centre de Donn\'{e}es Astronomique de Strasbourg, Strasbourg, France\label{inst:0559}
\and Department of Systems Innovation, University of Tokyo, Tokyo, 113-8656, Japan\label{inst:0561}
\and Research Software Engineering, Newcastle University, Newcastle upon Tyne,  NE4 5TG, England, United Kingdom\label{inst:0564}
\and Astrophysics Group, Department of Physics and Astronomy, University of Exeter, Exeter EX4 4QL, United Kingdom\label{inst:0565}
\and naXys, Department of Mathematics, University of Namur, Rue de Bruxelles 61, 5000 Namur, Belgium\label{inst:0572}
\and Harvard-Smithsonian Center for Astrophysics, 60 Garden St., MS 15, Cambridge, MA 02138, USA\label{inst:0573}
\and H H Wills Physics Laboratory, University of Bristol, Tyndall Avenue, Bristol BS8 1TL, United Kingdom\label{inst:0581}
\and Escuela Superior de Ingenier\'{i}a y Tecnolog\'{i}a - Universidad Internacional de la Rioja, Spain\label{inst:0591}
\and Applied Physics Department, Universidade de Vigo, 36310 Vigo, Spain\label{inst:0599}
\and Centro de Investigaci\~{o}n Mari\~{n}a, Universidade de Vigo, CIM/GEOMA, 36310 Vigo, Galicia, Spain\label{inst:0600}
\and Astrophysics Division, National Centre for Nuclear Research, Pasteura 7, 02-093, Warsaw, Poland\label{inst:0616}
\and Sorbonne Universit\'{e}, CNRS, UMR7095, Institut d'Astrophysique de Paris, 98bis bd. Arago, 75014 Paris, France\label{inst:0618}
\and Department of Earth and Planetary Sciences, Tel Aviv University, Tel Aviv 6997801, Israel\label{inst:0619}
}
\vfill

\date{Received 17 September 2026 / Accepted 13 November 2026}

\abstract
{\gaia\ Data Release 4 (DR4) represents a significant advance with respect to previous data releases. It is based on a time baseline of 66 months and includes many new products, from epoch data (astrometry, photometry and spectra) to derived astrophysical quantities. }
{With this work, we aimed at characterising the main sequence fainter than $M_G>9.5$~mag using the \gdr{4} data. In doing so, we explored the wealth and limits of the \gaia data in DR4. We studied this domain of the Hertzsprung-Russell diagram from several perspectives, including the luminosity function, activity, kinematical ages, multiplicity, and the chemodynamical properties of the populations.}
{We defined a \gaia bottom of the main sequence (GBMS) catalogue using distance posteriors, and we provide selection flags and criteria that can be used for the definition of subsamples with quality levels adapted to particular scientific contexts. We studied several aspects of the catalogue and illustrated the effects of particular choices of the selection criteria. Finally, we augmented the very faint end of the GBMS catalogue with new astrometric solutions derived by combining \gaia epoch astrometry with non-\gaia observations.}
{We found smooth trends for several activity indicators across the main sequence with no evidence of a sharp transition. We detected a chemical separation between two distinct populations in the $\rm [M/H]-[\alpha/Fe]$ diagram. We identified \nbinary high-confidence binary candidates and \nhigher high-confidence higher-order multiple-system candidates out of a total of 2,115,396 binaries and 2,887,258 higher-order multiples, respectively, in a subsample of 13,082,495 million sources of the GBMS catalogue out to a heliocentric distance of 500~pc. We found new astrometric solutions at the stellar-substellar boundary when combining \gaia with non-\gaia observations, and the luminosity function dip found in previous studies at $M_G\approx$ 17--18~mag (spectral types L4-L6) remains visible in the \gdrfour data.}
{}

\keywords{catalogs -- stars: fundamental parameters -- stars: brown dwarfs -- stars: low-mass -- galaxy: stellar content -- galaxy: kinematics and dynamics}

\maketitle
\nolinenumbers

\section{Introduction}
\label{sec:introduction}
The bottom of the main sequence contains the coolest and least massive stars and its extension to the non-stellar regime. This domain of the Hertzsprung-Russel diagram sets the scene for several physical processes essential for the understanding of key areas of astrophysics. 

Since M-type dwarfs are the most numerous spectral type \citep[75\% of the census of stars inside 10 pc according to][]{2024ARA&A..62..593H}, they represent a major component of the Galaxy. This prevalence is more evident in local censuses of the solar neighbourhood \citep{2021A&A...650A.201R,2021AJ....161...63W,2023A&A...670A..19G}, where M-type dwarfs dominate the mass function \citep{2024ApJS..271...55K} and their statistical distributions can be studied with unparalleled detail. The ubiquity and extremely long evolutionary timescales of red dwarfs make them useful probes of Galactic evolution \citep{Souto_2022}, and their low luminosities and radii make them ideal targets for terrestrial exoplanet searches in the solar neighbourhood \citep[][]{2015JATIS...1a4003R,2021A&A...645A.100S,2023A&A...670A.139R}. Spectra and astrophysical parameters for M-type dwarfs have been recently compiled for 820,493 sources in \cite{2025ApJS..281...58L}, and a carefully curated list of sources with well-determined spectral energy distributions and stellar parameters were used as an input catalogue for the CARMENES project \citep{2020A&A...642A.115C}.

The transition between partially and fully convective interiors is hypothesised to occur in the stellar regime. The colour--absolute magnitude diagram (CAMD) feature near $M_G\approx10.2$\,mag known as the Jao gap \citep{2018ApJ...861L..11J,2020AJ....160..102J,2026arXiv260602703G} has been proposed as evidence of this transition to fully convective interiors \citep[][and references therein]{2018MNRAS.480.1711M,2018A&A...619A.177B,2023MNRAS.525.6005M}. Under this hypothesis, the Jao gap would be the result of the `convective kissing instability' proposed earlier by \cite{2012ApJ...751...98V}, which produces a period of structural instability and radial pulsations caused by non-equilibrium $^3$He fusion in the stellar core. During this period, stars in a narrow range of masses (0.34--0.36 $M_{\odot}$) undergo intermittent mixing between the core and envelope convection zones, which are separated by a radiative layer. This transition is also thought to play a central role in the origin and evolution of magnetic activity \citep[starspots, flares, chromospheric activity, angular momentum loss;][]{2024NatAs...8..223L}. For stars with a solidly rotating radiative core and a differentially rotating convective envelope, the magnetic field is thought to be generated by the $\alpha$-$\Omega$ dynamo mechanism first proposed by \cite{1955ApJ...122..293P}. Fully convective stars, however, lack the tachocline layer at the boundary between the radiative core and the differentially rotating convective envelope, where the $\Omega$ mechanism takes place. These stars are hypothesised to generate magnetic fields via the $\alpha^2$ mechanism \citep{2006A&A...446.1027C}. Therefore, substantial changes in the magnetic properties of stars across the boundary are expected. Although there is observational evidence of differences between early- and late-M spectral types in terms of the signatures of magnetic activity \citep[][and references therein]{2025A&A...704A.274L,2023AJ....166...63J,Zhang_2021}, the question is far from settled \citep{10.1093/mnras/sty1670}.

Further down along the main sequence, one encounters a second fundamental transition: the stellar--substellar boundary. While the least massive stars (spectral types M and early L) remain almost unchanged in the observational main sequence for many Hubble lifetimes. Across the boundary, brown dwarfs lack a sustained source of energy that can counterbalance continuous cooling on timescales of megayears \citep{2014AJ....147...94D}, although the most massive brown dwarfs can fleetingly fuse deuterium or even lithium shortly after birth. Brown dwarfs move along the sequence towards the later spectral types as they cool and age. Recent theoretical models of this cooling process include dust and cloud components for the coolest objects \citep[][]{2012ApJ...756..172M}, non-grey atmospheres \citep[][]{Marley_2021},  disequilibrium chemistry due to vertical mixing \citep[][]{2020A&A...637A..38P}, and a new equation of state for dense hydrogen-helium mixtures \citep{2023A&A...671A.119C}. A detailed account of the population properties of the substellar domain can be found in \cite{2021ApJS..253....7K} and \cite{2024ApJS..271...55K}, and a list of more than 4000 confirmed ultra-cool dwarfs (UCDs) and imaged exoplanets can be consulted in the UltracoolSheet\footnote{\href{https://doi.org/10.5281/zenodo.4169084}{https://doi.org/10.5281/zenodo.4169084}}\citep{best_2025_15802304}.

The analysis of multiplicity rates and orbital parameter distributions provides insights into formation mechanisms \citep{2023ASPC..534..275O}. Recent studies of multiplicity in the solar neighbourhood \citep{2024AJ....167..174C,2019AJ....157..216W} confirm a significantly lower average multiplicity rate for M-type stars (20-25\%) compared to earlier spectral types -- the rate is greater than 70\% for O-type stars \citep{2009AJ....137.3358M,2012Sci...337..444S,2025A&A...698A..41V} and typically around 50\% for intermediate-mass stars. This lower average rate seems to reflect a steady, continuous decrease in the M-type regime from the multiplicity rates of intermediate mass stars (40--50\%) down to $\approx 10$\% for $M<0.1 M_{\odot}$ \citep{2026MNRAS.549ag838G,2025A&A...693A.228C}. The binary fraction in substellar systems seems to decrease even more with respect to stellar counterparts. \cite{10.1093/mnras/sty1682} constrained the binary rate of T5–Y0 ultracool brown dwarfs at separations of 1.5–1000~au to $5.5^{+5.2}_{-3.3}$\%. 

In this article, we explore the faint end of the main sequence through the eyes of \gdrfour \citep{DR4-DPACP-297}. In Sect. \ref{sec:catalogue} we describe the construction of a catalogue of \gaia sources in the bottom of the main sequence, which we refer to as the \gaia\ Bottom of the Main Sequence (GBMS) catalogue. Selections of this catalogue are used in subsequent sections. In Sect. \ref{sec:sel_func} we characterise the catalogue selection function, in Sect. \ref{sec:lum_func} we study the luminosity function (LF), in Sect. \ref{sec:Jaogapandactivity} we study the Jao gap in the \gdr{4} data and explore variations in chromospheric activity levels and photometric variability in relation to this substructure, and in Sect. \ref{sec:multiplicity} we study the multiplicity properties. In Sect. \ref{sec:motion} we examine several aspects of the kinematic and dynamic properties. In particular, we derive ages using standard age-velocity relations, study the chemodynamical populations, and summarise the distributions of the Galactic orbits parameters. In Sect. \ref{sec:new_astrometry} we search for new astrometric solutions in the brown dwarf regime by combining \gaia data with external measurements. Finally, in Sect. \ref{sec:conclusions} we summarise the main contributions of this work.

\section{The catalogue}
\label{sec:catalogue}

In this section, we describe the construction of the catalogue that serves as the basis of this work. The reader can find detailed descriptions of the \gdrfour data used here in \cite{DR4-DPACP-297}, \cite{DR4-DPACP-208}, \cite{DR4-DPACP-281}, and references therein. We first describe the process that results in the full catalogue; then, we define an abridged version of the catalogue and the selection filters applied; next, we describe the \linktogbmstable table that contains the catalogue, and finally, we discuss additional filters that can be applied to it. Comparisons with simulations and existing catalogues serve as a quality check and show the degree of completeness of our catalogue and the main causes for incompleteness. 

\subsection{The full GBMS catalogue}
\label{ssec:cat_full}

We define the bottom of the main sequence as the population of sources with luminosities starting slightly above the transition from partially to fully convective interiors, a region that encompasses the Jao gap at $M_G\approx10.2$\,mag. Operationally, we identify this population as non-white dwarf (WD) sources with an absolute \gaia $G$-band magnitude $M_G$ fainter than 9.5\,mag, providing a margin above the gap. This implicitly includes brown dwarfs despite not being strictly part of the main sequence. Unless specified otherwise, we calculated absolute magnitudes using distance posteriors inferred within a probabilistic framework. This approach incorporates prior knowledge to mitigate biases inherent in parallax inversion for distance estimation \citep[][and references therein]{2018A&A...616A...9L,2021AJ....161..147B}.

We start the GBMS catalogue construction with the selection of a set of $\approx 530$M sources in the \linktogstable table with $\gmag+5\cdot\log(\varpi/1000)+5 > 8$\,mag. Sources with true absolute magnitudes $M_G > 9.5$\,mag but with $\gmag+5\cdot\log(\varpi/1000)+5 \leq 8$\,mag are thus not included in our catalogue (Sect. \ref{sssection:cat_expected_counts} contains an estimate of the incompleteness induced). 
Some sources in the \linktogstable table that should have parallaxes from the non-single star (NSS) pipeline have missing parallaxes as explained in the \href{https://www.cosmos.esa.int/web/gaia/dr4-known-issues}{known issues} web page. These sources were not included in the initial queries and are thus missing from the analysis carried out in this work. The 89,872 NSS sources with astrometry missing from the \linktogstable table that fulfil the selection criteria described in this section have been included in the \linktogbmstable table for the sake of completeness, and flagged in the \linktogbmspar{from_nss} column. They represent 0.1\% of the full GBMS catalogue described in this section (but the fraction can be significantly larger for other scientific areas). Research projects based on the \linktogstable table can easily circumvent this issue by adding the NSS results in the \linktonsstbotable and \linktonssacceltable tables to those in the \linktogstable table. The numbers of sources included in the following sections correspond to the catalogue used in the preparation of the manuscript which did not include the NSS sources missing from \linktogstable table.

We inferred posterior probability distributions of geometric distances following the procedure described by \cite{2021AJ....161..147B}. We derived the posterior distribution of the distance including the \linktogspar{tentative_parallax_bias} correction and using the same prior probability distributions used therein. We used the median of the distance posterior distribution $r_{\rm med}$ to calculate estimates of the quantity
\begin{equation}
Q_G \equiv M_G+A_G \approx G-5\cdot\log(r_{\rm med})+5,
\end{equation}

\noindent where $A_G$ is the extinction in the \gaia $G$ band. In the following, we ignore the extinction and use $Q_G$ and $M_G$ indistinctly. Initial membership was defined as objects with $Q_G > 9.5$~mag. 

To clean the set of sources from WDs, we constructed a Gaussian mixture model (GMM) of their distribution in the space defined by $Q_G$, $G-G_{\rm RP}$ and $G_{\rm BP}-G_{\rm RP}$ using the catalogue by \cite{2021MNRAS.508.3877G}. We cross-matched the \gdrthree source IDs to \gdrfour ones using the \linktodrthreeneightable table. Of the 359,073 sources with $p_{WD} > 0.75$ \citep[the recommended threshold in ][]{2021MNRAS.508.3877G} we found 328,337 sources with $Q_G > 9.5$~mag. The model is fit with 21 Gaussian components (corresponding to the minimum Bayesian Information Criterion) of arbitrary shape and orientation. These 21 components define an initial model from which very wide Gaussian components (introduced by the Expectation-Maximization algorithm to account for outlying sources) are removed. We used this GMM to calculate the probability density at the position of each of the sources in the initial catalogue and define a threshold of 0.001~mag$^{-3}$ above which, we considered sources to be WDs. This threshold was defined by visual inspection of the CAMDs to avoid residual over/underdensities at the WD sequence. We did not remove sources without $G_{\rm BP}$ magnitudes because WDs are bluer than the main sequence at the same value of $M_G$ and we expect the main sequence to be more affected than the WD sequence by missing $G_{\rm BP}$ values. Hence, we made the assumption that a source with missing BP magnitude is more likely to belong to the main sequence than to the WD sequence. If both $G_{\rm BP}$ and $G_{\rm RP}$ were missing, the source was removed from the catalogue.

We also removed sources with \bpminrp colour indices bluer than a least-squares linear fit to the Gaussian mixture centres, under the hypothesis that sources bluer than the WD sequence are unlikely to belong to the main sequence, or their \gaia measurements are so noisy that can safely be excluded from the catalogue. We truncated this linear fit at \bpminrp=2~mag to avoid removing UCDs because their low signal-to-noise ratio BP fluxes (when available) result in a relatively large scatter of the colour index. 

After removing sources with $Q_G < 9.5$~mag, WDs, and sources with no BP/RP photometry, we retained 89,284,316 sources that constitute the full GBMS catalogue. We show its distribution in two CAMDs in Fig. \ref{fig:appcat-full-camds}, where the $y$ axis has been labelled $M_G$ despite being calculated as $M_G=G-5\cdot\log(r_{\rm med})+5$ omitting the extinction. As shown in Fig. \ref{fig:appcat-full-camds}, the full GBMS catalogue contains a significant amount of sources with low-quality measurements. Even though the main sequence is visible as an overdensity, both the colour indices and absolute magnitudes extend to unphysical values given the known properties of this region of the main sequence and the \gaia mission characteristics. These CAMDs highlight the necessity to define additional ad hoc filters adapted to the particular scientific objectives of each catalogue use. In the following we describe the selection of a subset of sources that is our proposed compromise between completeness and contamination. Additional filters applied to this abridged version such as those described in Sect. \ref{ssec:cat_additionalfilters} can lead to cleaner subsamples.

\subsection{The abridged GBMS catalogue}
\label{ssec:cat_sel}

In order to distil a subset of the GBMS catalogue with good quality astrometric solutions, we followed a procedure with the same principles and used the same diagnostic variables (\linktogspar{parallax_error},
\linktogspar{parallax_over_error},
\linktogspar{astrometric_sigma5d_max},
\linktogspar{pmra_error},
\linktogspar{pmdec_error},
\linktogspar{astrometric_excess_noise},
\linktogspar{ipd_gof_harmonic_amplitude},
\linktogspar{ipd_frac_multi_peak},
\linktogspar{ipd_frac_odd_win},
\linktogspar{ruwe},
\linktogspar{visibility_periods_used},
\linktogspar{pmra},
\linktogspar{pmdec}, and
\linktogspar{astrometric_gof_al}), as described in \cite{EDR3-DPACP-81}. In brief, we train a random forest classifier \citep[hereafter RF;][]{breiman2001} to distinguish between both types of solutions (good quality and noisy solutions) from a subset of the astrometric quality flags available in the catalogue.

The set of positive examples contains 1,271,391 sources selected by requiring \gaia and 2MASS \citep{2006AJ....131.1163S} photometry that is consistent with the main sequence locus in a five-dimensional space defined by the $G-J$ colour index and four absolute magnitudes ($M_G, M_{RP}, M_H,$ and $M_K$). We constructed the set of negative examples (those representing bad astrometric solutions expected to contaminate the data) from the set of \gaia solutions with negative parallaxes and $\gmag+\log(-\varpi/1000)+5 > 8$~mag. It represents the mirror set (with negative parallaxes) to the one that defined the initial stage of the catalogue construction. We assume that their true parallaxes are sufficiently close to zero that the distribution of their astrometric quality variables is representative of the ones contaminating our initial query. From the query, we randomly retained the same number of examples selected in the category of good astrometric solutions, and we subsequently combined all examples to construct a balanced set used to train a random forest. We set the target variable to zero for the subset of bad astrometric solutions and to one for the set of good examples. We can interpret the output of the random forest, $p$, as an indicator of the quality of the astrometric solution. However, since the training set does not contain intermediate labels between 0 and 1, we have no control over the precise form of the relationship between intermediate values of $p$ and the astrometric quality. It is necessarily monotonic but it needs not be linear or follow an analytical relation.
 
We trained an RF classifier with 1000 trees with 5 nodes each on this set of examples. The area under the receiver operating characteristic curve (a  graphical representation that reflects the performance of a binary classifier model at varying threshold values) is 0.995 and the $F_1$ score at the optimal point, when trained on a random stratified 66.7\% and evaluated on the remaining 33.3\%, is 0.94, corresponding to an accuracy of 0.99. These are performance metrics derived from a balanced training set. 

The \linktogstable table contains astrometry from several \gaia processing modules \citep{DR4-DPACP-297}: \linktoallsourceastrometrytable, \linktogsenvironmenttable, \linktocrowdedfieldtable, and four NSS tables. Not all input variables of the RF classifier are available from all modules. Astrometry from the  \linktoallsourceastrometrytable\ (97\% of the full GBMS catalogue) provides all of the input variables; astrometry from the \linktogsenvironmenttable\ table \citep[see][]{DR4-DPACP-283}, on the other hand, accounts for 2\% of the GBMS full catalogue but only provides 9 of the 14 input variables and the rest of modules account for 1\% of the full catalogue and provide 8 input variables. 

\begin{figure}
  \includegraphics[width=0.45\textwidth]{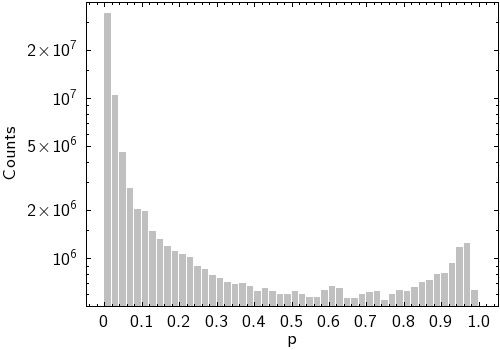}
  \caption[]{Histogram in logarithmic scale of the random forest output values for the full GBMS catalogue.}
  \label{fig:hist-p-values}
\end{figure}

As mentioned above, when we applied this RF classifier to the full GBMS catalogue, we obtained as output a $p$ value between zero and one for each source. We show the histogram of $p$ values in Fig. \ref{fig:hist-p-values}. It shows a large peak at $p \approx 0$ and a secondary peak at $p \approx 0.96$. 

We defined the abridged version of the catalogue as the subset of the full catalogue that contains sources with

\begin{itemize}
\item at least ten valid observations in either BP or RP,
\item $p>0.05$,
\item the \linktogstable boolean column \linktogspar{unreliable\_astrometry} set to false or null, and
\item  an origin of the astrometry in \linktogstable (column \linktogspar{astrometry\_origin}) different from `gaia\_source\_environment'. This means that we avoided including in the abridged catalogue sources with astrometric solutions in \linktogstable from the \gaia Source Environment Analysis pipeline \citep[{\tt SEAPipe},][]{2023A&A...679A.158H}.
\end{itemize}

While a significant fraction of the 2,316,095 sources in the full catalogue with astrometry from {\tt SEAPipe} are valid main-sequence members, it also includes contamination in the form of a vertical component at \bpminrp$\approx 1.5-2$~mag that extends to redder values of the colour index as shown in Fig. \ref{fig:appcat-seapipe-parallaxSNR}. This contamination is particularly deleterious in the faint absolute magnitude regime ($Q_G >$15~mag) where the relative number of detected main-sequence sources decreases sharply, resulting in an unphysical LF as compared to the one obtained for the immediate vicinity of the Sun (shown in Section \ref{sec:lum_func}). Furthermore, five of the RF input variables are missing from that module and the resulting values of $p$ are very correlated with the strongest diagnostic variable (\linktogspar{parallax_over_error}). Figure \ref{fig:appcat-seapipe-parallaxSNR} shows the average parallax signal-to-noise (S/N) ratio in the \bpminrp CAMD of {\tt SEAPipe} sources. A similar diagram using the average value of $p$ would show the same problem: the contamination in the faint regime distorting the LF has parallax S/N ratios similar or even higher than those of the sources in the main sequence. We did not find simple ways (other than hard cuts in the CAMD) to retain the fraction of {\tt SEAPipe} sources on the main sequence and remove the contamination at the faint end, and opted for excluding these sources with {\tt SEAPipe} astrometry. This exclusion has an effect in the catalogue completeness (as discussed in  Sect. \ref{sssec:cat_comparison}). We encourage the catalogue users to explore possibilities to recover main sequence sources with {\tt SEAPipe} astrometry while avoiding the distortion introduced by the contamination. One possibility found in the last stages of the preparation of this work is the use of the $G$-band magnitude difference between the {\tt SEAPipe} sources matched to the same parent. The selection of sources with a magnitude difference greater than 1.5~mag removes most of the contamination at the faint end and retains 389,541 sources, while still removing good main-sequence sources. The \linktogspar{phot_variable_flag} can also be used (by selecting values `NON\_VARIABLE' and `POSSIBLE') with similar effects (removal of the contamination at the faint end but also of good candidates in the bright part). This filter retains 653,251 sources.  

\begin{figure*}
  \begin{subfigure}[b]{0.545\textwidth}
    \includegraphics[width=\textwidth]{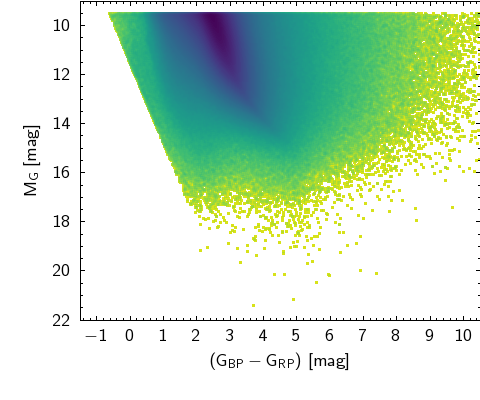}
  \end{subfigure}
 \hskip -1ex
  \begin{subfigure}[b]{0.454\textwidth}
    \includegraphics[width=\textwidth]{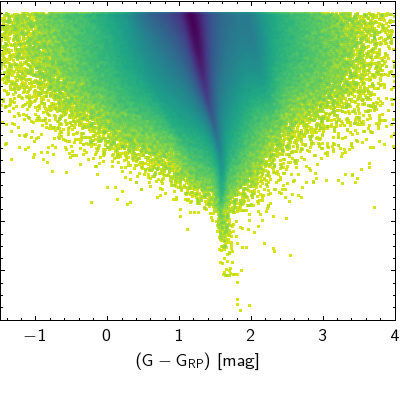}
  \end{subfigure}
  \caption[]{Logarithmic density of points in the \gaia CAMDs (using the $G_{\rm BP}-G_{\rm RP}$ colour index in the left panel and $G-G_{\rm RP}$ in the right panel) for the abridged version of the GBMS catalogue.}
  \label{fig:sel-camds}
\end{figure*}

There are 37,866,930 sources that fulfil the criteria used to define the abridged catalogue. They can be easily selected from the \linktogbmstable table using the boolean flag \linktogbmspar{abridged}. Figure \ref{fig:sel-camds} shows the logarithmic density of points in the \gaia CAMDs for this abridged version of the catalogue. It shows cleaner distributions compared to the distributions of the full catalogue shown in Fig. \ref{fig:appcat-full-camds} and, although extreme unphysical colour indices (extending up to \bpminrp$\approx 15$\ mag, for example) are still present, their relative weight has decreased significantly. Also in the $G-G_{\rm RP}$ CAMD, a parallel sequence displaced by $\approx0.8$\ mag towards redder colour indices is apparent, that is discussed below. In the definition of the abridged version of the catalogue, we preferred to adopt a liberal approach and let the catalogue users define their own filters for cleaning the sample. This adoption of a liberal approach implies that the catalogue still contains a fraction of sources that do not belong to the bottom of the main sequence as defined in this work. In Sect. \ref{ssec:cat_additionalfilters} below we discuss additional filters and some of their implications (a flag for an even cleaner selection is defined therein and is included in the  \linktogbmstable table). Appendix \ref{app:cat} gives an overall description of the GBMS catalogue presented in this work, and Appendix \ref{app:cat-add-diag} includes additional diagnostics. As mentioned above, the \gaia archive \linktogbmstable table contains additional sources from the \texttt{NSS} processing module not discussed here.

\begin{figure*}
  \begin{subfigure}[b]{0.48\textwidth}
    \includegraphics[width=\textwidth]{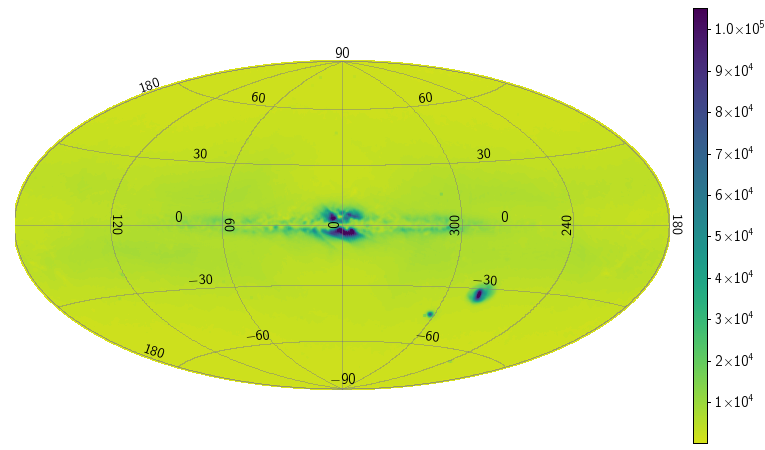}
  \end{subfigure}
 \hskip 2ex
  \begin{subfigure}[b]{0.48\textwidth}
    \includegraphics[width=\textwidth]{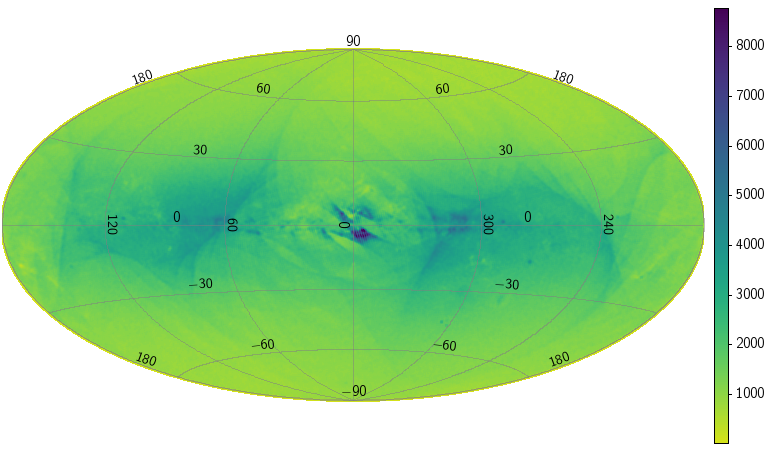}
  \end{subfigure}
  \caption[]{Linear density plots of the distribution of sources in Galactic coordinates for the full (left) and abridged (right) versions of the catalogue.}
  \label{fig:galactic_coordinates}
\end{figure*}

\begin{figure}
  \includegraphics[width=0.45\textwidth]{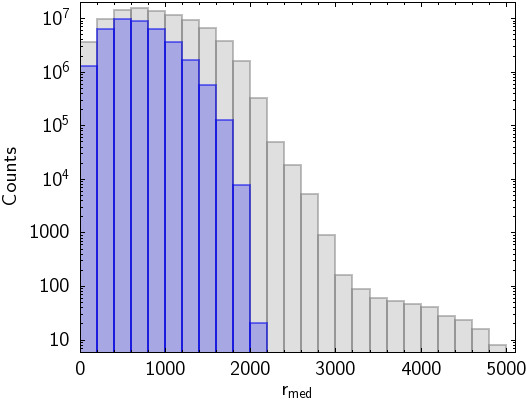}
  \caption[]{Histogram of median posterior distances for the full (grey) and abridged (blue) versions of the GBMS catalogue.}
  \label{fig:hist-distance}
\end{figure}

Figure \ref{fig:galactic_coordinates} shows a linear density plot of the distribution of sources in Galactic coordinates $l$ and $b$ for the full (left) and abridged (right) catalogues. While the left panel is dominated by the Galactic centre and the Magellanic Clouds (as a result of contamination from poor quality astrometry), the right panel has no conspicuous contribution from the Magellanic Clouds. The overdensities towards the Galactic centre and disc remain only in the subset of the GBMS abridged catalogue with \linktogspar{phot_proc_flag}=000100, where marginal overdensities at the Magellanic Clouds position of a few thousand sources are also present. In the abridged version, the relative weight of the Galactic centre has diminished, and the scanning law patterns become visible as a result of the relation between the number of measurements and the quality of the astrometric solution. These overdensities in the full catalogue distribution (at the Galactic centre/disc and at the loci of the Magellanic Clouds) can be removed with the application of a combination of the filters suggested in Sect. \ref{ssec:cat_additionalfilters}. Figure \ref{fig:hist-distance} shows the distribution of median posterior distances for the full GBMS catalogue (grey) and for the abridged version (blue). The long tail of distances in the full catalogue is dominated by sources with $G$ magnitudes fainter than 21\,mag.

\begin{figure}
  \includegraphics[width=0.48\textwidth]{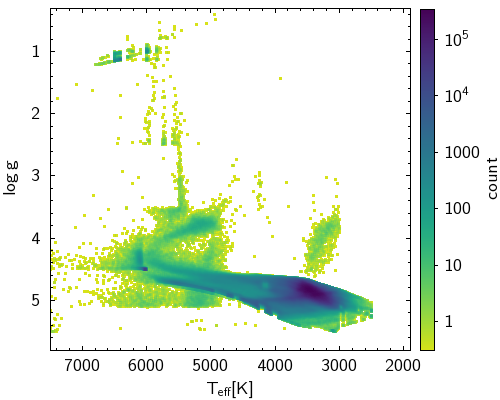}
  \caption[]{Zoomed-in view of the Kiel diagram drawn using the abridged version of the catalogue. The colour-code reflects the decadic logarithm of the density of sources.}
  \label{fig:cat-Kiel}
\end{figure}

Figure \ref{fig:cat-Kiel} shows the decadic logarithm of the density of sources in the \teff-\logg diagram for the abridged version of the GBMS catalogue. The $x$ axis range is optimised for clarity, but there are 1417 sources with \teff $>7500$~K that are not represented. It shows several features outside the realm of the GBMS catalogue that we do not investigate here. Effective temperature (\linktogspar{teff}) and surface gravity \citep[\linktogspar{logg}, ][]{DR4-DPACP-237} estimates are available in \linktogstable for 69\% and 67\% of the abridged version of the GBMS catalogue, respectively. Of the available estimates, 97.4\% of the \linktogspar{teff} values are below 4000\,K, while 99.6\% of the \linktogspar{logg} values are above 4.5\,dex. For convenience, we include a flag in the GBMS table (\linktogbmspar{inconsistent_ap}) that identifies the 2,135,282 sources in the full catalogue where either the \linktogstable \linktogspar{teff} or \linktogspar{logg} is available and out of the boundaries (4000\,K and 4.5\,dex) used above (682,383 sources in the abridged catalogue). The mode of the effective temperature distribution is $\approx 3450$~K. Although there are several calibrations in the literature that relate absolute magnitudes, spectral types, and effective temperatures \citep[][and references therein]{2024ARA&A..62..593H,2013A&A...556A..15R,2020A&A...642A.115C} the mode of \teff is broadly consistent with spectral type M2--M3 and the cut at $M_G=9.5$~mag. A histogram of the effective temperatures available in the abridged version of the catalogue shows a discontinuity at \teff=3000~K, the transition between the estimates from the {\tt \gspphot} (General Stellar Parametrizer from Photometry) and {\tt \espucd} (Extended Stellar Parametrizer for UltraCool Dwarfs) modules. This discontinuity is due to the different scopes of the two modules, with {\tt \gspphot} processing sources brighter than $G=20$~mag and {\tt \espucd} imposing no restriction in that respect. 

\subsection{Additional filters}
\label{ssec:cat_additionalfilters}

In the following, we describe filters that we found useful for cleaning further the abridged version of the catalogue. We leave the decision to apply them or not and how to the catalogue user. 

\subsubsection{Astrometric quality}
The first filter is based on the value of $p$ (the astrometric quality index output by the RF classifier described in section~\ref{ssec:cat_sel}). It can be used to select subsamples of increasing astrometric quality. However, the interpretation of $p$ as a quality index is not straightforward. As stated above, we set the target value in the training set to either zero or one, with no intermediate value in the examples. The outcome of the RF classifier is the percentage of trees that classified a given source in the category of good astrometry. No regression was carried out, and hence, although the $p$ value is related to the astrometric quality in a broad sense, the relationship between the two may not be linear. 

\subsubsection{Photometric processing flags}
The next filter is based on the photometric processing flags. Table \ref{tab:phot_proc_flag} shows the relative frequencies of the various values found in the abridged version of the catalogue.

The most extreme colour indices are found for \linktogspar{phot_proc_flag}=000100 (as shown in Fig. \ref{fig:appcat-sel-ppf100}; this means that the source had nominal processing, bit 2 set, but is not a primary or a calibration source). Indeed, the parallel sequence in the $G-G_{\rm RP}$ CAMD of the abridged catalogue originates in this subset and is not apparent for other values of \linktogspar{phot_proc_flag}. As shown in Fig. \ref{fig:appcat-ipd_frac_multi_peak}, this corresponds predominantly to sources with values of \linktogspar{ipd\_frac\_multi\_peak} greater than 20 (likely affected by a companion or chance alignment). 

\begin{table*}[!htb]
\centering
\caption{Relative frequencies of the different photometric processing flags present in the abridged version of the GBMS.}
\label{tab:phot_proc_flag}
\begin{tabular}{lcccccc}
\hline\hline
\linktogspar{phot_proc_flag} & 000000 & 000100 & 000110 & 000111 & 001000 & 010000 \\
\hline
Counts & 4000 & 3,669,168 & 30,773,415 & 2,424,362 & 701,108 & 153,487 \\
Percentage & 0.01\% & 9.7\% & 81.6\% & 6.4\% & 1.9\% & 0.4\%\\
\hline
\end{tabular}
\end{table*}

\subsubsection{Excess flux}

The excess flux filter arises from the comparison between the G-band flux with the BP- and RP-band fluxes. This comparison led to the definition of the flux excess in previous data releases \citep[][]{EDR3-DPACP-117}. We used the updated definition for \gdr{4} to calculate two columns of the GBMS table: \linktogbmspar{corrected_excess_flux} and \linktogbmspar{corrected_excess_flux_sigma}. We computed the  \linktogbmspar{corrected_excess_flux} column as 
\begin{equation}
C^* = C-f(G_{\rm BP}-G_{\rm RP}),
\end{equation}
\noindent where $C$ is the flux ratio $C=(I_{\rm BP}+I_{\rm RP})/I_{G}$, and $f(\cdot)$ is a piecewise, fourth order polynomial defined in \cite{DR4-DPACP-281}. The second column (\linktogbmspar{corrected_excess_flux_sigma}) represents the standard deviation of the flux excess factor $C^*$ for a reference set of stars. We selected the reference set (amongst those tested in the scientific validation of the \gaia photometry) that results in a more liberal selection filter, but one that does not coincide with the definition in \cite{DR4-DPACP-281}. In particular, the fit used in the computation of \linktogbmspar{corrected_excess_flux_sigma} is 
\begin{equation}
    \sigma_{C^*} (G) = + b \cdot \left(\frac{G}{20}\right)^{c},
\end{equation}
\noindent where $a=3.169\times10^{-3}$, $b=0.1363$, and $c=18.46$. The catalogue user can test the filter $\abs*{C^*} < n\cdot\sigma_{C^*}$ to retain catalogue sources within $n$ reference set standard deviations. In our tests with the catalogue, we find that even relatively permissive values of $n$ such as 10 can produce cleaner CAMDs with less extreme colour indices.  However, the filter is not of general applicability.  In our analysis of the sources removed by this filter we find that $\sigma_{C^*}$ is very dependent on the reference set of sources used for its definition, and that no reference set is of universal validity. In particular, the distribution of the $C^*$ for the \gaia\ Catalogue of Nearby Stars \citep[GCNS;][]{EDR3-DPACP-81} has significantly more scatter than that of the various reference sets tested and, for example, application of the 3$\sigma_{C^*}$ filter would remove a significant fraction of these GCNS sources (43,879 sources or 22\% if we use the reference set that yielded the $\mathbf{c}$ coefficient vector provided above). 

The application of the excess flux filter can be useful for the removal of the most anomalous photometry which occurs for the subset of sources with photometric processing flags \linktogspar{phot_proc_flag}=000100. This subset of the catalogue represents 21\% of the full GBMS catalogue and 9.7\% of the abridged version, and it shows the largest $G-G_{\rm RP}$ colour index dispersion in the CAMDs. For reference, 560,345 sources in the abridged catalogue have \linktogspar{phot_proc_flag}=000100 and $\abs*{C^*} > 10\cdot\sigma_{C^*}$. Removing them eliminates most of the sources with extreme $G-G_{\rm RP}$ colour indices and 7\% of the GCNS (13,991 sources). Figure \ref{fig:appcat-100-10sigma} illustrates the effect of this filter on the abridged version of the GBMS catalogue for reference, and on the GCNS sample in particular, where it would remove sources predominantly in the main-sequence locus as defined by the calibration (\linktogspar{phot_proc_flag}=000111, with exquisite photometric quality) sources.

\subsubsection{Astrophysical parameters}
The GBMS catalogue can also be filtered according to the astrophysical parameters \cite[][]{DR4-DPACP-237,DR4-DPACP-245}. Besides filtering out sources with parameters inconsistent with being in the bottom of the main sequence (giants, subgiants, and main-sequence stars with spectral types earlier than M3\,V), more complex filters can be designed. For example, sources with $G$-band extinctions $A_G < 2$~mag and \teff$>4000$~K fall in a vertical strip in the \bpminrp CAMD with colour indices consistent with being outside the GBMS catalogue domain but included due to astrometric errors. This interpretation is supported by the values of $p$ (the output of the RF model) which concentrate at the selection boundary of $p=0.05$. However, some sources in the GBMS catalogue with inconsistent values of \teff are confirmed as members with additional information (as discussed below). We foundnd that 681,912 sources in the abridged catalogue have \teff $>$~4000 K (2\%), and 93,239 have \logg$<$ 4.5~dex (0.4\%).

\subsubsection{Scan-angle spurious signals}
The table \linktospurioussignaltable contains useful diagnostics that can help identify spurious signals introduced in the image parameter determination of the \gaia data processing, due to presence of contaminating signals in a source onboard allocated window depending on the transit scan-angle. Although the definition of hard thresholds to identify sources affected by these spurious signals is difficult, we used selection boundaries based on the recommendations in the spurious signals Sect.~15.19 of the \gaia documentation \citep{2026gdr4.reptE..15A}: \linktospurioussignalpar{phot_g_corr_exf} (should not be larger than 0.8), \linktospurioussignalpar{phot_g_corr_ipd} (its absolute value should not be larger than 0.8), \linktospurioussignalpar{phot_g_scanangle_sig24} (should not be larger than 8), and \linktospurioussignalpar{astro_scanangle_sig35} (should not be larger than 3.7). All of the provided thresholds are in the grey zone and somewhat only approximate. Their application results in a fraction of GBMS abridged catalogue sources of which photometry/astrometry is potentially affected by scan-angle dependent contamination between 0.24\% (fail all filters) and 9\% (fail any of the filters). The \linktogbmspar{scan_angle_spurious} flag identifies sources failing any of these filters.  

To conclude this section, we recommend that users carefully analyse which of the proposed filters they want to use to meet their specific objectives. One example defined to minimise the residual overdensities towards the Galactic centre and disc is the removal of sources with \linktogspar{phot_proc_flag}=000100 and $p>0.2$. Another example is the boolean flag \linktogbmspar{clean} included in the catalogue for producing cleaner versions of the CAMDs and consisting in the selection of sources in the abridged version of the catalogue (\linktogbmspar{abridged}=true) with:

\begin{itemize}
\item $p > 0.3$ 
\item \linktogbmspar{inconsistentAP}=false
\item \linktogbmspar{mg_r_med_geo} $>17.5$~mag or $\abs*{C^*} < 3\cdot\sigma_{C^*}$
\item \linktogbmspar{mg_r_med_geo} $>17.5$~mag or \linktogbmspar{dens_wd} $< 10^{-5}$~mag$^{-3}$
\end{itemize}

This filter results in 21,328,437 sources being selected (56\% of the abridged catalogue).

\subsection{Catalogue validation}
\label{ssec:cat_validation}

\subsubsection{Expected counts from \gaia simulations}
\label{sssection:cat_expected_counts}

\cite{2012A&A...543A.100R} describe the \gaia Universe Model used as the basis of the simulated \gaia catalogues published with each data release. For \gdrfour{}, the Milky Way simulations in \linktogummwtable contain 3.9 billion sources, 88.2 million of which have true (noiseless) values of $M_G$ greater than 9.5~mag and $\gmag<20.7$~mag (74 million non-WDs). The catalogue of 1484 million simulated sources (with observational noise added) available in \linktogssimtable contains 205 million sources with measured values of the parallax and \gmag\ such that $M_G > 9.5$~mag (calculated using the reciprocal of the parallax as distance estimate, which implicitly ignores sources with negative observed parallaxes; it encompasses all types of objects, including extragalactic ones with large parallax errors and approximately 400,000 WDs). For comparison, we found 323.3 million sources in the \linktogstable table (two billion sources) with $M_G > 9.5$~mag calculated in the same way, and 111 million sources when calculated with the distance posterior median. In particular, we found that {\it i)} 48.6 of the 205 million sources (23.7\%) have true $M_G > 9.5$~mag; {\it ii)} 66.3 million sources with true $M_G > 9.5$ are included in the catalogue of simulated sources; hence, 17.7 million sources ($\approx $28\% of the 66.3 millions) have parallax measurement that are negative or result in $G+5\cdot(\log(\varpi)+1) < 9.5$~mag, with 75\% of the 17.7 millions in the range between 8 and 9.5 mag; {\it iii)} 151 of the 205 million sources are Milky Way sources with true $M_G < 9.5$ but pass the selection cut due to the measurement errors and/or the effect of extinction ($\approx 74$\% contamination); and {\it iv)} the remaining sources are extragalactic sources, asteroids and other classes included in the \gaia Universe Model (additional 2.5\% contamination). 

The scale factor between the almost 1.5 billion simulated sources in \linktogssimtable and the two billion sources included in the \linktogstable table is 1.35. However, the simulated observations predict 205 million sources with $M_G>9.5$ as calculated with the reciprocal of the parallax, compared to the 323.3 million observed sources in \linktogstable fulfilling that condition (a scale factor of 1.57). This discrepancy is a sign that the na\"ive scaling does not reflect the complex selection function applied to generate the simulated observations.  

If we apply the 1.35 scaling factor after removing the approximately 400,000 WDs, we would expect to find $(66.3-0.4)\times 1.35\approx 89$ million sources with true $M_G>9.5$~mag, in line with the size of the full catalogue (probably just by a chance compensation of contamination and incompleteness). For a scaling factor of 1.57, the full catalogue would represent an 86\% of the expected number of sources.  

\subsubsection{Comparison with previous catalogues}
\label{sssec:cat_comparison}

Although there is no appropriate catalogue with the size of the GBMS, we find it important to check the completeness of the latter against existing alternatives. The first external catalogue that we compare to the GBMS is the LAMOST catalogue of M-type stars by \cite{2025ApJS..281...58L}. It contains 870,518 stars, 820,493 of which are dwarfs. After cross-matching with the \gdrfour catalogue and retaining only dwarfs with spectral type M3\, V or later, we are left with 196,580 stars. The GBMS full catalogue contains 70\% of the 196,580 dwarfs from this LAMOST catalogue fitting the criteria for GBMS membership. Hence, 58,432 (30\%) are missing from the full GBMS (16,957 have missing parallaxes in \linktogstable, or their parallaxes and $G$ magnitudes result in $M_G(\varpi) < 8$~mag; the remaining 41,475 have $M_G(r_{\rm med}) < 9.5$~mag except for 562 that lack both $G_{BP}$ and $G_{RP}$ and 9 with positions in the CAMDs that result in high values of the WD probability density). Furthermore, 8267 of the 138,148 sources in the full catalogue (6\%) are missing from the abridged version. 74\% of these 8267 have \linktogspar{astrometry_origin}=gaia\_source\_environment, 15\% have the \linktogspar{unreliable_astrometry} flag set, 12\% have fewer than ten observations in BP and RP, and 2\% have $p < 0.05$. 

We also retrieve a subset of the SDSS DR17 APOGEE Stellar Parameters and Abundances Pipeline (ASPCAP) catalogue \citep[described in ][for DR16, DR17 description in preparation]{2020AJ....160..120J} with \teff$<3500$~K (near the mode of the GBMS distribution of effective temperatures) and \logg$> 4.5$. The GBMS full catalogue contains 85.4\% of the 7936 dwarfs in this APOGEE catalogue fitting the criteria for GBMS membership (the abridged version contains 81.5\%). Sources not included in the full catalogue have missing parallaxes or $M_G < 9.5$~mag. The main reason for the exclusion of the 312 sources from the abridged version of the catalogue is the origin of the astrometry in the \linktogstable table (gaia\_source\_environment, 85\% of the cases). Approximately 10\% of the exclusions were due to the \linktogspar{unreliable\_astrometry} flag being set, and the remaining 5\% is due to an insufficient number of valid transits in the computation of the photometry. A comparison of the ASPCAP effective temperatures with those in \linktogstable shows good agreement down to  3300~K where a bias appears that reaches a value of $\approx-150$~K at 3100~K in the sense of lower GBMS temperatures. We find 41 of our APOGEE sources (thus with \teff$<3500$~K) in the abridged version of the GBMS catalogue but with {\tt \gspphot} effective temperatures near 6000~K seemingly associated with the point-like overdensity at that temperature seen in Fig. \ref{fig:cat-Kiel}. 

We then compared the GBMS catalogue with the GCNS \citep{EDR3-DPACP-81}. The GCNS contains 331,312 sources, 206,010 of which have $M_{\rm G}>9.5$ mag using their {\tt dist\_50} (distance posterior median) for calculating the absolute magnitude and a probability to be a WD less than 0.5. We found \gdrfour cross-matches in the \linktodrthreeneightable table for 295,235 GCNS sources with {\tt wd\_prob} $<0.5$, 197,129 of which have $M_{\rm G}$({\tt dist\_50}) $>= 9.5$. Therefore, there are 8883 sources that are missing because no probable match was found. The full GBMS catalogue contains 195,378 of the 197,129 sources (99\%) while the abridged catalogue contains 187,907 (95\%). Sources missing from the full catalogue are mostly due to their $M_{\rm G} < 9.5$ mag if calculated using the updated geometric posterior median derived from \gdr4 parallaxes. Of the 7471 GCNS sources in the full catalogue but missing from the abridged version, 4493 (60\%) have \gdr4 astrometry from {\tt SEAPipe}, and 2487 (33\%) have the \linktogspar{unreliable_astrometry} flag set. However, they all seem to occupy positions in the \gaia CAMDs compatible with the main sequence.

\section{The selection function}\label{sec:sel_func}

Interpreting the number of counts and occurrence rates derived from the GBMS catalogue requires a quantitative account of the probability that a source enters the sample. Following \citet{2021AJ....162..142R}, we decomposed the total selection function $\mathcal{S}_{\rm tot}$ into two independent sequential terms: 
\begin{equation}
    \mathcal{S}_{\rm tot}(\ell,b,G) = \mathcal{S}_{\textit{Gaia}} (\ell,b,G) \times \mathcal{S}_{\text{sample}} (\ell,b,G),
\end{equation}
where $\mathcal{S}_{\textit{Gaia}} (\ell,b,G)$ is the probability that a source at sky position $(\ell,b)$ with apparent magnitude $G$ enters the {\em Gaia} DR4 catalogue and $\mathcal{S}_{\text{sample}} (\ell,b,G)$ is the conditional probability that a source already in {\em Gaia} DR4 passes the selection cuts defining the GBMS sample.

The completeness of {\em Gaia} varies significantly across the sky with both position and magnitude, driven by the satellite's scanning law and source crowding in dense fields \citep[see][for \textit{Gaia} DR3]{2023A&A...669A..55C}. We determined $\mathcal{S}_{\textit{Gaia}}$ using the hierarchical Bayesian model described in \cite{2026arXiv261032551C}. For each source, {\em Gaia} records how many times it was detected (\linktogspar{astrometric_matched_transits}) out of the number of times the satellite could have observed it ($n$, defined by the scanning law). The selection probability per source $\theta$, which depends on its magnitude $G$, is then described by a Binomial distribution and estimated from fitting it to the data \citep[see][for a detailed discussion on the model]{2020MNRAS.497.4246B}. The model of \cite{2026arXiv261032551C} improves on previous approaches by treating $n$ as a free parameter to be inferred jointly with $\theta$, and constrained by the nominal scanning law. This joint inference across all magnitude bins within each sky pixel naturally absorbs the crowding effects without an explicit correction. We applied this model, described in detail by \cite{2026arXiv261032551C}, to {\em Gaia} DR4 using DR4's scanning law and data gaps available through the {\em Gaia} archive, over the full sky at HEALPix (Hierarchical Equal Area isoLatitude Pixelation of a sphere) level 5 \citep{2005ApJ...622..759G}.

The term $\mathcal{S}_{\text{sample}}$ describes the probability that a source already in {\em Gaia} DR4 satisfies the criteria to be included in the GBMS catalogue. We applied the method of \citet{2023A&A...677A..37C}, where the inclusion probability at $(\ell,b,G)$ is estimated empirically as the fraction of sources in the {\em Gaia} catalogue passing the selection criteria within cells of the observable space. This method requires no forward modelling of the {\em Gaia} data-taking process and captures all relevant effects purely from the observed rates. The implementation of this term uses the {\tt GaiaUnlimited}\footnote{\url{https://gaia-unlimited.org/}}\footnote{\url{https://gaiaunlimited.readthedocs.io/en/latest/}} Python package. The {\tt GaiaUnlimited} initiative aims at determining the \gaia survey selection function and providing corresponding data and tools.

\begin{figure}
    \centering
    \includegraphics[width=\columnwidth]{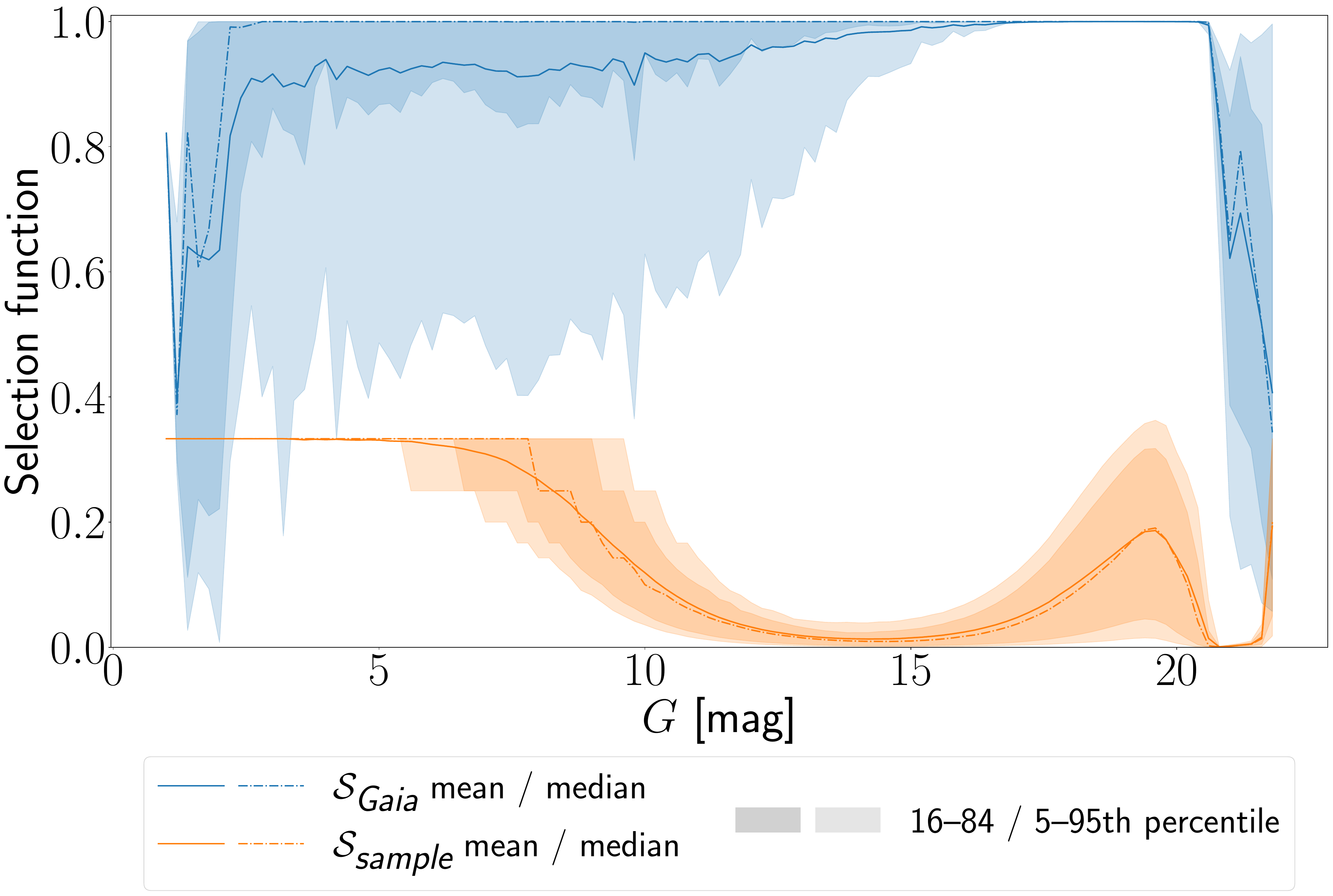}
    \caption{Sky-averaged selection function of the \textit{Gaia} DR4 source catalogue (blue) and the GBMS catalogue (orange) conditional on the source being in \textit{Gaia} DR4. For both selection functions, the solid lines represent the mean (solid) and median (dash-dotted) values, and the shaded areas represent the 16th-84th and 5th-95th percentiles.}
    \label{fig:selection_function}
\end{figure}

Figure~\ref{fig:selection_function} shows the source's selection probability for both the \textit{Gaia} DR4 source catalogue (in blue) and the GBMS catalogue (in orange), averaged over the whole sky. We observed that \textit{Gaia} DR4 is basically complete from $G \gtrsim 15$\,mag to the detection limit at $G \lesssim 21$\,mag, where it drops sharply. The median value in brighter magnitudes is still $\sim 1$, but the overall completeness decreases, dominated by a few pixels. The selection probability of the GBMS, representing the fraction of sources passing the selection criteria for the GBMS, is reliable at the faint end ($G \gtrsim 15$\,mag) where enough sources are present to provide robust statistics. For the brighter end ($G \lesssim 15$\,mag), the selection probability is progressively less informed by the data and collapses to the uninformative prior from $G \lesssim 7$\,mag. Both selection probabilities, as a function of sky position and magnitude, are released in the \linktoselectionfunctiontable. 

\section{The luminosity function}
\label{sec:lum_func}

The LF describes the number density of stars per unit absolute-magnitude interval as a function of intrinsic luminosity, or equivalently absolute magnitude. It therefore provides a way to characterise how luminosities are distributed within a stellar population, regardless of their distance or their apparent brightness in the sky. A well-constructed LF is particularly important for studying the poorly constrained population at the bottom of the main sequence, where stars are intrinsically faint, leading to low detection rates.

Our analysis is based on the abridged GBMS sample (Sect. \ref{ssec:cat_sel}), which contains 37.9 million objects. To account for spatial variations in the depth of \textit{Gaia} observations, a limiting apparent magnitude, $m_{\rm lim}$, is assigned independently for each HEALPix pixel on the sky. 
It is derived from the selection function presented in Sect. \ref{sec:sel_func} and corresponds to a completeness level of 95\%. It varies across the sky depending on the underlying interstellar matter distribution and \textit{Gaia}’s sensitivity in a given direction. The resulting $m_{\rm lim}$ distribution has a median $\sim$ 20.47 mag and spans the range 19.25--20.79 mag.

For each source, we calculated the absolute magnitude in the $G$-band, $M_G$, from the mean apparent magnitude, \gmag\,, and the median value of the geometric-distance posterior. We then used the $m_{\rm lim}$ assigned to the corresponding HEALPix pixel to determine the maximum distance, $d_{\rm max}$, at which the source would remain observable in the $G$-band. We excluded sources with $m_G > m_{\rm lim}$.

We obtained the LF for the sample using the generalised volume method \citep{felton1976, tinney1993}. This method accounts for the decrease in stellar density with increasing distance above the Galactic plane \citep[Eqn. 9 and 10 in][]{EDR3-DPACP-81}. For each source, we estimate the maximum generalised volume over which it could have been observed, $\mathcal{V}_{\rm max}$, at a given $M_G$ and $m_{\rm lim}$. The LF in each $M_G$ bin, $\phi $, is obtained as, $\phi = \sum_i \frac{1}{\mathcal{V}_{{\rm max},i}}$, where the sum extends over all sources in that bin. We also applied a full Bayesian derivation of the LF including 103 million additional sources with $8 < M_G <9.5$~mag, but the resulting LFs (Bayesian and non-Bayesian) were indiscernible. 

\begin{figure}[!htb]
\center{\includegraphics[width=0.5\textwidth]{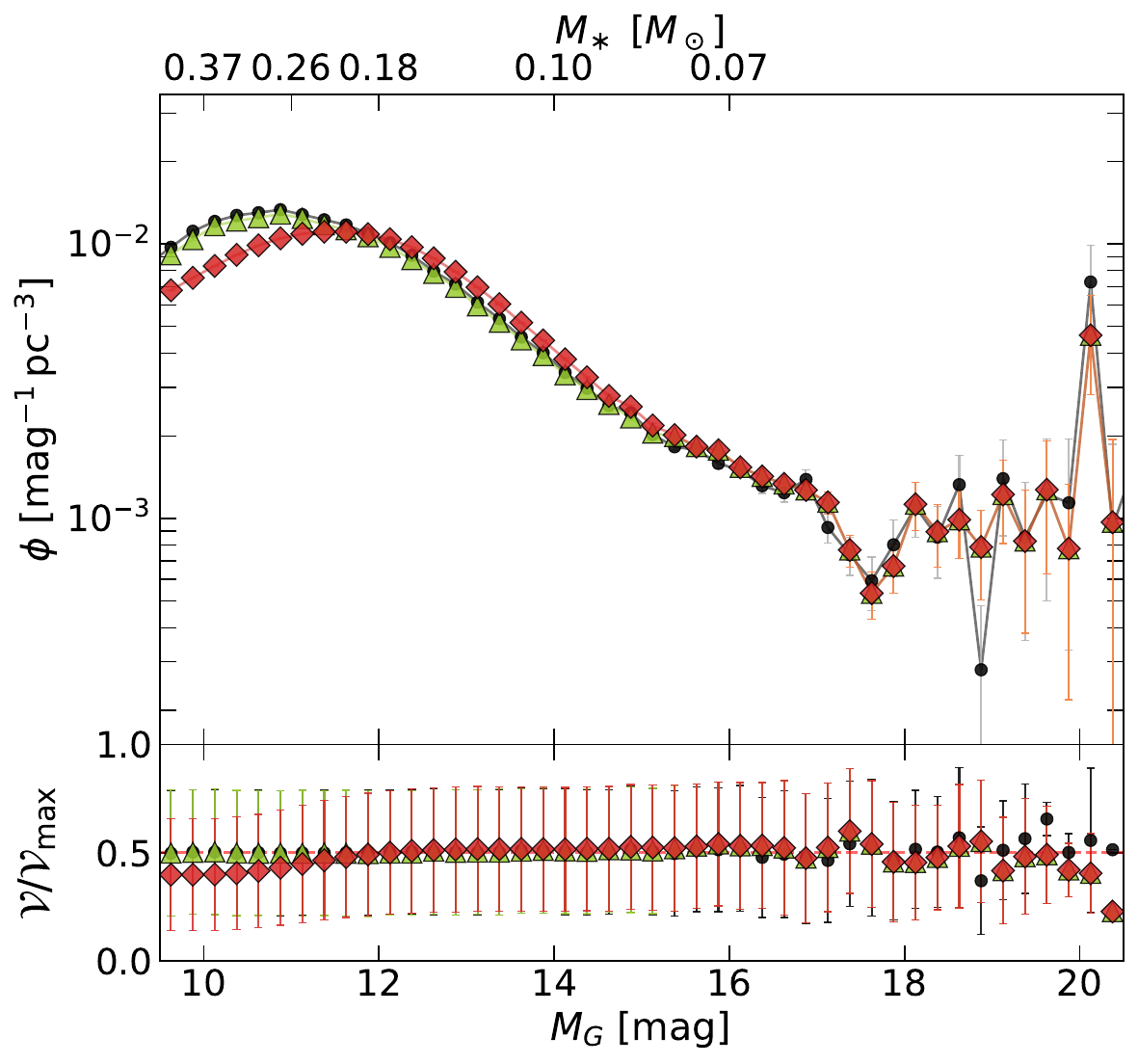}} 
\caption{{\textit{Top panel:}} LFs for the abridged GBMS catalogue. The LF for the full catalogue and for sources within 100 pc are shown in red and green, respectively. The GCNS LF is shown in black for comparison. The corresponding stellar-mass scale is shown along the upper axis. 
{\textit{Bottom panel:}} Mean $\mathcal{V}/\mathcal{V}_{\rm max}$ for the corresponding LFs.
}
\label{fig:lf}
\end{figure}

\begin{figure}
\center{\includegraphics[width=\columnwidth]{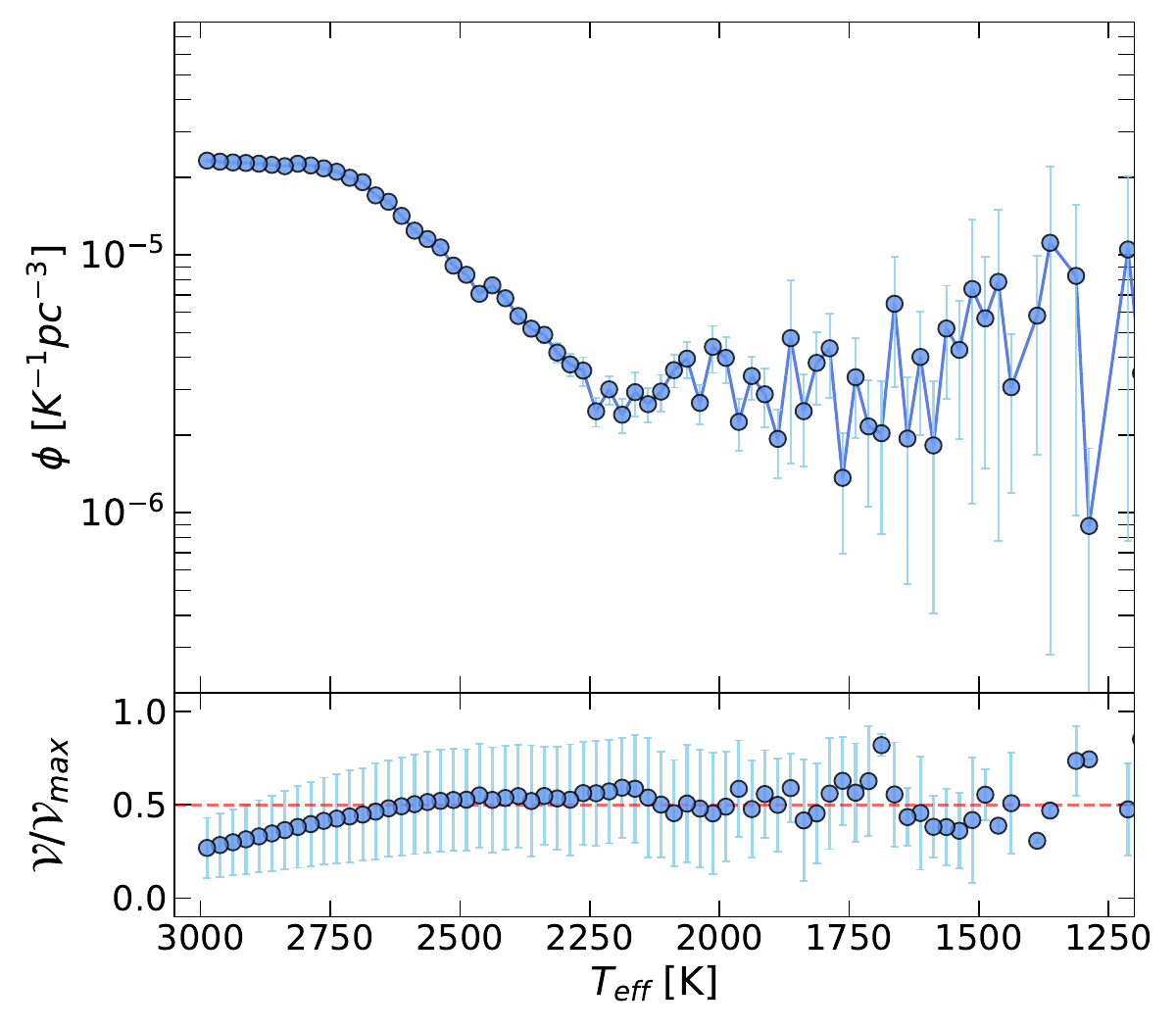} } 
\caption{\emph{Top panel:} Number density of GBMS sources (abridged catalogue) per unit effective temperature plotted as a function of $T_{\rm{eff}}$. 
\emph{Bottom panel}: Mean $\mathcal{V}/\mathcal{V}_{\rm max}$ ratio plotted as a function of $T_{\rm{eff}}$ for the corresponding samples. 
}
\label{fig:phi_teff}
\end{figure}

Figure~\ref{fig:lf} presents the LFs of the abridged GBMS catalogue. For comparison with GCNS, we also present the LF for the subsample of the abridged catalogue, located within 100 pc. The stellar mass corresponding to the $M_{G}$, derived using the \textit{Gaia} DR4 mass-magnitude relation \citep{DR4-DPACP-234}, is denoted in the upper margin of the top panel. 
In the bottom panel of the figure, we show the mean $\mathcal{V}/\mathcal{V}_{\rm max}$ in $M_{G}$ bins, where $\mathcal{V}$ is the generalised volume at the object's original distance. This statistic should approach 0.5 for a complete sample consistent with the adopted density model.  

The GBMS LF within 100\,pc agrees well with the GCNS LF, whereas the LF without a distance limit exhibits some differences. 
At the faint end ($M_G \gtrsim 18$), the GBMS LF is more stable and has smaller uncertainties than the GCNS LF, likely owing to the improved astrometric precision of the \textit{Gaia} DR4 data. Similar fluctuations are also apparent in the $\mathcal{V}/\mathcal{V}_{\rm max}$ distributions. The two samples agree well at intermediate magnitudes, although the GBMS LF shows a slight excess over the range $13 \lesssim M_G \leq 15$\,mag. 

At the bright end, the GBMS LF falls below the GCNS LF. This behaviour is likely caused by incompleteness introduced by the astrometric-quality selection. Intrinsically bright stars should remain observable to larger distances, but a fraction of these distant sources is removed because of poor astrometric quality. When the GBMS LF is examined using volume-limited samples, no further decline is observed beyond distances of approximately 1 kpc, indicating that the adopted selection does not add substantial numbers of sources at larger distances. 

A prominent dip is observed in the LF between $M_G = 16.5$\,mag and $M_G = 18.5$\,mag. Faintward from this dip, near the lower magnitude limit of the LF ($M_G = $18--20\,mag), we observe localised oscillations. This regime approaches the limit of survey completeness and the amplitudes of the variations are within the local Poisson uncertainties. 

At the maximum angular resolution of \gaia, $0.15\,\arcsec$ \citep{DR4-DPACP-208}, closely separated multiple objects are blended into single sources. Although, the NSS solutions recover some of these unresolved systems, many remain undetected. \gaia\ astrometric selection criteria are found to be insufficient to filter out all of them \citep{leblanc2026,2025A&A...693A.228C}. These selection effects must be incorporated when comparing the observed LF with simulations. 

In order to test whether the observed dip  is an artefact of unresolved binarity, we examine its persistence after applying more stringent astrometric quality cuts, \linktogspar{ipd\_frac\_multi\_peak} $= 0$ and \linktogspar{RUWE} $< 1.4$. While these criteria reduce the overall normalisation of the LF, the morphology of the dip remains unchanged. Furthermore, empirical binary fractions drop sharply in this faint regime \citep[$M_G > 16$\,mag;][]{leblanc2026}, limiting the possibility for hidden companions to erase or reshape this feature.
The region of the LF faintward from $M_G=16$\,mag is further discussed in Sect.~\ref{ssec:substellar}.

\subsection{Stellar number density as a function of $T_{\rm{eff}}$}
\label{subsec:phi_vs_Teff}

Of the $\sim 37.9$ million objects in the GBMS abridged catalogue, the \linktoapxptable table provides $T_{\rm eff}$ estimates from the {\tt \espucd} module for $\sim 1.6$ million objects, spanning approximately $1000$--$3000$~K, and from {\tt \gspphot} for $\sim 26$ million objects, spanning $\sim$ $2500$--$35,000$~K. In addition, the \linktoaprvstable table provides General Stellar Parametrizer from Spectroscopy (\texttt{\gspspec}) $T_{\rm eff}$ estimates for approximately 140 thousand objects, spanning $\sim$ $3000$--$16,000$~K. In this subsection, we explore the stellar number density as a function of $T_{\rm{eff}}$ (LF--$T_{\rm{eff}}$ henceforth). We constructed the LF--$T_{\rm{eff}}$ using a generalised volume estimator, similar to the one adopted for the classical LF described in Sect. \ref{sec:lum_func}. However, in this case, sources were grouped into $T_{\rm{eff}}$ bins rather than $M_G$ bins. We adopted equal-width bins of 25~K for the {\tt \espucd}. We do not present a LF as a function of \texttt{\gspspec} $T_{\rm eff}$ here as the number of sources with \texttt{\gspspec} $T_{\rm eff}$ values is substantially smaller than the number with {\tt \gspphot} or {\tt \espucd} $T_{\rm eff}$. The LF as a function of {\tt \gspphot} is also omitted due to the fluctuations caused by incompleteness in the analysed $T_{\rm{eff}}$ range. Following the \gdr{4} documentation, we retained only {\tt \espucd} estimates satisfying \linktoapxppar{flags_espucd}$\neq 3$, resulting in a quality-selected sample of approximately 700 thousand objects. 

 The top panel of Fig. \ref{fig:phi_teff} displays $\phi$ as a function of {\tt \espucd} $T_{\rm{eff}}$, while the bottom panel showcases the corresponding $\mathcal{V}/\mathcal{V}_{\rm max}$, with indications of incompleteness towards the hot boundary due to the {\tt \espucd} quality requirements.
We derived the distribution presented here using a selection function defined in \gmag\ rather than directly in $T_{\rm{eff}}$. Consequently, the accessible volume assigned to each source is determined from the $G$-band magnitude limit. For the quality-selected {\tt \espucd} sample, the mean $\mathcal{V}/\mathcal{V}_{\rm max}$ remains close to the expected value of 0.5. We emphasise that this LF has not been corrected for incompleteness arising from the limited availability of $T_{\rm eff}$ estimates within the GBMS sample or from the quality-flag selection applied to the {\tt \espucd} sample.

\subsection{Luminosity functions in moving groups}
\label{subsec:lf_and_ages}

We used \texttt{BANYAN~$\Sigma$} {\citep{gagne2018, gagne2026}} 
to identify candidate members of several moving groups in the GBMS catalogue.  
Since moving groups are generally younger than the field population, their members are expected to be brighter at a fixed mass, and their LFs may therefore differ from that of the field-dominated sample. The details of the membership probability calculations can be found in Appendix \ref{app:banyan}.

To assess this effect, we computed the LFs of three moving groups: Ursa Major corona, Octans-Near association, and Crius 203. We selected these groups based on the relatively large numbers of high-probability members they contain, the sufficiently nearby distances ($d \sim 100\,{\rm pc}$) to provide broad coverage of $\sim$9.5--19\,mag in $M_G$, and the distinct ages they span. Their properties are listed in Table~\ref{tab:4moving-groups}. The number of stars with (\texttt{best\_prob} $\geq 0.9$) were counted in $M_G$ bins, after applying $m_{\rm lim}$ cuts for 95\% completeness.

\begin{table}[tb]
\centering
\caption{Main parameters of the three moving groups selected for LF construction. }
\label{tab:4moving-groups}
\begin{tabular}{lcccc}
\hline\hline
Association & Age & $d$ & Count & $\mathcal{V}$ \\ 
 & [Myr] & [pc] & & [pc$^3$]  \\ 
\hline
Octans-Near & 55 & 57 & 1968 & 142,288 \\
Corona-Ursa Major &  414 &  114 &  18,136 & 555,547 \\ 
Crius 203 &  670 & 59 & 2631 & 89,373 \\ 
\hline
\end{tabular}
\end{table}

We computed the LFs of these groups differently from those of the abridged GBMS catalogue, which is dominated by field stars. Instead of applying the $\mathcal{V}_{\rm max}$ method, we computed the luminosity distribution of each group and normalised it by the volume of the ellipsoid associated with the group model used by \texttt{BANYAN~$\Sigma$}. Specifically, we used the ellipsoidal volume enclosing a probability of 0.683 for the corresponding three-dimensional Gaussian model, analogous to the probability enclosed by a one-standard-deviation interval in a one-dimensional Gaussian distribution. For Ursa Major corona, which is represented by 20 Gaussian components, we accounted for the overlap between ellipsoids and subtracted it from the total volume. The estimated volumes are listed in Table~\ref{tab:4moving-groups}.

\begin{figure}[tb]
\center{\includegraphics[width=0.5\textwidth]{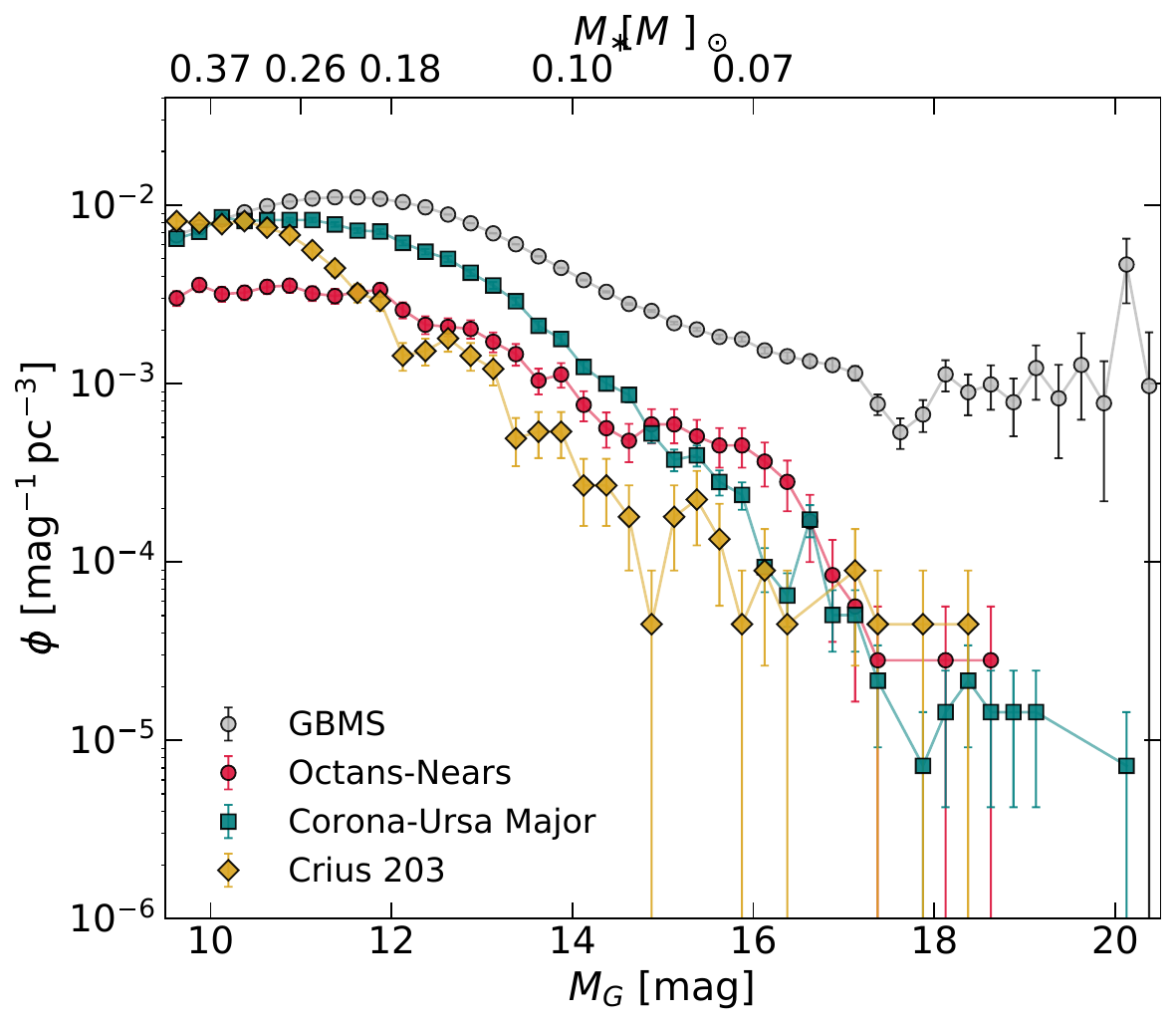}}  
\caption{
Candidate-member LFs for three representative stellar groups of distinct ages compared with the (abridged) GBMS LF (shown in grey). 
}
\label{fig:lf_groups}
\end{figure}

Figure~\ref{fig:lf_groups} shows the LFs of the three selected moving groups, Ursa Major corona, Octans-Near association, and Crius 203.
The GBMS LF is also shown as a reference for the field-dominated population. The group LFs show deviations from the GBMS LF, especially at the faint end. The most populous group, Ursa Major corona, shows a dip around $M_G \ \sim 18$\,mag, similar to the field LF, while less populous Octans-Near and Crius 203 do not have a sufficient number of candidate members near the faint end to discern such trends.  

The number of members identified across the three groups is quite large. If confirmed through future spectroscopic or radial velocity (RV) follow-up measurements, these candidate populations represent a major step forward in mapping the low-mass distribution in these systems of various ages. However, differences in sample size, spatial extent, extinction, and internal distance spread currently introduce additional uncertainties in the LF. Contamination by field stars, incomplete recovery of genuine members, and the current omission of RVs in the  membership determination may also affect the inferred distribution. Therefore, the LFs presented here should be interpreted as empirical distributions of candidate member populations rather than as a measurement of their intrinsic LFs. The difference between the groups cannot yet be interpreted solely as an evolutionary sequence.

\section{Stellar activity across the Jao gap}\label{sec:Jaogapandactivity}

In this section, we investigate the fine structure of the lower
main sequence in \gdr{4} and its relationship with stellar
magnetic activity. We examine the distributions of chromospheric
emission, stellar rotation, rotational modulation, and flares
around the Jao gap.

\subsection{The Jao gap}\label{ssec:MS_substruct}

\begin{figure*}
\includegraphics[width=1.0\textwidth]{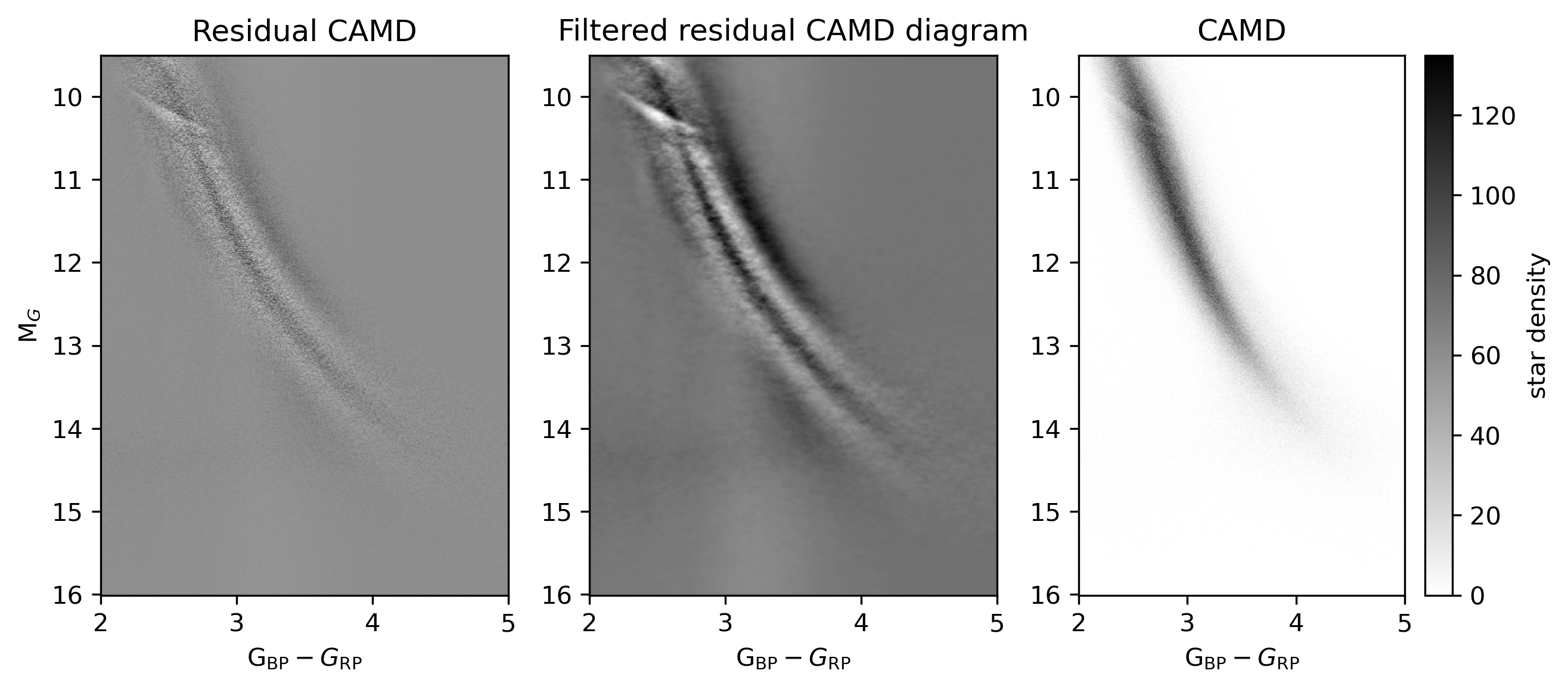}
  \caption[]{Fine structure of the lower main sequence in the \gaia\ DR4 CAMD (subsample of the abridged GBMS catalogue). {\it Left}: Residual CAMD obtained after subtracting, for each colour bin, a skew-Gaussian model of the vertical stellar distribution. {\it Middle}: Band-limited residual CAMD after applying a first-order Butterworth low-pass filter \citep{Butterworth1930} with $D_0=100$ in Fourier space.  {\it Right}: Smooth model of the lower main sequence used for the subtraction. We constructed the CAMDs using 1,215,826 \gaia\ DR4 stars with a bin size of 0.01×0.01 mag in the $(G_{\rm BP}-G_{\rm RP}, M_{G})$ plane.}
  \label{fig:substructures}
\end{figure*}

To investigate the fine structure of the lower main sequence, we followed the image-processing approach introduced by \citet{2020AJ....160..102J}. The analysis was performed on a sample of 1,215,826 stars selected from the abridged version of the GBMS catalogue, limiting distances to 200\,pc. The significantly larger sample size and improved photometric precision of DR4 allow the morphology of the lower main sequence to be investigated at unprecedented detail.

We constructed a CAMD in the $(G_{\rm BP}-G_{\rm RP}, M_{G})$ plane using square bins of 0.01 mag in both colour and absolute magnitude. For each colour bin, we modelled the distribution in absolute magnitude with a skew-Gaussian profile. Unlike previous implementations, the centroid of the distribution was not fitted independently in each colour slice. Instead, we obtained an initial estimate of the ridge line from the individual fits which we subsequently represented using a cubic B-spline as a smooth function of colour. During the final optimisation, we kept the centroid fixed to the spline value, while the remaining profile parameters were adjusted independently in each colour bin. This procedure suppresses artificial column-to-column fluctuations of the ridge position and considerably reduces the vertical striping that otherwise appears in the residual CAMD.

We obtained the residual image by subtracting the fitted smooth distribution from the observed CAMD. Following \citet{2020AJ....160..102J}, the residual image was zero-padded to a 1200×1200 array and transformed into Fourier space, where a first-order Butterworth low-pass filter with cutoff frequency $D_0=100$ was applied. We then transformed the filtered image back into the spatial domain to enhance coherent structures while suppressing pixel-scale noise.

Figure~\ref{fig:substructures} presents the observed CAMD, the residual image, and the Fourier-enhanced residual map. The Jao gap is immediately recovered as the dominant feature, with a morphology and orientation fully consistent with previous studies. The feature appears as a narrow under-density extending diagonally across the main sequence and is clearly distinguished from the surrounding stellar distribution. The Fourier-enhanced image reveals a sequence of nearly parallel structures on either side of the gap, confirming that the lower main sequence is not described by a single smooth stellar locus.

Compared with the DR2 analysis of \citet{2020AJ....160..102J}, the present DR4 results exhibit a substantially smoother residual background, reflecting both the larger stellar sample and the improved determination of the main-sequence ridge. The use of a spline-constrained centroid removed most of the spurious vertical artefacts produced by independent slice-by-slice fitting, allowing the dominant morphological features to emerge more clearly. Although weaker structures remain close to the noise level, the principal discontinuity associated with the Jao gap is recovered with high significance, demonstrating that it is an intrinsic property of the nearby low-mass stellar population rather than an artefact of the data reduction or fitting procedure.

The enhanced residual map provides a convenient framework for investigating how stellar properties vary across the fine structure of the lower main sequence. In Sections \ref{ssec:ChromoActivity} and \ref {ssec:variability} we use this representation to examine the behaviour of chromospheric and photospheric activity, stellar rotation, and flare energy  across the Jao gap.

\subsection{Chromospheric activity}\label{ssec:ChromoActivity}

\begin{figure}
\includegraphics[width=0.48\textwidth]{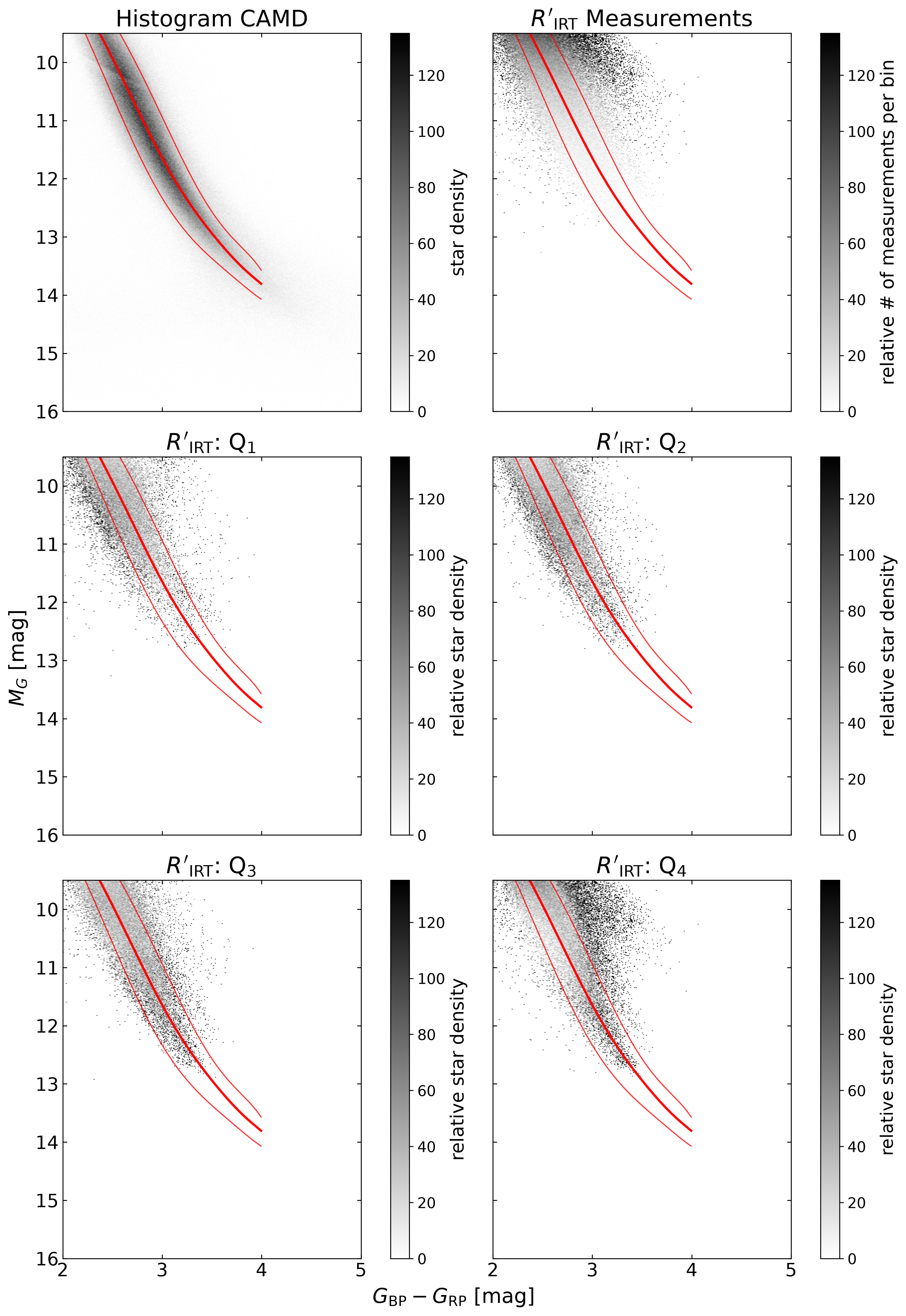}
  \caption[]{Distribution of the chromospheric activity across the bottom of the main sequence (subsample of the abridged GBMS catalogue). {\it Upper left}: CAMD of the \gaia\ DR4 sample. {\it Upper right}: Fraction of stars with reliable $R'_{\rm IRT}$  measurements (150,208 stars) relative to the total stellar population in each colour--magnitude bin. {\it Lower panels}: Relative fractions of stars in the four quartiles ($Q_1$--$Q_4$) of the $R'_{\rm IRT}$ distribution normalised to the total number of stars with activity measurements in each bin. 
  All panels use bins of $0.01\times0.01$ mag in colour and absolute magnitude. The red curves show the main-sequence ridge, and its upper and lower envelopes were adopted from \citet{2023AJ....166...63J}}.
  \label{fig:chromoActivity}
\end{figure}

To investigate the relationship between chromospheric activity and the fine structure of the lower main sequence, we analysed the \ion{Ca}{ii} infrared triplet activity index $R'_{IRT}$ (\linktoapemissionpar{activityindex}) derived by the \espcs (Extended Stellar Parametrizer -- Cool Stars) pipeline from \gaia\ Radial Velocity Spectrometer (RVS) spectra \citep[][and \gaia \href{https://gea.esac.esa.int/archive/documentation/GDR4}{documentation}]{DR3-DPACP-175,DR4-DPACP-237}. A total of 150,208 stars with reliable $R'_{\rm IRT}$ measurements (out of 997,464 selected stars within 200\,pc pertaining to the abridged GBMS catalogue) fall within the colour--absolute magnitude region investigated in this section.

Figure~\ref{fig:chromoActivity} summarises the distribution of the activity measurements. The upper-left panel shows the CAMD of the complete stellar sample, illustrating the morphology of the lower main sequence and the location of the Jao gap. The upper-right panel presents the fraction of stars with available $R'_{IRT}$ measurements relative to the total stellar population in each colour--absolute magnitude bin. As expected from the \gaia\ RVS selection function, the sampling is highly non-uniform, with the highest completeness occurring along the brighter portion of the lower main sequence and decreasing rapidly towards fainter magnitudes. This behaviour reflects the magnitude dependence of the RVS observations rather than any intrinsic stellar property. Although both panels use the same binning, the approximately sevenfold smaller sample of stars with activity measurements produces greater statistical fluctuations, giving the upper-right map a more granular appearance.

We divided the $R'_{\rm IRT}$ measurements into four equally populated quartiles. Their boundaries, $8.68\times10^{-6}$, $1.52\times10^{-5}$, and $2.18\times10^{-5}$, correspond to the empirical 25th, 50th, and 75th percentiles of the selected sample, rather than to predefined physical activity thresholds. The lower panels show the fraction of measured stars belonging to each quartile in every CAMD bin. This normalisation accounts for the local number of available activity measurements and substantially reduces the influence of the non-uniform RVS sampling.

A systematic variation of chromospheric activity is observed along the lower main sequence. Within the region enclosed by the red curves in Fig.~\ref{fig:chromoActivity}, the stellar overdensity progressively shifts towards higher $M_G$ (lower luminosity) with increasing activity, from the lowest ($Q_1$) to the highest ($Q_4$) quartile. The intermediate quartiles show a gradual displacement between these extremes. This trend along the main sequence is superimposed on a variation towards bluer colours across the sequence, particularly evident among the most active stars.

The $Q_4$ panel also reveals a concentration of highly active sources above the main-sequence ridge. Their location is compatible with young overluminous stars, potentially including pre-main-sequence objects, although unresolved binaries may also contribute. Their nature cannot be established from the CAMD and chromospheric activity alone.

The redistribution of chromospheric activity occurs over the same region of the CAMD occupied by the Jao gap, but is not confined to the narrow photometric under-density itself. Instead, the relative populations of the four quartiles vary progressively across a broader region of the lower main sequence, with no evident sharp discontinuity at the gap. Since we normalised the quartile fractions to the local number of stars with measured $R'_{\rm IRT}$, this behaviour is not simply a consequence of the strong spatial variations in RVS completeness.

These results complement previous investigations of magnetic activity across the Jao gap. \citet{2023AJ....166...63J} reported a sharp decline in the incidence of H$\alpha$ emission across the gap using 640 M dwarfs, whereas \citet{2025AJ....169..144J} found no corresponding discontinuity in near-ultraviolet emission. Our much larger sample provides a complementary view through the continuous distribution of \ion{Ca}{ii} infrared triplet emission. The apparently different results are not necessarily inconsistent: H$\alpha$ emission incidence and $R'_{\rm IRT}$ probe different aspects and levels of chromospheric activity. The latter reveals a gradual redistribution of activity across the lower main sequence rather than a sharp separation between distinct activity populations.

In the following section, we show that independent \gaia\ DR4 diagnostics of magnetic activity—stellar rotation, spot-induced photometric modulation, and flare occurrence—display the same systematic behaviour, indicating that the observed redistribution is a general property of stellar magnetism rather than a peculiarity of the \ion{Ca}{ii} infrared triplet.

\subsection{Stellar variability}\label{ssec:variability}

\begin{figure*}
\includegraphics[width=1.0\textwidth]{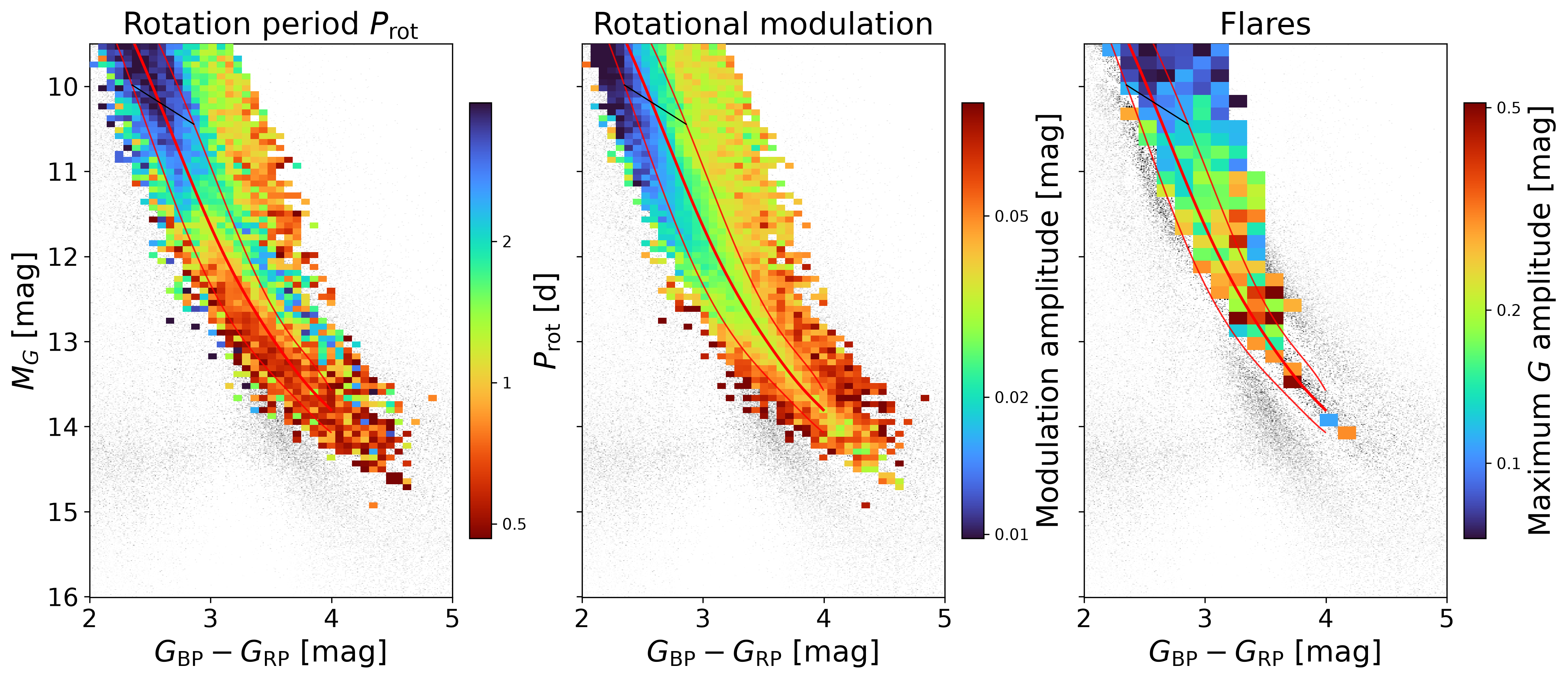}
  \caption[]{
  \gaia\ DR4 rotation and variability across the lower main sequence (subsample of the abridged GBMS catalogue). Panels show binned median rotation periods (left), rotational modulation amplitudes (centre), and maximum $G$-band flare amplitudes (right). Bin sizes are $0.07\times0.07$ mag for rotation and modulation and $0.15\times0.15$ mag for flares, with at least five measurements per bin. Red indicates shorter periods or larger amplitudes. The grey background shows the CAMD; red curves mark the main-sequence ridge and envelopes from \citet{2023AJ....166...63J}, and the black line indicates the Jao gap.
  }
  \label{fig:JaoCMD_ProtModAmplFlares}
\end{figure*}

We next investigate whether the chromospheric activity patterns are accompanied by corresponding changes in stellar rotation and photometric variability. We used the \gaia\ DR4 rotational modulation catalogue \citep{DR4-DPACP-305} and the flare catalogue \citep{Distefano2026GaiaFlares}.

Figure~\ref{fig:JaoCMD_ProtModAmplFlares} presents the distribution of 106,271 stars with measured rotational periods (\linktorotmodpar{best_rotation_period} , left panel), the corresponding photometric modulation amplitudes (\linktorotmodpar{mean_fit_amplitude}, middle panel), both in the \linktorotmodtable table, and 4432 stars with detected flare events (\linktoflaringpar{flare_g_amplitude}, right panel) in the \linktoflaringtable table. 
To reduce the overlap of individual measurements and highlight spatial trends, the panels display the median value of each observable in colour--magnitude bins. We omitted bins containing fewer than five measurements. We used $0.07\times0.07$ mag bins for rotation periods and modulation amplitudes, and larger $0.15\times0.15$ mag bins for the substantially smaller flare sample. The colour scales were oriented consistently, with red indicating shorter rotation periods or larger variability amplitudes.

The rotation-period distribution exhibits a systematic gradient across the lower main sequence. Among stars with measured periods, faster rotators preferentially occupy the less luminous (higher $M_G$) side of the sequence, whereas longer periods are more common towards its more luminous side. This behaviour qualitatively resembles the redistribution of chromospheric activity described in Sect.~\ref{ssec:ChromoActivity}.

Previous investigations of M-dwarf rotation and magnetic activity have revealed a broad mass-dependent distribution of rotation periods, extending from less than one day to more than 100 days, with distinct populations of fast and slow rotators \citep{2011ApJ...727...56I,2016ApJ...821...93N}. The connection between rotation and chromospheric activity has also been established through H$\alpha$ measurements \citep{2017ApJ...834...85N} and further investigated using photometric and spectroscopic activity indicators in the CARMENES survey \citep{2019A&A...621A.126D,2024A&A...684A...9S}. These studies provide the context for interpreting the \gaia\ DR4 measurements, which predominantly sample relatively fast rotators. Our analysis addresses a complementary question: how the observed rotation and activity diagnostics are distributed across the fine structure of the lower main sequence, particularly in the vicinity of the Jao gap.

An important limitation is that the \gaia\ rotation sample is strongly dominated by periods shorter than approximately 10\,d. Consequently, a substantial population of slowly rotating M dwarfs is not represented, or is strongly under-represented, in the left panel of Fig.~\ref{fig:JaoCMD_ProtModAmplFlares}. Ground-based surveys, particularly MEarth, have demonstrated that M dwarfs span a much broader range of rotation periods, extending to several tens or even more than 100\,d
\citep{2016ApJ...821...93N,2024A&A...684A...9S}. More recent large-scale measurements from the TESS All-Sky Rotation Survey \citep{2026ApJS..284...75B} further illustrate the importance of accounting for survey selection functions and the reliability of photometric period determinations. Period aliases and harmonic ambiguities remain important considerations when interpreting such catalogues.

The observed gradient in the \gaia\ sample is therefore representative of the detected rotators and should not be interpreted as a complete characterisation of the underlying rotation-period distribution. In particular, the absence of an apparent sharp transition at the Jao gap does not exclude a different behaviour among the undetected slow rotators.

The rotational modulation amplitudes show a broadly similar spatial pattern. Larger amplitudes are preferentially found towards the less luminous side of the sequence, where shorter rotation periods and higher chromospheric activity levels are also observed. Rotational modulation is generally associated with starspots and depends on their coverage, contrast, and longitudinal distribution, as well as stellar inclination. The agreement with the $R'_{\rm IRT}$ distribution is therefore consistent with a common magnetic origin, although modulation amplitude is not a direct measure of magnetic field strength.

The flare sample \citep{Distefano2026GaiaFlares}, although considerably smaller, follows the same general pattern. The most energetic flare events are preferentially associated with stars located on the less luminous side of the lower main sequence, where the highest levels of chromospheric activity and the shortest rotation periods are also observed. The limited number of flare detections and the strong observational selection effects affecting flare detectability preclude a detailed statistical analysis; nevertheless, the observed distribution is qualitatively consistent with the behaviour inferred from both $R'_{\rm IRT}$ and rotational modulation.

\subsection{Synthesis of the magnetic activity diagnostics}
\label{ssec:activity_synthesis}

The combined distributions of $R'_{\rm IRT}$, rotation periods, rotational modulation amplitudes, and flare amplitudes provide complementary diagnostics of stellar magnetism near the Jao gap. Although these observables probe different manifestations of magnetic activity and are affected by different selection functions, they show broadly consistent spatial trends. The less luminous side of the lower main sequence is preferentially populated by stars with stronger chromospheric emission, shorter detected rotation periods, and larger photometric variability amplitudes.

This correspondence is consistent with the established connection between stellar rotation, magnetic activity, and angular momentum evolution. The classical study of \citet{1972ApJ...171..565S} established the decline of stellar rotation and chromospheric emission with age in solar-type stars, while subsequent observations have extended the rotation--activity connection to the M-dwarf regime.

The most direct evidence of the behaviour of magnetic activity across the Jao gap comes from the large $R'_{\rm IRT}$ sample, which reveals a progressive redistribution of chromospheric activity across the lower main sequence. The rotation and variability diagnostics support this interpretation qualitatively, although their selection effects prevent an equally strong conclusion from being drawn independently from each sample.

Taken together, these results suggest that the Jao gap is embedded within a broader transition in the magnetic properties of low-mass stars, rather than marking a sharp boundary between two distinct activity regimes. This interpretation provides an observational connection between the fine structure of the lower main sequence and the evolution of stellar magnetism near the transition to complete convection.

The absence of an abrupt change in the observed activity distributions across the Jao gap does not contradict previous evidence of distinct rotational and magnetic activity regimes among M dwarfs \citep{2017ApJ...834...85N,2019A&A...621A.126D,2024A&A...684A...9S}. Rather, it indicates that these regimes do not manifest themselves as a sharp spatial discontinuity in the chromospheric activity distribution across the gap.

\section{Multiplicity}\label{sec:multiplicity}

Low-mass stars ($M_* \simeq 0.1$--$0.6$ M$_\odot$; M0--M6\,V) and very low mass stars ($M_* \leq 0.1$ M$_\odot$; M7\,V and later) in the field have multiplicity frequencies that typically range from $22^{+6}_{-4}\%$ to $26\pm3\%$, respectively, which are either estimated from a Bayesian analysis of several input surveys accounting for survey incompleteness \citep{2007ApJ...655.1095A, 2013ARA&A..51..269D}
or from modern volume-limited samples with near-perfect completeness \citep{1997AJ....113.2246R, 2004ASPC..318..166D, 2012AJ....144...64D,2019AJ....157..216W,leblanc2026}, whereas T- and Y-type stars are generally found to have lower multiplicity frequencies \citep{10.1093/mnras/sty1682}.
Furthermore, a ratio of $21\%$ of higher-order multiple to binary systems is seen in low-mass stars \citep{2005nlds.book.....R}.
Here we show results from the search for wide binaries and higher-order multiples in the GBMS abridged catalogue in systems with components that were spatially resolved by \gaia\ 
(corresponding to angular separations $>$ $0.15\arcsec$, \citealt{DR4-DPACP-208}). The \linktomultiplestable table in the \gdrfour archive contains the binary/multiple candidates found in this section. 

\subsection{The selection}
We obtained the binaries and higher-order multiples by matching the abridged version of the GBMS catalogue against the two billion sources in the \linktogstable table and adopting the following selection cuts for the two components:
\begin{itemize}
\item Angular separation, 
$ {\frac{\theta}{{\rm arcsec}}} \leq 100 \times {\frac{\parallax}{{\rm mas}}}$,
where $\parallax$ is the \linktogspar{parallax} of the GBMS source.
\item Parallax differences,\\
$|\parallax_1 - \parallax_2| < {\rm max}\left[1 \mas, 3 \sqrt{\sigma^2_{\parallax_1} + \sigma^2_{\parallax_2} }\right]$. 
\item Proper motion differences,
$\Delta \mu < 0.2\cdot \mu_1$, where $\mu_1$ is the proper motion of the GBMS catalogue star, $\Delta \mu = \left[(\mu^*_{\alpha,1} - \mu^*_{\alpha,2})^2 + (\mu_{\delta,1} - \mu_{\delta,2})^2\right]^{1/2}$, and $\mu^*$ represents $\mu_{\alpha}\cdot\cos(\delta)$.
\item Proper motion directions,
$\Delta \psi < 18\degree$, calculated from the dot-product of the proper motions.
\end{itemize}

We performed the matching using ADQL queries for a segmentation in parallax of the abridged GBMS catalogue and applying the selection cuts listed above. After cleaning  we find 2,115,396 binary candidates and 2,887,258 higher-order multiple candidates (triples and quadruples with multiplicity $\leq$ 4) within 500\,pc.
We applied this 500\,pc limit to reduce chance alignments, which dominate the candidates beyond this limit \citep{2021MNRAS.506.2269E}.

\subsection{Chance alignment probabilities}
We estimated the chance alignment probability following \cite{2007AJ....133..889L} as developed by \cite{2021MNRAS.506.2269E}. First, we produced an artificial comparison catalogue by applying a small shift in the right ascension of each GBMS entry. 
This preserves chance alignment statistics as the source density does not change significantly.
We then calculated the probability by comparing the Gaussian kernel density estimates (KDE) in a 7-dimensional space (as described below) of binary candidates, $N$, and chance alignments from the shifted catalogue at the same point in space. More details can be found in \cite{2021MNRAS.506.2269E}. Here we touch upon the salient points. The seven dimensions are (1) angular separation, (2) distance, (3) parallax difference uncertainty, (4) local sky density, (5) tangential velocity, (6) parallax difference over error, and (7) proper motion difference over error. 
As in \cite{2021MNRAS.506.2269E}, we re-scale these quantities to have similar, order-unity dynamic range before fitting KDEs to the binary and higher-order multiple candidates and the corresponding chance alignment distributions.
We obtained the probability as the ratio of $N$ at a position $\vec{x}$ in the 7D space for the chance alignments to that for the binary candidates:
\begin{equation}
R(\vec{x}) = N_{\rm chance}(\vec{x})/N_{\rm candidates}(\vec{x}).
\end{equation}
To reduce the noise in the chance-alignment KDE, we produced three different realisations of the artificial comparison catalogues with right ascension shift angles of 1, 0.7, and 0.5 degrees. These realisations were combined, and the density was divided by three. 

\subsection{Binaries and higher-order multiples}

\begin{figure*}
  \centering
  \begin{subfigure}{0.5\textwidth}
    \includegraphics[width=\linewidth]{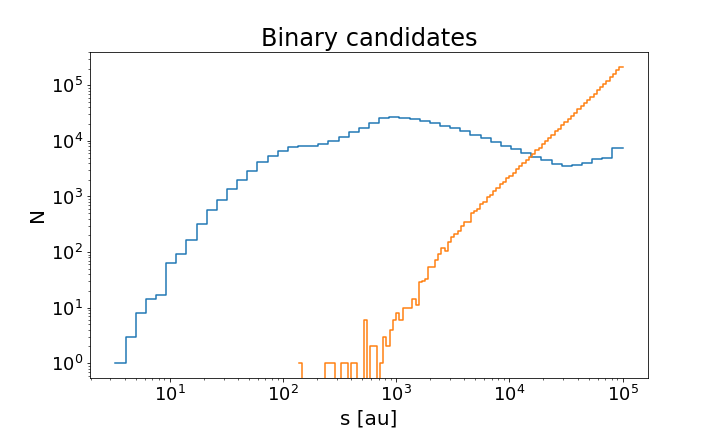}
  \end{subfigure}\hfill
  \begin{subfigure}{0.5\textwidth}
    \includegraphics[width=\linewidth]{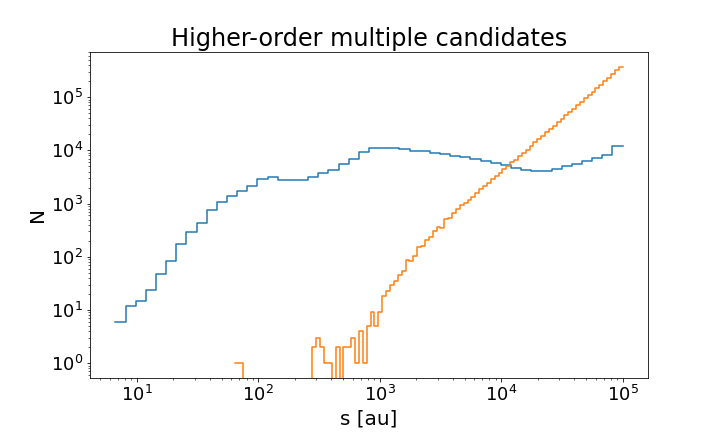}
    \end{subfigure}

  \medskip
  \begin{subfigure}{0.5\textwidth}
    \includegraphics[width=\linewidth]{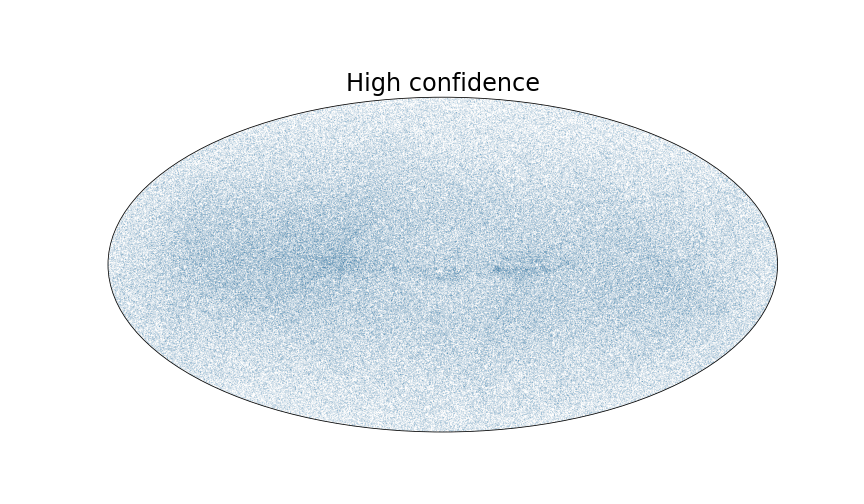}
    \end{subfigure}\hfill
  \begin{subfigure}{0.5\textwidth}
    \includegraphics[width=\linewidth]{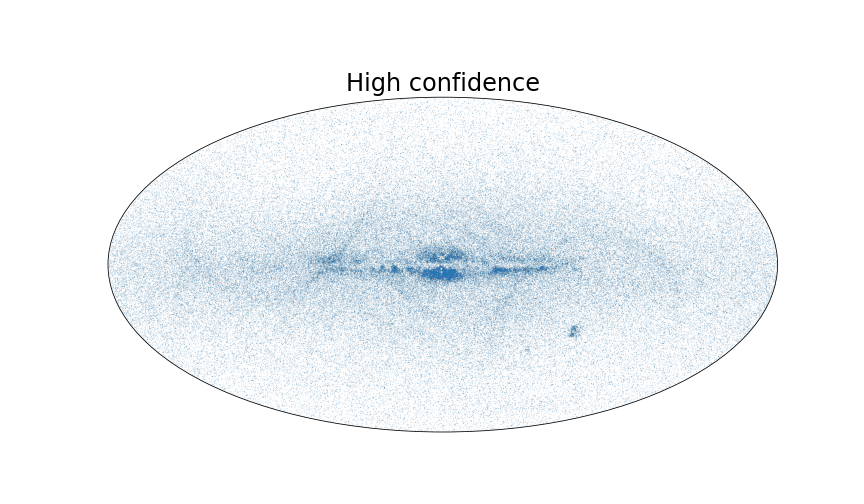}
  \end{subfigure}
  \caption{{\sl Top left:} Separation distributions of the high-confidence (R(\vec{x}) < 0.1) binaries (blue histogram) and low-confidence binaries (orange histogram) in the abridged GBMS catalogue within 500\,pc. {\sl Bottom left:} Sky distribution of the high-confidence binary candidates in Galactic coordinates. {\sl Top right:} Separation distributions of the high-confidence (R(\vec{x}) < 0.1) higher-order multiples (blue histogram) and low-confidence multiples (orange histogram) in the abridged GBMS catalogue within 500\,pc. {\sl Bottom right:} Sky distribution of the high-confidence higher-order multiple candidates in Galactic coordinates.}
     \label{fig:high_conf_bin_mult}
\end{figure*}

Figure \ref{fig:high_conf_bin_mult} shows the high-confidence \nbinary binaries and \nhigher higher-order multiples. They were obtained by imposing a threshold of 0.1 on the chance alignment probabilities (below which defines high-confidence binaries, which leaves 1,689,217 low-confidence binaries and 2,646,440 low-confidence multiple system candidates). The higher-order multiple candidates show a concentration of sources towards the Galactic centre and other crowded regions, indicative of contamination from background sources. 

The separation distribution in the top left panel of Fig. \ref{fig:high_conf_bin_mult} is similar to that seen by \citet[their Fig.~2]{2021MNRAS.506.2269E} 
after they removed resolved triples, clusters, and moving groups. Indeed, the contamination from chance alignments dominates the low-confidence binaries (orange histogram) increasing rapidly with separation. 
Cluster and moving group members would mainly be found in low-confidence binaries, as well as in 
triples and quadruples. Background stars would mainly affect the low-confidence higher-order multiples, such cases can be removed by imposing strict limits on the chance alignment probability. Unresolved multiples would lead to an underestimation of the triples and quadruples and hence an overestimation in the number of binary candidates. The chance alignment probability allows the user to 
select subsets that have a low contamination from chance alignments out to much wider separations, by imposing increasingly lower limits even down to $10^{-10}$. However, any eventual second peak at large separations (> 10,000\,au) can also be attributed to the presence of physically unbound binaries as these were not explicitly removed in the selection criterion for scalar proper motion differences.

\subsection{Wide binary fraction}
\begin{figure}
    \centering
    \includegraphics[width=0.9\linewidth]{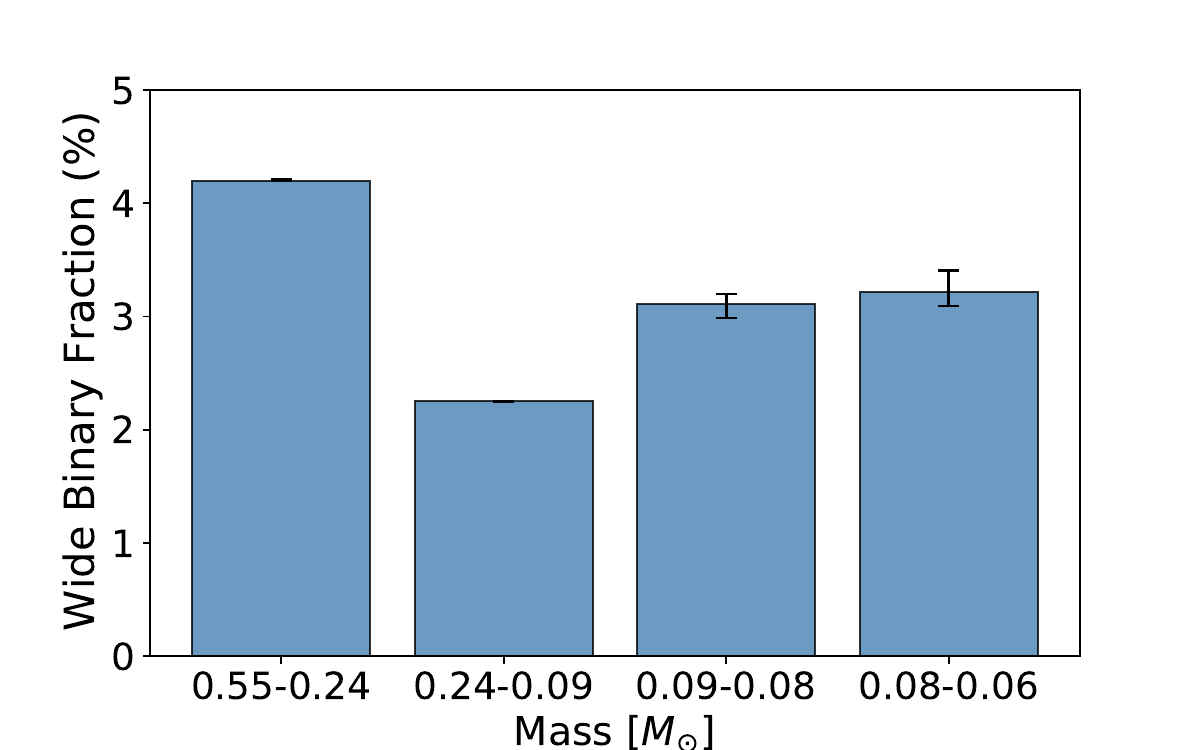}
    \caption{Bar chart of the wide-binary fraction of the high-confidence binaries 
    within 500\,pc obtained from the abridged GBMS catalogue. We derived the error bars, representing 
    1${\sigma}$ confidence intervals, from a binomial distribution.}
    \label{fig:wbf_binaries}
\end{figure}

Using the relationship between the absolute {\rm $G$}-magnitudes and masses from \cite{DR4-DPACP-234}
we found a range of 2.2--4.2$\%$ in the wide-binary fractions ($f_{\rm WB}$) for different mass bins of the 500\,pc GBMS wide-binary sample
of high-confidence binaries (Fig.\ref{fig:wbf_binaries}).
This covers M and L dwarfs, with slightly increasing fractions towards the least massive bin (covering approximately L0--8 dwarfs). The first bin corresponds to a limiting magnitude of $M_G\sim$10.2\,mag, representative of the Jao gap; the second and third bins roughly cover M4.0--7.0\,V and M7.5--9.5\,V spectral types, respectively.
Not shown, in a volume-limited 100\,pc sample of the GBMS with M0.0--7.0\,V dwarfs (that can be considered complete) we find an $f_{\rm WB}$ = 8.84$\%$ (by imposing parallaxes $>$ 10~mas), compared to 2.2--4.2$\%$ that is seen in the 500\,pc sample. This value of 8.84\% can be compared to the lower value seen in the 100\,pc GCNS sample \citep{EDR3-DPACP-81} where they find 3.4$\%$. 
In the smaller 25\,pc sample (not shown) we obtain $f_{\rm WB}$ = 11.5$\%$ (348 wide systems in a sample of 3021 GBMS M-type stars), much higher than the 4.8$\%$ seen in GCNS \citep{EDR3-DPACP-81} and the 7.9$\pm$0.8 rate in \cite{2019AJ....157..216W} even though the latter included higher-order multiples. Recent results show a slightly higher rate $f_{\rm WB}$ = 8.7$\pm$0.5$\%$ \citep{leblanc2026}.
On average, the wide binary fraction in the abridged GBMS catalogue is higher than that seen in the literature for smaller samples out to closer distances likely due to the presence of physically unbound binaries in our sample.

\begin{table}
\centering
\caption{Number of GBMS binary and higher-order multiples found in other \gaia\ DR4 products.}
\label{tab:nss_gbms}
\begin{tabular}{lcccc}
\hline\hline
Table name:  & NRP & NRPS & NOP\\ 
\hline
Binaries & 165,504 & 97 & 111,138 \\
High-confidence binaries &  160,369 &  90 &  26,262 \\
Multiples &  148,914 & 72 & 224,205 \\ 
High-confidence multiples &  71,418 & 41 & 28,480 \\ 
\hline
\end{tabular}
\tablefoot{NRP=\linktonssresolvedpairtable, NRPS=\linktonssresolvedpairsupptable, NOP=\linktoopticalpairtable.}
\end{table}

\subsection{Comparison to other \gaia\ DR4 products and exoplanetary candidates}
\begin{figure}
    \centering
    \includegraphics[width=0.9\linewidth]{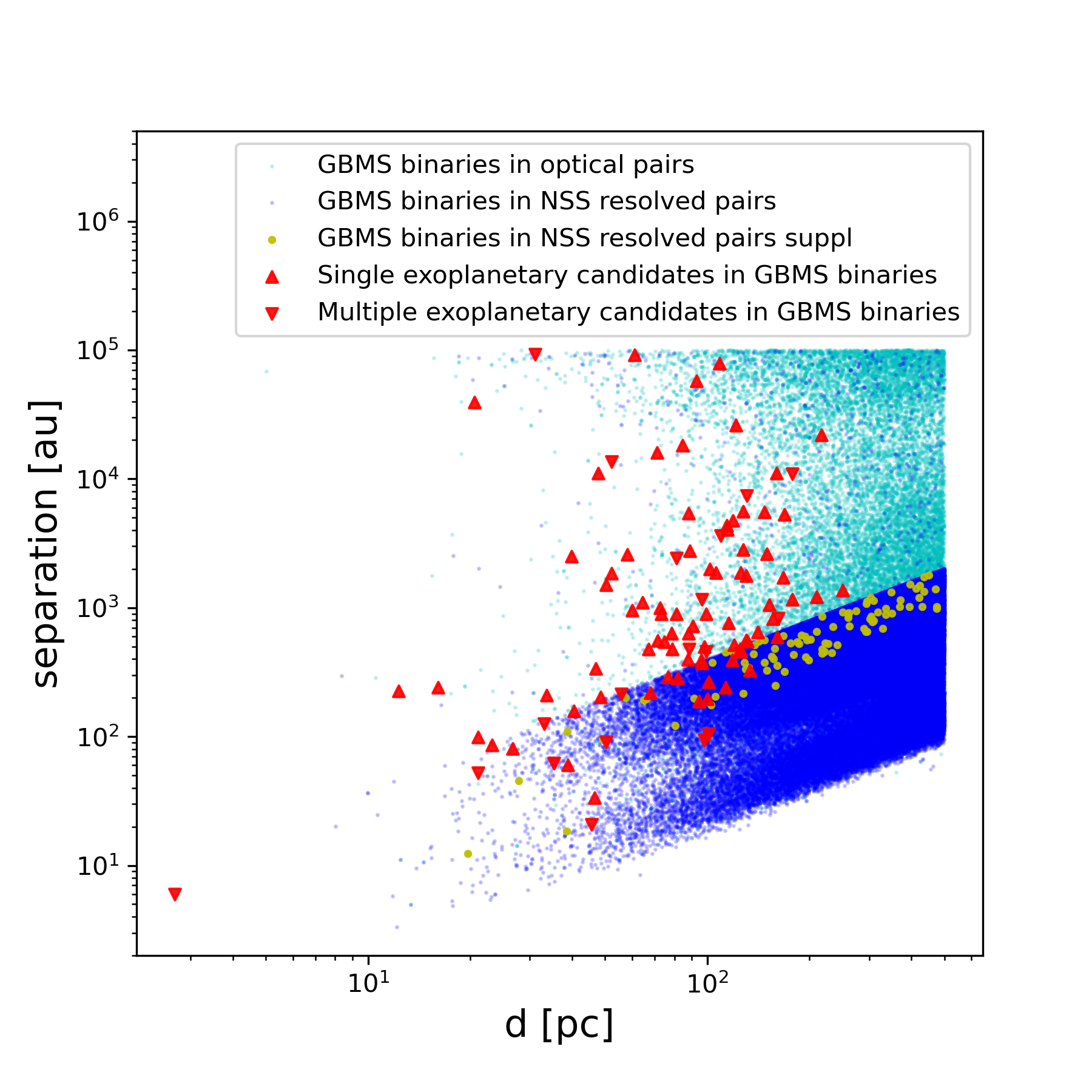}
    \caption{Separations of the high-confidence (abridged) GBMS binaries found in the various \gaia\ DR4 products and the exoplanetary candidate catalogue
    as a function of their distances.}
    \label{fig:sep_dist_bin}
\end{figure}

{There are several \gaia\ DR4 products dedicated to resolved binaries such as \linktonssresolvedpairtable (NRP; table of NSS astrometric models for 
resolved pairs of sources that are physically bound),  \linktonssresolvedpairsupptable (NRPS; similar to the previous table but for pairs that were detected as missing from the main catalogue table, as described in the \gdrfour documentation), and \linktoopticalpairtable (NOP; table of pairs of sources analysed by the resolved binary pipeline for which the best astrometric solution corresponds to that of two chance alignment sources). A search of the binary candidates found in this section in the tables listed above results in $97\%$, $93\%$ and $24\%$ (as summarised in  Table~\ref{tab:nss_gbms}) of our high-confidence pairs in the NRP, NRPS and NOP 
tables, respectively (as shown in  Fig.~\ref{fig:sep_dist_bin}), whereas for the higher-order multiples we find $48\%$, $57\%$ and $13\%$ high-confidence multiples in the NRP, NRPS and NOP tables, respectively. 
Fig.~\ref{fig:sep_dist_bin} also shows the 79 single companion and 19 multiple companion exoplanetary candidates from \cite{DR4-DPACP-292}.
On the other hand, the \gaia sensitivity to unresolved multiple systems is expected to lead to a much more detailed and complete view of multiplicity at the bottom of the main sequence. \gaia\ DR4 products of relevance in this case are: \linktonssacceltable (nss astrometric models for sources having a non-linear proper motion which is compatible with an acceleration solution),  \linktonsstbotable (nss orbital models for sources compatible with an orbital two-body solution; this covers astrometric binaries, spectroscopic binaries, eclipsing binaries and certain combinations thereof) and \linktonssmultiplicitytable (sources involved in more than one pair, with a maximum of 20 in a radius of 4$\arcsec$) in crowded fields.}

\section{Kinematical ages, chemodynamics, and orbital properties}\label{sec:motion}

In this section we explore the kinematic and dynamic properties of the abridged catalogue and subsamples thereof, derive ages using standard relations, study correlations with the atmospheric chemical abundances, and summarise the distribution of Galactic orbits in several representation spaces. In each subsection we define adequate subsamples of the abridged version of the GBMS catalogue. 

\subsection{Kinematic age estimates}\label{ssec:ages}

As stars age, their motion through the galaxy will be impacted by increased interactions with passing stars, giant molecular clouds, or general galactic structures.  While it is difficult to estimate the age of an individual star given solely its kinematics, the trend of increased velocity dispersion with older ages becomes clear when a population of objects is examined \citep[][]{1993A&A...275..101E,2004A&A...418..989N,Faherty2009}. This so called `kinematic heating' of stellar and substellar populations has been quantified for the thin disc of the galaxy and dubbed the age velocity relation (AVR for short).  
Several authors have proposed empirical AVRs for thin disc sources, for example 
\citet{Wielen1977} and  \cite{Faherty2009}.

In this section we investigate the sample of stars with full velocity information using the relation of \citet{Aumer2009}:
\begin{equation} 
 \sigma_{\rm tot} = \nu_{1,0} \left(\frac{\tau + \tau_{1}}{10 + \tau_{1}}\right)^{\beta},
\label{eq:kineage-aumerbinney}
\end{equation}
where 
$55.179 < \nu_{1,0} < 57.975$ $\rm km \ s^{-1}$, 
$0.148 < \tau_{1} < 0.261$\,Gyr, and 
$0.349 < \beta < 0.385$ are the ranges of valid fitted model parameters from their Table 2. 
In their work, they used the non-weighted dispersion defined as 
\begin{equation}
\sigma_{\rm tot} = \left ( \sigma_U^2 + \sigma_V^2 + \sigma_W^2 \right )^{1/2}.
    \label{eq:kineage-sigmatot}
\end{equation}
A weighted dispersion is given as
\begin{equation}
\bar \sigma_{\rm tot}^2 = \frac{\sum_{i} |W_{i}| (U_{i} - \bar U)^2}{\sum_{i} |W_{i}|} + \frac{\sum_{i} |W_{i}| (V_{i} - \bar V)^2}{\sum_{i} |W_{i}|} + 0.5 \frac{\sum_{i} |W_{i}| (W_{i} - \bar W)^2}{\sum_{i} |W_{i}|}.
\label{eq:kineage-sigmawtd}
\end{equation}

We begin by selecting all stars in the catalogue with full velocity information.  
In order to refine the sample we retain the stars in the catalogue with a value 
of {\tt p > 0.5}, and to ensure a high-quality astrometric sample we also impose 
that $\varpi/\sigma_\varpi>10$.   To retain meaning to a stellar population, we also restrict the sources to be within  $r_{\rm med} < 300$\,pc, where $r_{\rm med}$ is the median of the posterior probability of the distance to that source as explained in Section \ref{sec:catalogue}.
We further refined the sample by accepting sources with {\tt best\_hyp == `FIELD'} from the \texttt{BANYAN~$\Sigma$} analysis presented in Sect.~\ref{subsec:lf_and_ages}, and we calculated a probability of the source being a thin-disc object, {$P_{\rm thin}$}, by applying the approach of \citet{Kordopatis13}.  
We tested the values of  {$P_{\rm thin}$} to ensure that we are not skewing our results, since its definition requires the velocity components as input.   The main aim was to reject probable thick disc stars, for which the relations are not applicable, and to avoid contamination of the samples.  Varying the {\tt P\_thin} threshold between 0.2 and 0.7 did not have a significant impact on the results.

As the independent variable in our analysis and in the absence of a clear sub-spectral type classification, we can use \teff\ or $M_G$ for binning the samples.   
In this part of the diagram, $M_G$ correlates well with $(G_{\rm BP} - G_{\rm RP})$ and \teff, and it should therefore be a good representation of sub-spectral class.
We use $M_G$ (calculated using $r_{\rm med}$ and neglecting $A_G$) as the independent variable for binning the stars, 
and binned the resulting sample in bin-sizes of 0.5 mag, between 9.5 mag and 13.5 mag, to ensure a sample size in each bin of at least 300 sources.  

In order to make a robust estimate on the uncertainty on the age, we performed Monte-Carlo simulations where we considered the input right ascension (\linktogspar{ra}), declination (\linktogspar{dec}), proper motions in $\alpha$ and $\delta$ (\linktogspar{pmra} and \linktogspar{pmdec}), radial velocity and distance along with the errors and correlations in the main archive table to calculate the $U,V,W$ components for the sample, from which we subsequently estimated $\rm \sigma_{\rm tot}$.  We repeated the simulations 100 times to retain the computation at a reasonable timescale, without compromising the results -- tests on smaller samples choosing N=100 or 1000 did not have an impact on the overall trends and mean ages.  
As most of our stars are relatively nearby, the astrometric properties are extremely precise, with the result that the uncertainties in $\sigma_{\rm tot}$, and thus the ages, are unrealistically small. We refer to this source of uncertainty as $\sigma_{\rm stat}$.
However, we need to consider a realistic error coming from the definition of the model, and for this we considered the following additional contributions to the age errors: 
the dispersion in the age estimate from the variation of the input parameters of $\beta, \nu_{1,0}, \tau_1$ in Eq.~\ref{eq:kineage-aumerbinney} representing different metallicities, which we denote as $\sigma_{\sigma_{\rm tot}}$, and the dispersion introduced by the range of parameters from Table~3 of \cite{Aumer2009} in Eq.~\ref{eq:kineage-aumerbinney}.  It represents the fitted parameters by exploring the impact of the $\beta$ parameter and varying it between 0.25 and 0.50.  This parameter is the largest contributor to the  age estimates. We denote this as $\sigma_\beta$.
We additionally use the difference in the results by considering as input the weighted dispersion (Eq.~\ref{eq:kineage-sigmawtd}) instead of the non-weighted dispersion and we denote it by 
$\sigma_{\sigma_{\rm wtd}}$.
The errors induced on the age by considering $\sigma_{\rm stat},\sigma_\beta, \sigma_{\sigma_{\rm tot}},\sigma_{\sigma_{\rm wtd}}$ were added in quadrature to provide the final error estimates.

\begin{figure}
    \centering
    \includegraphics[width=0.8\linewidth]{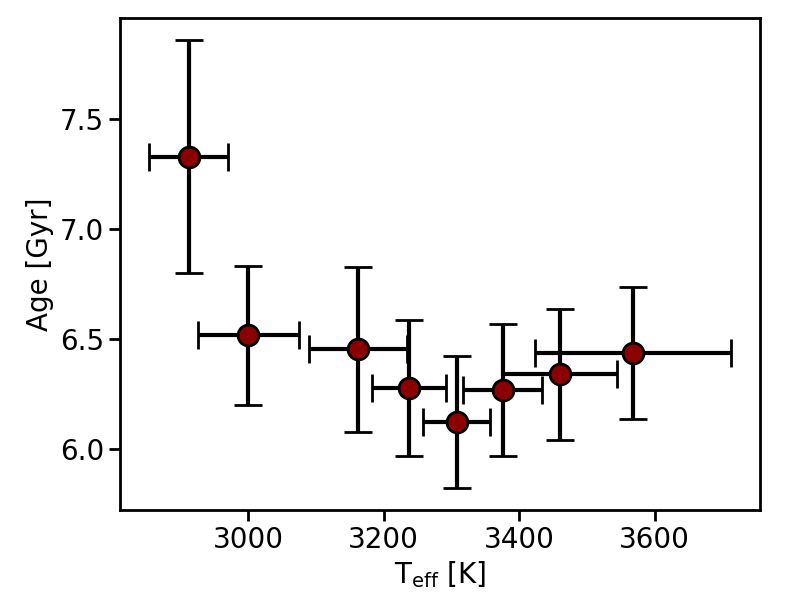}
    \caption{Kinematical ages of sources in the abridged GBMS catalogue with full velocity information.}
    \label{fig:kineages-uvw}
\end{figure}

We show the kinematical ages in Fig.~\ref{fig:kineages-uvw} as a function of \teff. 
We find a relatively flat distribution of age between 3\,000 and 3\,600 K, with a 
small inflection point around 3300\,K.  This region corresponds to the change of regime from fully convective to partially convective energy transport, but given the error bars, this inflection point is not significant.  
As we move to sub-3000 K we do see an increase in the age, but with a larger uncertainty. Further dedicated studies will be needed to confirm if what this figure shows has any significance.

\subsection{Chemodynamical analysis}\label{ssec:chemo}

\begin{figure*}[!htb]
 \center{\includegraphics[width=0.9\textwidth]{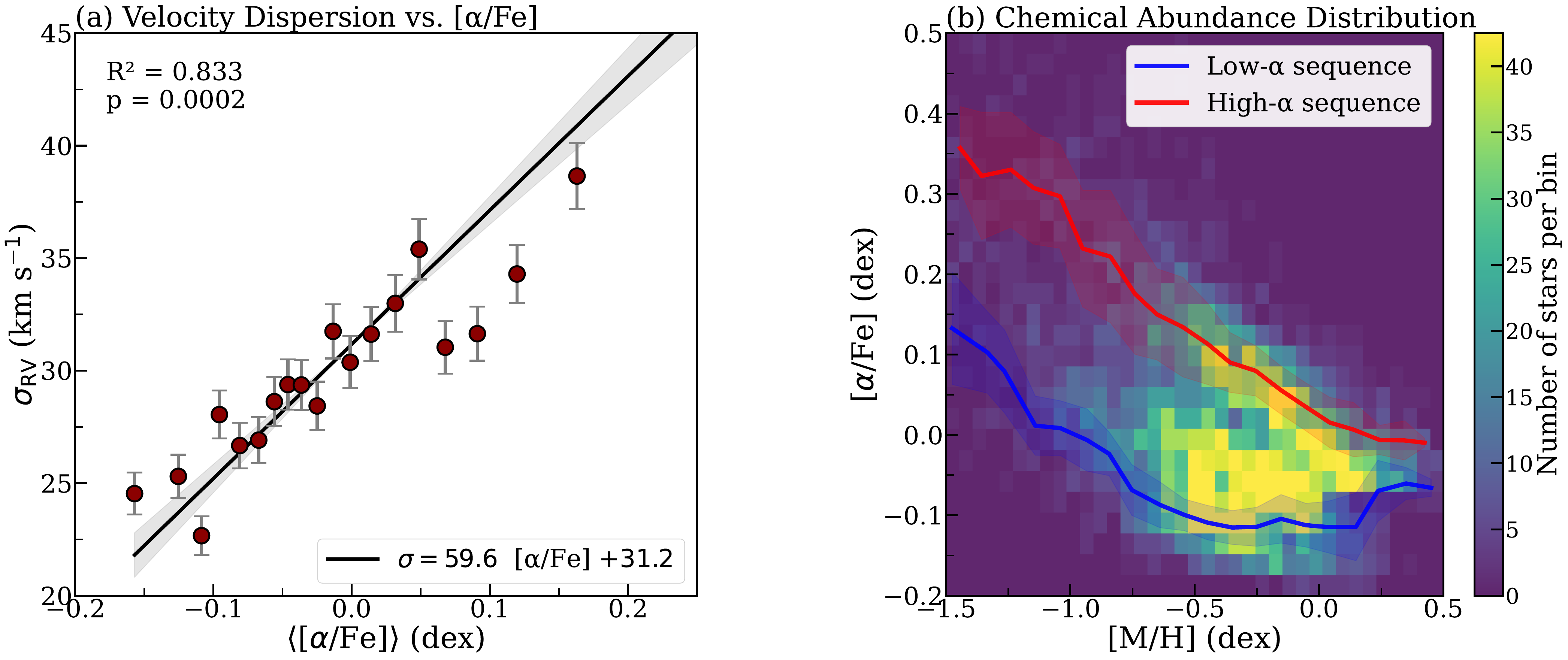} }
 \caption{(a) Radial velocity dispersion $\rm \sigma_{RV}$ as a function of binned [$\alpha$/Fe] for a subsample of the abridged GBMS catalogue. Error bars represent standard errors.
 The solid line shows a linear fit ($\rm \sigma_{RV} = 59.6 \times [\alpha/Fe] + 31.2\,km~s^{-1}$, $\rm R^{2} = 0.833$, p = 0.0002), indicating that $\rm \alpha$-enhanced stars are kinematically hotter.
 (b) Two-dimensional histogram of [M/H] vs. $\rm [\alpha/Fe]$ with linear star count scaling. Blue and red curves show the low-$\alpha$ sequence traced from the 30th percentile of $\alpha/$Fe in each metallicity bin, and the high-$\alpha$ sequence from the 70th percentile, respectively, with $\rm 1\sigma$ bands. The mean separation between sequences is 0.20 dex.}
 \label{fig:alpha_vs_velocity}
 \end{figure*}

We investigate here correlations between the kinematic and chemical properties such as metallicities and the global $\rm [\alpha/Fe]$ values present in our catalogue. A cross-match with 
the \linktoaprvstable table for [$\alpha$/Fe] and \teff\ produced by \texttt{\gspspec}\ \citep{DR4-DPACP-265}
results in 139,708 matches. We apply additional filtering to the \texttt{\gspspec} results that require 	
\linktogspar{rvs_spec_sig_to_noise}$ > 10$ and \linktoaprvspar{logchisq_gspspec}$ < -3$ to obtain a final sample of 6892 sources.  We used here the calibrated \texttt{\gspspec} parameters.

Figure~\ref{fig:alpha_vs_velocity} shows the velocity dispersion as a function of $\rm [\alpha/Fe]$. We find a strong correlation between $\rm [\alpha/Fe]$ and radial velocity dispersion (R = 0.833, p = 0.0002), with a slope of  59.6 $\rm km\,s^{-1}\,dex^{-1}$ (Fig.~\ref{fig:alpha_vs_velocity}, panel a). This kinematic-chemical relation demonstrates that $\rm \alpha$-enhanced stars are systematically kinematically hotter. The $\rm [M/H]-[\alpha/Fe]$ plane (Fig.~\ref{fig:alpha_vs_velocity}, panel b) reveals two chemically distinct sequences separated by $0.2 \pm 0.078$~dex. To trace the $\rm \alpha$-enhancement sequences, we applied a quantile-based selection method. For each [M/H] bin, we classified stars below the 30th percentile of the $\rm [\alpha/Fe]$ distribution as low-$\alpha$, while those above the 70th percentile were classified as high-$\alpha$. We chose this 30/70 split to (i) ensure robust separation against outliers, (ii) maintain equal statistical weight between the two sequences, and (iii) minimise contamination from the transition region while retaining sufficient sample sizes for reliable trend analysis.
A GMM identified a $\rm low-\alpha$ (-0.049~dex, 66\% of our stars) and a $\rm high-\alpha$ (0.089~dex, 34\% of stars) population. Both sequences exhibit negative metallicity gradients with nearly parallel slopes (-0.103 versus -0.215), suggesting a similar chemical enrichment history offset by delayed iron-enrichment from Type Ia supernovae. 

\begin{figure}[!htb]
    \centering
    \includegraphics[width=0.8\linewidth]{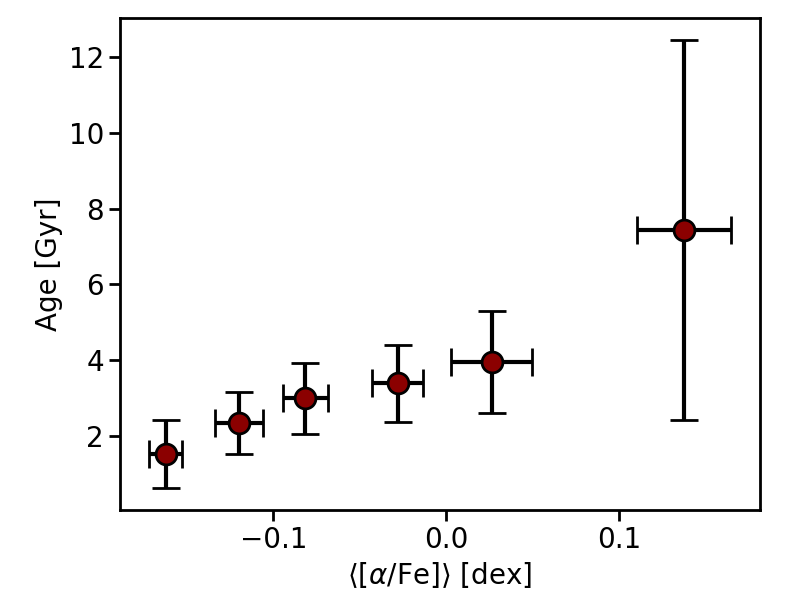} 
    \caption{Kinematical age of the low-$\alpha$ sample estimated from Eq.~\ref{eq:kineage-aumerbinney}. }
    \label{fig:alpha-age}
\end{figure}

We subsequently estimated kinematical ages (as described in Section~\ref{ssec:ages}) by applying Eq.~\ref{eq:kineage-aumerbinney}, and using the full velocity information available.  We used only the low-$\alpha$ sample, where these relations are valid, and divided the sample into bins of [$\alpha$/Fe]. The bins were chosen to properly balance the number of sources in each bin.  A single age is estimated for each of the binned samples.  
Fig.~\ref{fig:alpha-age} shows the distribution of the kinematical ages as a function of the mean [$\alpha$/Fe].  There are much less sources in the higher $\alpha$ bins, and the uncertainty in the age value properly reflects this fact.  Considering still this large uncertainty, a clear correlation of age with $\alpha$-enhancement is apparent. 
Even varying the bin-sizes and the bin ranges, the same trend still emerges.  
This result is in agreement with expected trends based on higher mass samples, and it seems to confirm its applicability in the low-mass range.  

\subsection{Galactic orbits}\label{ssec:gal-orbs}

\begin{figure}[tb]
\center{\includegraphics[width=0.5\textwidth]{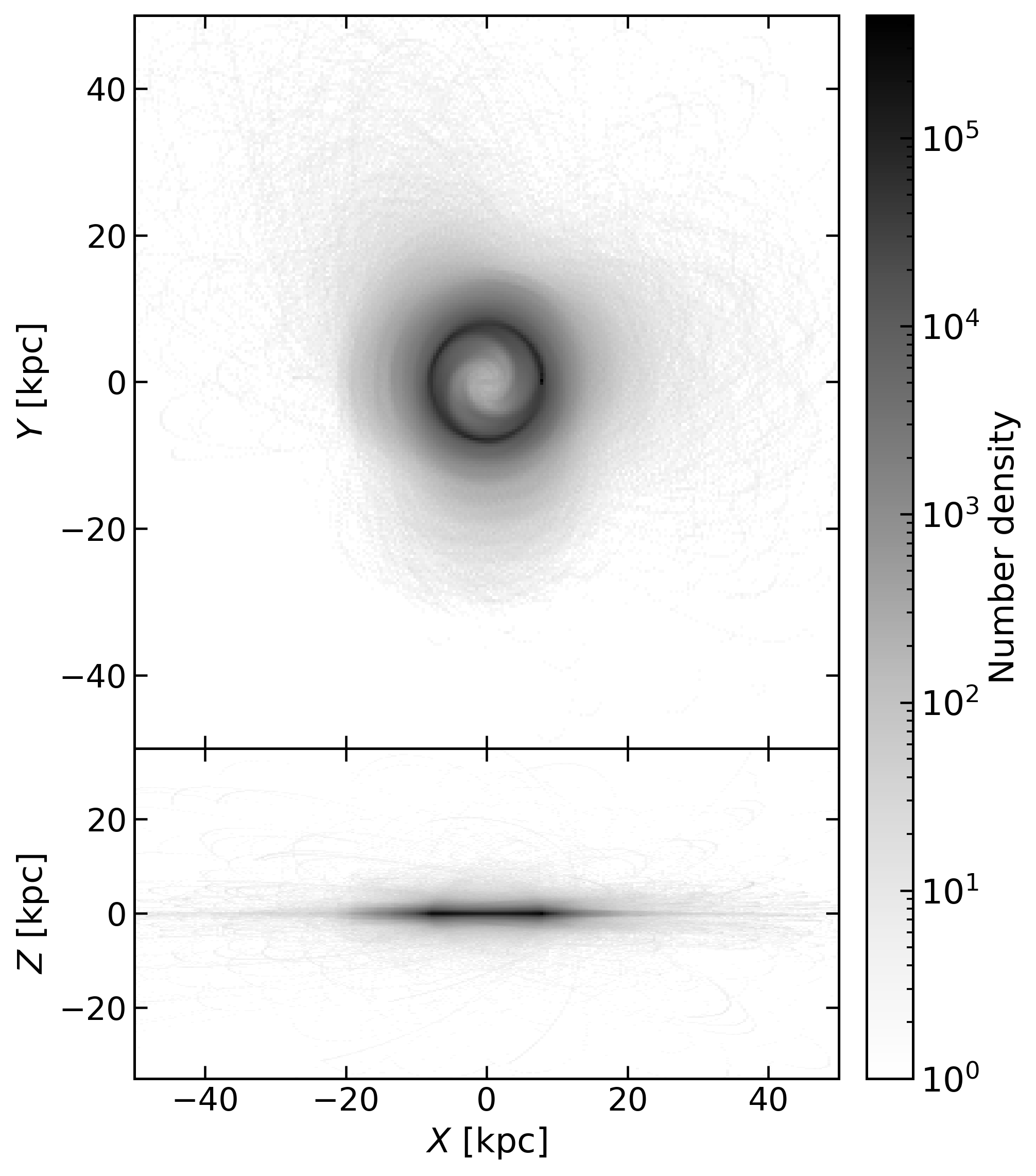} } 
\caption{Density distribution of sampled \texttt{GravPot} orbit tracks for the quality-filtered \textit{Gaia} radial velocity sample of the abridged GBMS catalogue. The top and bottom panels show the projected orbit density in the $X$--$Y$ and $X$--$Z$ planes, respectively. The colour scale gives the number of sampled orbit points per spatial bin.
}
\label{fig:orb}
\end{figure}

\begin{figure*}[tb]
\center{\includegraphics[width=0.99\textwidth]{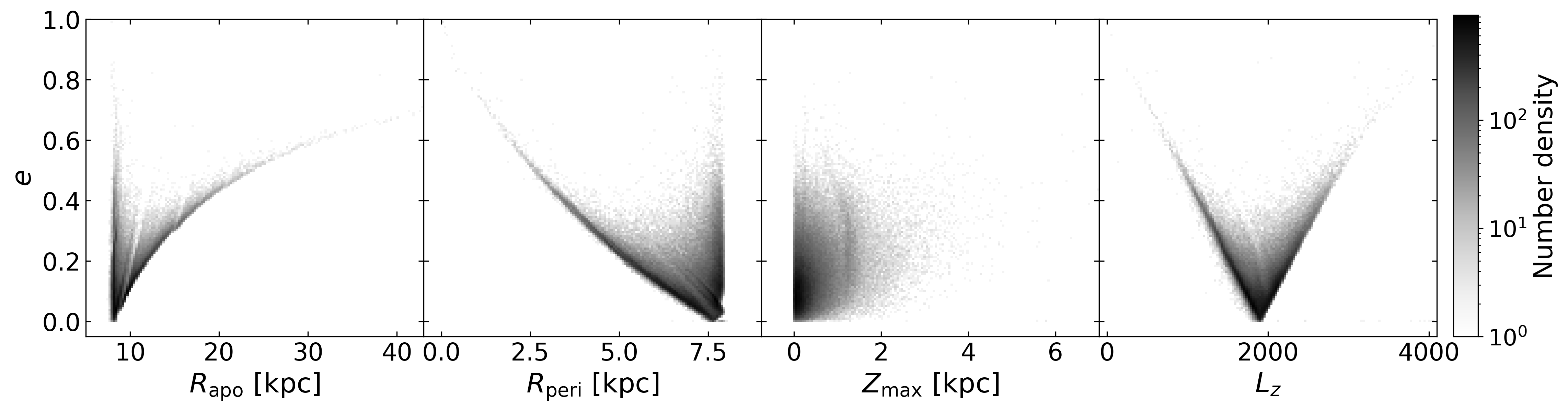} } 
\caption{Density distribution of orbital parameters for the quality-filtered sample of the abridged GBMS catalogue. The panels show the eccentricity as a function of apocentric radius, pericentric radius, maximum vertical excursion, and angular momentum. The vertical scale denotes the number density of objects.
}
\label{fig:orb_params}
\end{figure*}

\begin{figure}[tb]
\center{\includegraphics[width=0.5\textwidth]{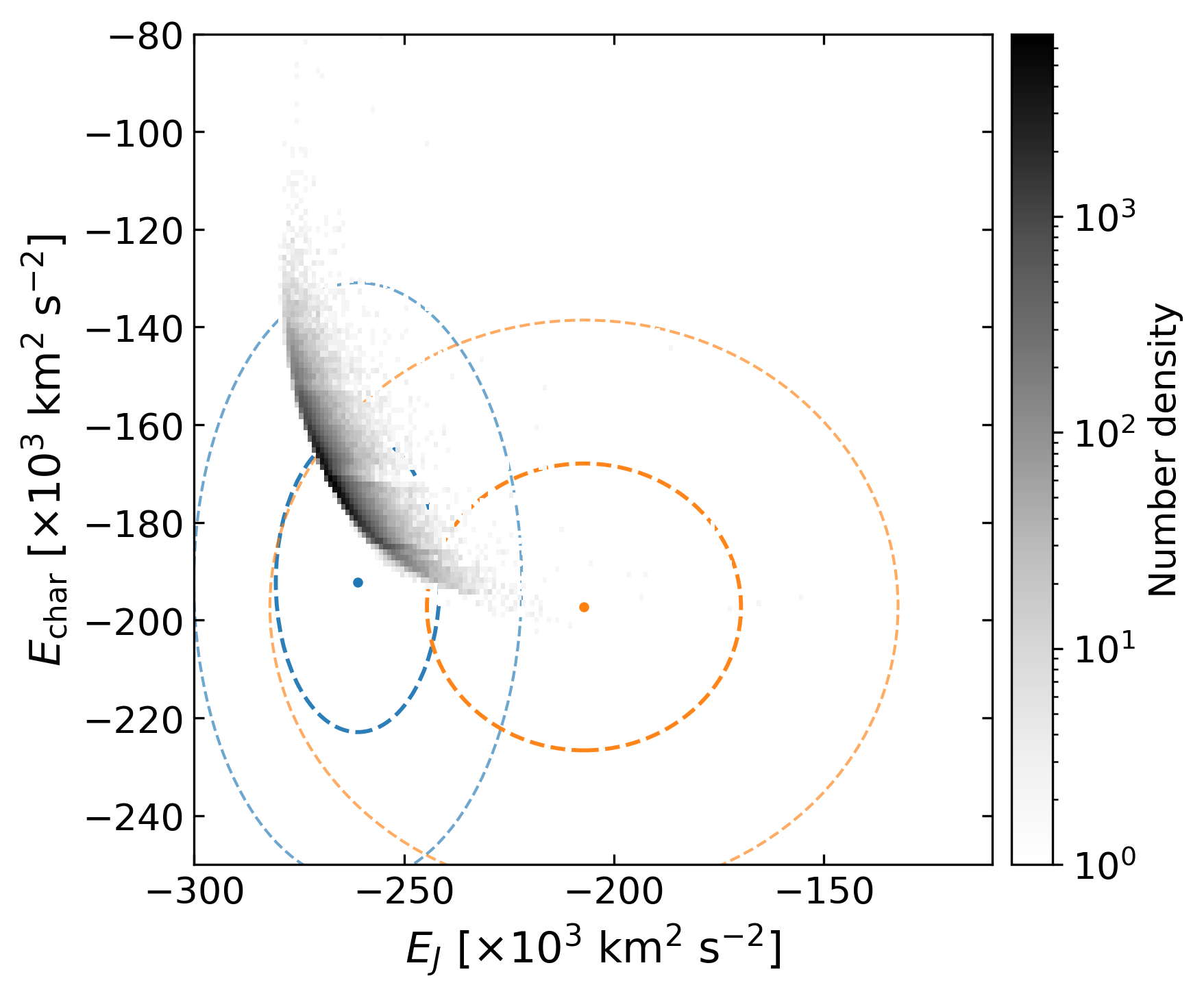} } 
\caption{Density distribution in the characteristic orbital energy--Jacobi energy plane for the quality-filtered sample of the abridged GBMS catalogue. The blue and orange ellipses show the disc and stellar-halo regions, respectively. The colour scale gives the number density of objects. 
}
\label{fig:energy}
\end{figure}

In this section, we analyse the main results relative to the calculation of Galactic orbits for a subset of the GBMS catalogue {with valid RV, using \texttt{GravPot} orbit integrator \citep{FernandezTrincado2017}\footnote{\url{https://gravpot.utinam.cnrs.fr/}}}. As mentioned in {Appendix} \ref{app:cat}, we included $R_{\rm peri}$, $R_{\rm apo}$, $e$, $Z_{\rm max}$, the mean angular momentum ($L_{Z}$), mean Jacobi energy ($E_{J}$), maximum orbital energy ($E_{\rm max}$), and minimum orbital energy ($E_{\rm min}$) of \textit{Gaia}-RV and non \textit{Gaia}-RV in the abridged GBMS catalogue. To improve the reliability of the orbital solutions, we adopted the following quality filters: \linktogspar{radial_velocity_error} $<$ 5 km~s$^{-1}$, \linktogspar{pmra_error} < 0.5\,mas, \linktogspar{pmdec\_error} < 0.5\,mas, $r_{\rm med}\_{\rm S/N}$ > 10 (where $r_{\rm med}\_{\rm S/N}$ is defined using $\sigma_{r_{\rm med}} = (r_{\rm hi}-r_{\rm lo})/2$), and \linktogspar{ruwe} < 1.4. After applying these criteria, approximately 40\% of the \textit{Gaia}-RV sample and 50\% of the non-\textit{Gaia}-RV sample remain.

Using \texttt{GravPot}, 98.5\% of the \textit{Gaia} RV sources have 
pericentric distance $R_{\rm peri}$ < 10\,kpc and $e$ < 0.6. The median orbital parameters are $R_{\rm peri}$ = 7.05\,kpc, apocentric distance $R_{\rm apo}$ = 8.80\,kpc, $e$ = 0.137, and maximum vertical excursion $Z_{\rm max}$ = 0.265\,kpc. 
As an independent validation, we repeated the orbit integrations with \texttt{Agama}\footnote{\url{https://agama.software/}} using several Milky Way potentials, including axisymmetric and non-axisymmetric potential variants from \cite{2024A&A...692A.216H}. Across the \texttt{Agama} models, the fraction of sources with $R_{\rm peri}$ < 10\,kpc and $e$ < 0.6 
 ranges from 95.8\% to 96.9\%. With the axisymmetrised potential, 96.8\% of the sample pass the selection, with median values $R_{\rm peri}$ = 7.32\,kpc, $R_{\rm apo}$ = 8.98\,kpc, $e$ = 0.132, and $Z_{\rm max}$ = 0.225\,kpc. The close agreement between the \texttt{GravPot} and \texttt{Agama}-derived parameters using different potentials gives higher confidence in our results.

Figure~\ref{fig:orb} shows the projected \texttt{GravPot} orbit tracks of the selected objects in the $X$--$Y$ and $X$--$Z$ planes. The density distribution shows that most of the selected sources remain confined to the inner disc-like region, with the highest orbit-point density close to the Galactic plane. The $X$--$Z$ projection shows that the majority of the orbits have small vertical excursions, while only a small fraction reaches large distances from the plane.

Figure~\ref{fig:orb_params} shows the density distribution of the main orbital parameters. Most objects occupy low-$e$ orbits with modest  $R_{\rm apo}$ and small $Z_{\rm max}$, consistent with predominantly disc-like kinematics. In the $e$--$L_Z$ plane, the highest-density region is centred near $L_Z\sim2000$ kpc~km~s$^{-1}$, as expected for prograde disc orbits near the solar circle. The extended low-density tails towards larger $R_{\rm apo}$, larger $Z_{\rm max}$, and the wings towards both lower and higher $L_Z$ at larger $e$ indicate a smaller population of dynamically hotter sources, including thick-disc-like or halo-like candidates.

To compare the dynamical properties of the sample, we explored their distribution in the characteristic orbital energy--Jacobi energy plane, where $E_{\rm char}=(E_{\min}+E_{\max})/2$ \citep{moreno2015}. Figure~\ref{fig:energy} shows the density distribution of the sample in the $E_{\rm char}$--$E_J$ plane. The blue and orange ellipses show the 1$\sigma$ and 2$\sigma$ Gaussian regions for the disc and stellar-halo population from \citet{FernandezTrincado2020}, respectively. A low-density tail of objects extends towards the stellar-halo region, lying within the 1$\sigma$ halo Gaussian region, while most of them also overlap with the 2$\sigma$ disc region. We therefore interpret these objects as dynamically hotter candidates rather than assigning them unambiguous halo membership.

\section{Completing the stellar-substellar main sequence}\label{sec:new_astrometry} 

\label{ssec:substellar}

The stellar--substellar boundary marks the transition between objects capable of sustaining stable hydrogen fusion and those that are not, making it a fundamental regime for studies of stellar atmospheres, evolution, and formation \citep{1963ApJ...137.1121K,1963PThPh..30..460H,2001RvMP...73..719B,2003A&A...402..701B}. Characterising this population is observationally challenging because these intrinsically faint, ultracool objects emit most of their radiation at near-infrared wavelengths, and lie close to or below the optical detection limit of \gaia, limiting the completeness of statistical samples even within the immediate solar neighbourhood \citep{EDR3-DPACP-81}.

Across the stellar--substellar boundary, atmospheric chemistry changes dramatically. The high-temperature atmospheres of late-type stars, dominated by gaseous molecular oxides, give way to the condensation of iron and silicate clouds in L dwarfs, followed by the appearance of strong methane and ammonia absorption features in the cooler T and Y dwarfs \citep{2005ARA&A..43..195K,2015ARA&A..53..279M}. These transitions redistribute the emitted flux across the spectrum, producing pronounced, non-linear features in CAMDs that provide powerful diagnostics of atmospheric structure and composition \citep{2014AJ....147...94D}.

The evolutionary behaviour of objects also changes fundamentally across the hydrogen-burning limit. Whereas stars settle onto the main sequence after initiating stable core hydrogen fusion, brown dwarfs instead cool and fade continuously after a brief phase of deuterium or lithium burning \citep{1997ApJ...491..856B,2003A&A...402..701B}. This continuous cooling introduces a strong age--mass--luminosity degeneracy, whereby a young, low-mass brown dwarf can exhibit the same luminosity and effective temperature as an older, more massive object. The stellar--substellar boundary is also important for understanding formation mechanisms, as it encompasses objects that may originate through both star-like gravitational fragmentation and planet-like formation pathways \citep{2012ARA&A..50...65L}. Consequently, accurately characterising this population is essential for constraining the continuity of the initial mass function across the hydrogen-burning limit \citep{2003PASP..115..763C}.
 
\subsection{Additional targets} 
To investigate the stellar--substellar transition, we defined a sample consisting of all sources with absolute magnitude $M_G > 16$, corresponding approximately to the median absolute magnitude of L0 dwarfs. The abridged GBMS catalogue is incomplete in this regime and we supplemented it with known UCDs from the \gaia\ UCD sample \citep[GUCDS; ][]{2019MNRAS.485.4423S} using four complementary approaches. First, we recovered objects in the GUCDS that were excluded from the abridged GBMS but are present in the full catalogue. Second, we searched the \gdrfour\ \linktogstable table for known GUCDS objects not included in the initial GBMS selection. Third, we identified spectroscopically confirmed UCDs with five-parameter astrometric solutions in \gdrthree\ that are absent from \gdrfour. Finally, for known UCDs with only two-parameter solutions in \gdrfour, we derived five-parameter astrometric solutions by combining \gaia\ Epoch Astrometry with ancillary astrometric observations.

The abridged GBMS catalogue contains \linabridged\ sources with $M_G > 16$\,mag. Among the GUCDS spectroscopically confirmed L0 and later-type objects, there are \linfull\ extra objects in the full GBMS catalogue, and \ldrfour\ and \ldrthree\ new sources with parallax measurements in \gdrfour\ and \gdrthree, respectively. Finally, a further \ldrnopi\ GUCDS L0 and later-type sources have only two-parameter astrometric solutions in \gdrfour where, as described in the next section, we are able to obtain full five-parameter solutions. Including these \lextra\ additional objects yields a final sample of \ltotal\ UCDs with \gaia-based astrometric and photometric measurements spanning the stellar--substellar transition.

\subsection {Combining epoch astrometry and other data}
For objects with only two-parameter \gdrfour astrometric solutions, we derived full five-parameter solutions by combining the \gdrfour epoch astrometry with ancillary astrometry from the Wide-field Infrared Survey Explorer (WISE). We selected WISE because it provides publicly available all-sky observations spanning more than a decade in the mid-infrared, where L dwarfs emit a substantial fraction of their flux. Although the WISE pixel scale ($\approx6\arcsec$) limits the astrometric precision of individual measurements, this is partially compensated by the long-term stability of the instrument and high signal-to-noise of the targets.  

We used the measured focal-plane positions in the $W2$ band derived from the unWISE coadds \citep{2017AJ....154..161M, 2016AJ....151...36L, 2014AJ....147..108L}. These measurements were corrected for geometric distortion as part of their construction, and multiple exposures were combined to provide higher signal-to-noise ratios and improved centroiding precision. We also investigated using positions from individual geometrically corrected WISE exposures available through the IPAC Single-exposure Source Database \citep{2013wise.rept....1C}. Empirical testing demonstrated that the unWISE coadds were more robust than the single-exposure measurements, producing successful solutions for  $\sim$20\% more objects while improving the average astrometric precision by $\sim$10\%.

To combine the unWISE observations with the \gdrfour epoch astrometry, we must express all measurements in a common reference frame. 
For each unWISE observation, we computed the standard coordinates, the coordinates on the celestial sphere (\(\alpha,\ \delta\)) projected to a tangent plane, of \gaia\ reference stars assuming a gnomonic projection with the tangent point defined by the target \gdrfour position at the reference epoch 2017.5. We then used the measured $W2$ focal-plane coordinates of the 50 \gaia\ sources closest to the target to derive a linear transformation from the unWISE mosaic coordinates to the \gaia\ standard coordinate system. This transform allowed us to find standard coordinates  ($\xi,\ \eta$) for the target in the different unWISE epochs.

We determined the astrometric parameters of the target, parallax $\varpi$, and proper-motion components  $\mu_{\xi}, \mu_{\eta}$ through a $\chi^{2}$ minimisation of the system of equations given in Eq.~\eqref{eq:combined-model}.  In this model, $W$ denotes the centroid position of the target measured along the \gaia\ scan direction, $\theta$ is the scan angle, and $P_{W}$ is the parallax factor projected onto the along-scan direction, computed from the \gaia\ spacecraft position \citep{LL:GAIA-C3-TN-LU-LL-061-08} provided in the \linktoepochastrometrytable.
The quantities $P_{\xi},P_{\eta}$ are the corresponding parallax factors for the WISE spacecraft in the standard-coordinate system.
The system consists of three equations, as we are fitting three different observations, $\xi, \eta, W$, to common astrometric parameters. 
In Eq.~\ref{eq:combined-model}, the first two equations model the unWISE observations, and the third equation models the \gaia\ epoch astrometry.  The system is strictly linear in the parameters $\xi_{0}, \eta_{0}, \mu_{\xi}, \mu_{\eta}, \varpi$ and is solved via weighted least squares.  

\begin{equation}
\begin{cases}
\xi ~~= \xi_{0} + (t-t_{0})\,\mu_{\xi} + P_{\xi}\,\varpi,\\
\eta ~~= \eta_{0} + (t-t_{0})\,\mu_{\eta} + P_{\eta}\,\varpi,\\
W = \sin\theta\,\xi_{0} + \cos\theta\,\eta_{0}
  + (t-t_{0})\,\sin\theta\,\mu_{\xi}  \\
 \phantom{W =~~~}\;
  + (t-t_{0})\,\cos\theta\,\mu_{\eta}
  + P_{W}\,\varpi.
\end{cases}
\label{eq:combined-model}
\end{equation}

\begin{figure}[h]
    \centering
    \includegraphics[width=1.0\linewidth]{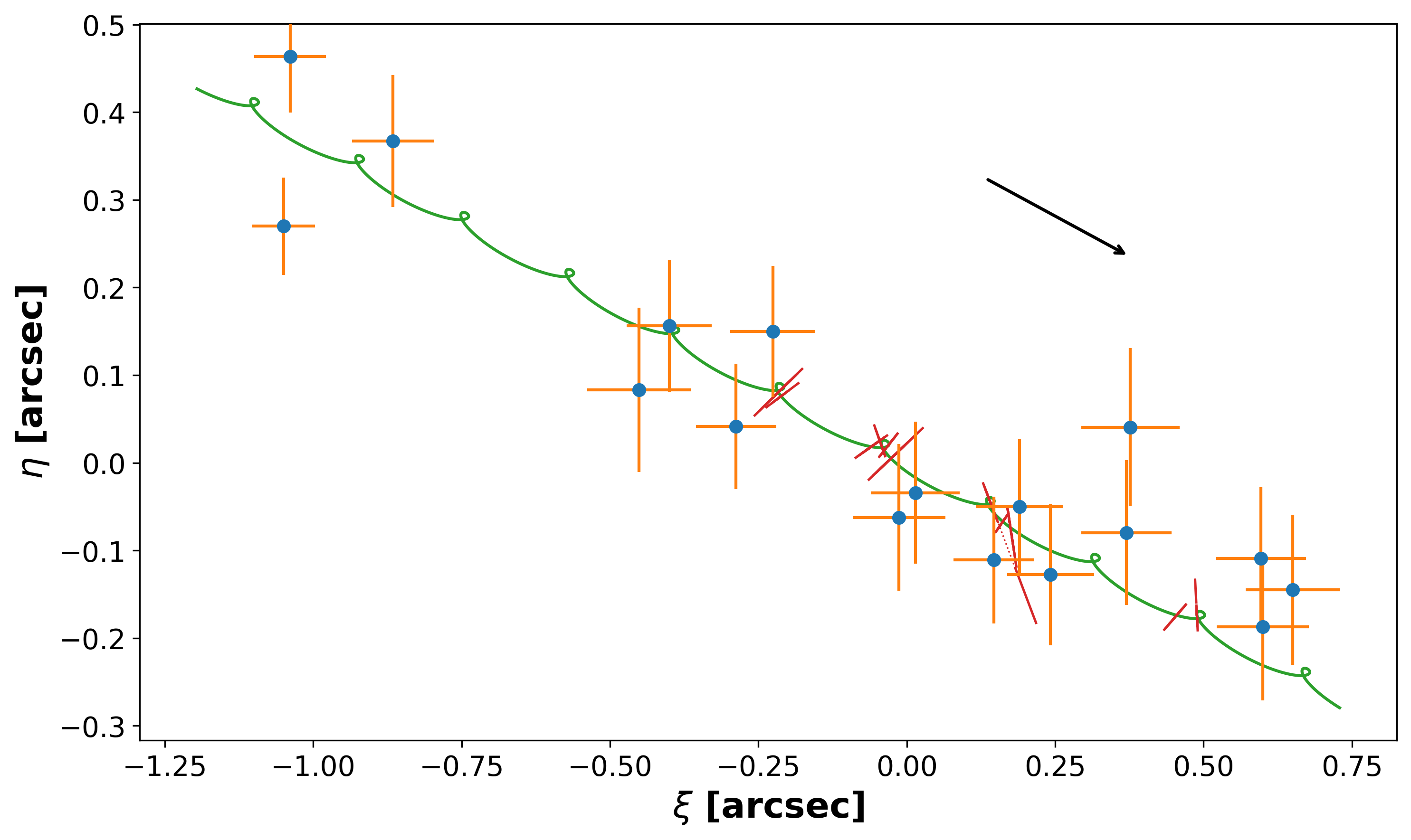}
    \caption{Motion of 2MASS~J14460061$+$0024519. The blue points are the unWISE positions with errors in orange over 10 years. The green line is the predicted motion from our derived astrometric solution. The red lines are the \gaia along-scan positions, with errors for each of the, nominally, nine individual CCD chips. The black arrow indicates the direction of the proper motion.}
    \label{fig:J1633}
\end{figure}

Figure~\ref{fig:J1633} shows the astrometric solution for the L6 dwarf 2MASS~J14460061$+$0024519. This object was observed in 11 \gaia\ transits included in the DR4 Epoch Astrometry but did not converge to a five-parameter solution that satisfied the \gdrfour inclusion criteria. Combining the unWISE observations with the \gaia\ Epoch Astrometry data yields a parallax of $42.8 \pm 1.7\,\mathrm{mas}$, consistent with the published value of $40.3 \pm 1.2\,\mathrm{mas}$ \citep{2026ApJ...999...24V}.

\subsection {Combining observations across source\_ids}

 The \gdrfour cross match algorithm performs robustly for the vast majority of nominal stellar sources, providing highly accurate association of objects across transits \citep[see][]{2021A&A...649A..10T, 2026dr4reptE...3C,DR4-DPACP-234}.  With the introduction of epoch data in \gdrfour, the astronomical community now has the tools to independently inspect and evaluate complex systems and fields. In particular, very faint, highly red sources possessing significant proper motions represent challenging non-standard cases where epoch-level analysis yields valuable insights into source multiplicity and/or motion.

\begin{figure}
    \centering
    \includegraphics[width=.8\linewidth]{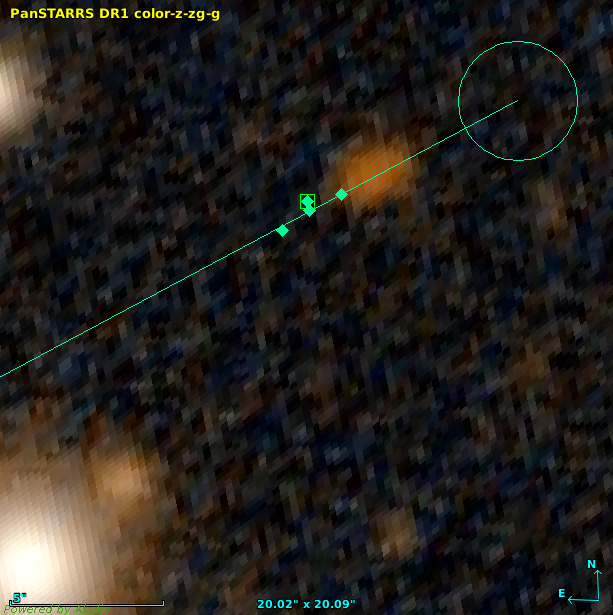}
    \caption{Pan-STARRS $z$ and $g$ colour image of a $20\times20~{\rm arcsec}^2$ region centred on 2MASS J00470038+6803543 (north is up; east is to the left). The circle marks the SIMBAD position, while the line indicates the published proper-motion vector. The filled rhombi show the positions of the four \linktogspar{source_id} entries in the \linktoallsourceastrometrytable\ table, while the one in a square is the entry in the \linktogstable table.}
    \label{fig:J0047}
\end{figure}

As a representative example of these complex objects, Fig.~\ref{fig:J0047} shows a Pan-STARRS colour image of a $20\times20~{\rm arcsec}^2$ region centred on the L7pec object 2MASS~J00470038+6803543, with nearby entries from the \linktoallsourceastrometrytable\ table over-plotted. This detailed epoch-level resolution reveals that the \gdrfour\ transit observations for this extreme brown dwarf are distributed across four distinct \linktogspar{source_id} entries.  Table~\ref{tab:J0047} summarises these corresponding source identifiers alongside the total number of matched transits and the temporal baseline covered by each entry, demonstrating the capacity of \gdrfour\ epoch data to disentangle complex multi-transit astrometric histories.

\begin{table}
\caption{\gaia transit information for the four \linktogspar{source_id} 
entries in the \linktoallsourceastrometrytable\ table within 2\,$\arcsec$ of 2MASS\,J00470038+6803543. }
\label{tab:J0047}
\centering
\begin{tabular}{lcccc}
\hline\hline
~~~source\_id & Q &  M  & W & Obs range \\
\hline
529737834619080704 & 5 & 2 & 1    & 2015.01 -- 2015.01 \\ 
529737834619080576 & 0 & 7 & 62   & 2015.27 -- 2017.15  \\ 
529737834619080448 & 4 & 4 & 448  & 2017.62 -- 2019.04 \\
529737834619080320 & 5 & 5 & 1536 & 2019.30 -- 2019.64 \\
\hline
\end{tabular}
\tablefoot{Parameters Q = \linktoallsourceastrometrypar{quality_flag}, M =  \linktoallsourceastrometrypar{matched_transits}, W =  \linktoallsourceastrometrypar{which_matched_semesters}.}
\end{table}

Of the four \linktoallsourceastrometrytable\ entries, only \linktogspar{source_id}~529737834619080576 is included in the 
\linktogstable\ table, where it is assigned a two-parameter astrometric solution. The reasons for excluding the 
remaining three sources are indicated by the \linktoallsourceastrometrypar{quality_flag}\ (Q) in Table~\ref{tab:J0047}. 
For this bitwise  indicator, a value of four corresponds to $\linktoallsourceastrometrypar{astrometric_matched_transits} < 5$, 
whereas a value of five indicates that the semi-major axis of the position error ellipse exceeds $100\,\mathrm{mas}$.  To compute the astrometric solution for a single target using epoch data from different \linktogspar{source_id}s, all epoch data must be referenced to the same point (\linktoepochastrometrypar{ra0},\linktoepochastrometrypar{dec0}), the reference position of the primary \linktogspar{source_id} as described in Appendix D of \cite{LL:GAIA-C3-TN-LU-LL-061-08}.

Table~\ref{tab:J0047Solutions} enables comparison of the solutions obtained using three different data sets: (1) the \gaia\ transits associated with this \linktogspar{source_id} only, (2) the \gaia\ transits associated with all four \linktogspar{source_id} entries, and (3) the combined \gaia\ and unWISE observations. There are two literature values for the parallax of this object \citep{2016ApJ...833...96L,2017AJ....154..147D}, and the weighted mean of these estimates is $81.92 \pm 1.31$, which is within the errors equivalent to the values obtained here.  

The \ldrnopi\ targets with spectral types later than L0 lacking parallax  measurements were cross-matched against the \linktoallsourceastrometrytable\ table  using a $2\arcsec$ matching radius to identify candidate detections. These candidates were visually inspected using available optical and near-infrared sky surveys,  specifically Pan-STARRS to its southern limit and VISTA surveys across the remainder of the sky. When no secondary astronomical sources were resolved within the matching radius, the extra detections were evaluated for inclusion in the astrometric solution. The \linktoallsourceastrometrypar{which_matched_semesters} parameter listed in Table~\ref{tab:J0047} further guides this assessment, as split observations naturally fall into consecutive observing epochs. For example, following the order in Table~\ref{tab:J0047}, the four entries were respectively observed during semester 1, semesters 2--6, 7--9, and 10--11, respectively, and W is the bitwise value that represents those semesters. Combining observations across distinct \linktogspar{source_id} entries reduced the nominal parallax errors for all of the \ldrmultiid\ with split source\_ids in the targets lacking \gdrfour\ parallaxes.

\begin{table}
\caption{Parameters of 2MASS J00470038+6803543 derived using (1) transits of 529737834619080576, (2) transits of all four \linktogspar{source_id} entries, and (3)  combined \gaia\ and unWISE data.}
\label{tab:J0047Solutions}
\centering
\begin{tabular}{lccc}
\hline\hline
\shortstack{Data\\set} &
\shortstack{$\varpi$\\($\mathrm{mas}$)} &
\shortstack{$\mu_{\alpha}\cos\delta$\\($\mathrm{mas}\,\mathrm{yr}^{-1}$)} &
\shortstack{$\mu_{\delta}$\\($\mathrm{mas}\,\mathrm{yr}^{-1}$)} \\
\hline
1 & 40 $\pm$ 45 & 383.6 $\pm$ 5.2 & -195.1 $\pm$ 4.3 \\
2 & 83.2 $\pm$ 4.7 & 383.0 $\pm$ 2.1  &  -198.4 $\pm$ 1.7 \\
3 & 76.9 $\pm$ 2.9 & 386.9 $\pm$ 1.0 & -200.3 $\pm$ 1.1 \\
\hline
\end{tabular}
\end{table} 

In the accompanying online table, we report the astrometric parameters 
derived for all \ldrnopi\ objects using combined unWISE and \gdrfour\ epoch astrometry. Solutions were deemed reliable when the reduced $\chi^2 < 5$, the parallax $\varpi > 10\,\mathrm{mas}$, and the parallax uncertainty $\sigma_{\varpi} < 10\,\mathrm{mas}$. The number of \textit{Gaia} transits per object ranges from 5 to 110. Parallax uncertainties span $1.1$ to $9.6\,\mathrm{mas}$, median $3.5\,\mathrm{mas}$; while proper-motion  uncertainties range from $0.6$ to $13.4\,\mathrm{mas\,yr^{-1}}$, median $2.1\,\mathrm{mas\,yr^{-1}}$. For 19 objects with literature parallaxes, the reduced $\chi^2$ of the differences and the median residual values relative to the total uncertainties indicate that our derived values are consistent with the published values.

\begin{figure}
    \centering
    \includegraphics[width=\linewidth]{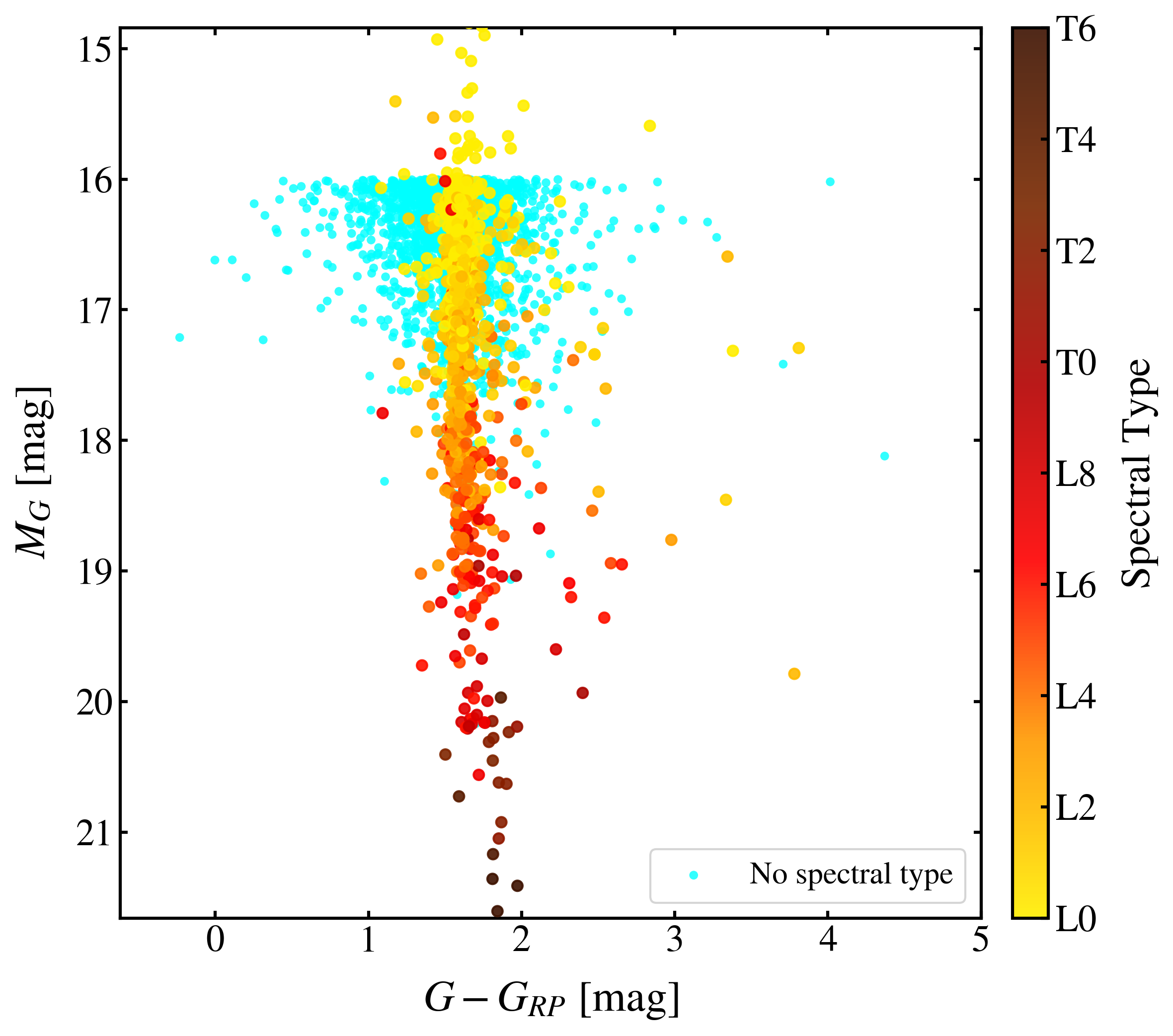}
    \includegraphics[width=\linewidth]{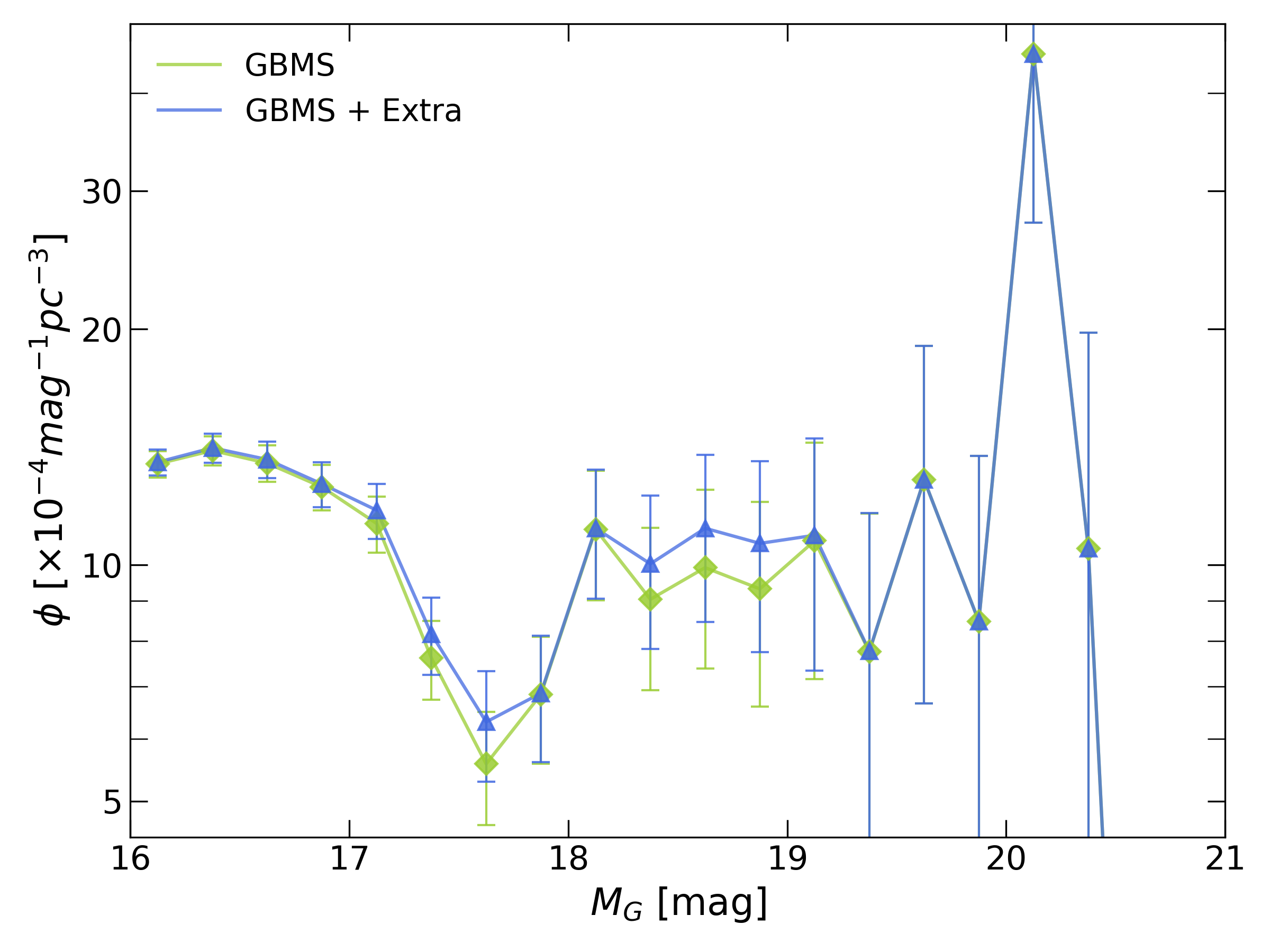}
    \caption{\textit{Top:} CAMD of the abridged and extra samples, colour-coded by spectroscopically confirmed GUCDS spectral types. Spectral types are assigned  numerical values, where $\mathrm{L0} = 70$, $\mathrm{T0} \equiv 80$, and $\mathrm{T6} = 86$. The cyan symbols are objects without spectroscopically derived spectral types.
    \textit{Bottom:} Luminosity function of the abridged sample compared to that of the combined abridged and extra sample.}
    \label{fig:ldwarfs}
\end{figure}

\subsection{Analysis of the stellar--substellar region}
The upper panel of Fig.~\ref{fig:ldwarfs} shows the Hertzsprung--Russell diagram with the full sample (\ltotal\ entries). We colour-coded the \NGUCDS\ GUCDS objects with spectroscopically confirmed spectral types. The yellow/red objects with  $M_G < 16$\,mag  are probably young or misclassified objects. The broad distribution of unclassified objects at $M_G = 16$--17\,mag is likely dominated by M dwarfs that have been scattered into this region by uncertainties in their photometry and distance estimates. This contamination decreases towards $M_G = 17$--17.5\,mag because the surveyed volume declines rapidly, and therefore the inferred distances have smaller relative errors, and the number of objects decreases. We individually inspected all objects lying more than 2$\sigma$ from the median colour at a given absolute magnitude, and removed those that were blended with background stars or galaxies, mismatches of the GUCDS to the \gdrfour or probable misclassified objects in the GUCDS.  

Both contamination and incompleteness in this region may contribute to the structure observed in the LF (Sect.~\ref{sec:lum_func}). In particular, we wish to ensure that the dip at $M_G \approx 17.6$\,mag --  where the transition between stellar and substellar objects is located \citep{EDR3-DPACP-81, 2024ARA&A..62..593H} -- is not due to observational biases. As shown in the lower panel of Fig.~\ref{fig:ldwarfs}, including the additional objects, thereby increasing the nominal completeness of the sample, increases only slightly the number of objects in the trough of the dip and increases the numbers of objects in fainter bins. This behaviour suggests that the feature is unlikely to arise from sample incompleteness.

The physical origin of this feature is likely related to the transition across the hydrogen-burning limit. For stellar objects, there is an approximately monotonic mass--luminosity relation, whereas a small decrease in mass below the hydrogen-burning threshold leads to a rapid reduction in the energy generated by nuclear fusion and a substantial decrease in luminosity \citep{1998A&A...337..403B, 2000ApJ...542..464C}. 
M dwarfs above this limit remain invariant on the main sequence for timescales comparable to the age of the Galaxy, leading to a distribution that follows the underlying formation function. In contrast, brown dwarfs continuously cool and fade after formation \citep{1997ApJ...491..856B, 2003PASP..115..763C}, reducing their number at a given luminosity to form a drop. At lower luminosities, progressively more massive brown dwarfs cool, but at some point their evolution slows, increasing the number counts in lower bins and reflecting the combined formation and evolution rate.

The observed dip and subsequent rise therefore reflect the combined effects of the initial mass function and the cooling and evolutionary timescales of substellar objects. There are also atmospheric effects due to the condensation of dust and the formation of molecules that move the optical radiation into the infrared \citep[][]{1996A&A...308L..29T, 2001ApJ...556..357A, 2008ApJ...689.1327S}.  A complete numerical simulation combining birth rates, atmospheric opacity effects, and substellar evolution \citep[][]{2004ApJ...614L..73B, 2005ApJ...625..385A} is required for full evaluation, which is beyond the scope of this paper.

\section{Conclusions}\label{sec:conclusions}

In this work we have presented the GBMS catalogue, available as the \linktogbmstable table in the \gaia archive. It contains \gdr{4} non-WD sources from the \linktogstable table with absolute magnitudes fainter than 9.5~mag. We inferred distance posterior distributions, and we used their median values to calculate the absolute magnitudes. The full catalogue contains approximately 89 million sources with very different data qualities. We examined various quality diagnostics and defined an abridged version of the catalogue with approximately 38 million sources. We defined this abridged version as the higher-quality subset of the full catalogue. It forms the basis of the subsequent study of the bottom of the main sequence. We derived or inferred a number of complementary quantities, from distance posterior summaries to Galactic orbital parameters or memberships to known stellar groups. We also derived the underlying selection function of the catalogue and produced a catalogue of candidate multiple systems.

We presented LFs for the abridged version of the catalogue in terms of $M_G$ and of \teff (not corrected for the partial availability of estimates). There is good agreement between our estimates and the GCNS LF, with a small excess at intermediate magnitudes and signs of incompleteness at the bright end when no limiting distance is applied. We also derived approximate LFs for three nearby young stellar groups with several thousand members in the catalogue (Ursa Major corona, Octans-Near association, and Crius 203). 

We constructed a high-resolution residual CAMD of the lower main sequence using a sample of 1,215,826 nearby stars. 
The resulting residual CAMD clearly recovers the Jao gap together with the surrounding fine structures previously identified by \citet{2020AJ....160..102J}.
We investigated the distribution of chromospheric activity using 150,208 \gaia\ DR4 measurements of the \ion{Ca}{ii} infrared triplet activity index $R'_{\rm IRT}$.
After correcting for the colour--magnitude dependence of the \gaia\ RVS selection function, we found that chromospheric activity changes systematically across the lower main sequence. The four quartiles of the $R'_{\rm IRT}$ distribution migrate progressively from the more luminous to the less luminous side of the main-sequence ridge. No abrupt discontinuity was observed at the location of the Jao gap, indicating that the transition in chromospheric activity extends over a finite region rather than being confined to the narrow photometric under-density.
Independent \gaia\ DR4 measurements of stellar rotation, rotational modulation amplitudes, and flare activity display the same qualitative behaviour. Faster rotators, stars with larger spot-induced photometric modulation, and stars producing the strongest flares are preferentially located on the less luminous side of the main sequence, where the highest chromospheric activity levels are also found. The remarkable consistency among these four independent magnetic diagnostics strongly indicates that they trace a common underlying evolution of stellar magnetic properties.
Overall, the observational evidence presented in this work indicates that the Jao gap should not be interpreted as the locus of a sudden transition between two distinct magnetic regimes. Instead, it appears to identify the central region of a broader and continuous reorganisation of stellar magnetic properties occurring near the transition to complete convection. 

By studying the potential companions of the sources in the abridged catalogue, we found \nbinary binary candidates
and \nhigher
higher-order multiples within 500\,pc with probabilities of being chance alignments lower than 0.1 (available in the \linktomultiplestable table). The estimated fraction of wide binaries (3.2\%, 8.7\%, and 11.5\% for M-type: M0--M9.5\,V stars in the 500\,pc, 100\,pc, and 25\,pc samples, respectively) is overall higher than that found in the literature for smaller samples of nearby objects. This higher fraction is likely caused by a combination of factors such as the contamination from background sources and unresolved multiples, whereas incompleteness would cause an underestimation of the wide binary fraction for the 500\,pc sample.

 We also found that the kinematical ages of a subsample of the catalogue with full velocity information are compatible at the 1$\sigma$ level with an average age constant as a function of \teff in the 3000--3600\,K range, although there is a weak signal suggesting a minimum at $\approx 3300$~K. The analysis of the chemodynamical properties of our catalogue showed two separate populations in the [M/H] versus [$\alpha$/Fe] 2D histogram and a clear correlation ($R^2=0.833$) between radial velocity dispersions and [$\alpha$/Fe] as well as a correlation between the kinematical ages and [$\alpha$/Fe], as expected for the low-$\alpha$ subsample.

Finally, we explored the domain of the main sequence across the stellar-substellar boundary, and we examined the effects of the incompleteness of the GBMS catalogue using literature identifications and spectral types. The very faint, fast-moving objects in this region can lead to complex matching requirements.  The epoch astrometry in the  \linktoallsourceastrometrytable\ table provides the observations to resolve them. We were able to recover \lextra UCDs missing from the abridged GBMS catalogue with spectral types or magnitudes that indicate L0 or later. Of these, we derived new astrometric solutions combining \gaia epoch astrometry and unWISE observations for \ldrnopi. 

\section*{Data availability}

The tables \linktogbmstable (containing the full 89 million dataset), \linktomultiplestable and  \linktoselectionfunctiontable are available through the Gaia archive and its mirrors under Performance verification. The tables \ref{tab:spec_recalculated} and \ref{tab:extra_recovered} are available in electronic form at the CDS via anonymous ftp to cdsarc.u-strasbg.fr  (130.79.128.5) or via http://cdsweb.u-strasbg.fr/cgi-bin/qcat?J/A+A/. 

\begin{acknowledgements}
We thank the anonymous referee for their constructive comments on the manuscript,
Federico Marocco and Aaron Meisner for fruitful discussions on the use of the unWISE observations and Jonathan Gagné for pre-publication access to \texttt{BANYAN~$\Sigma$} stellar groups lists. 
This work has benefited from The UltracoolSheet at http://bit.ly/UltracoolSheet, maintained by Will Best, Trent Dupuy, Michael Liu, Aniket Sanghi, Rob Siverd, and Zhoujian Zhang, and developed from compilations by Dupuy \& Liu (2012), Dupuy \& Kraus (2013), Deacon et al. (2014),  Liu et al. (2016), Best et al. (2018), Best et al. (2021), Sanghi et al. (2023), and Schneider et al. (2023).
This research was partially funded by the Horizon Europe  HORIZON-CL4-2023-SPACE-01-71 {\tt SPACIOUS} project funded under Grant Agreement no. 101135205. In addition to the partial funding, the analysis of the large volumes of data used in this work would not have been possible without the {\tt SPACIOUS} computing facilities.
This work presents results from the European Space Agency (ESA) space mission {\it Gaia}. {\it Gaia} data are being processed by the {\it Gaia} Data Processing and Analysis Consortium (DPAC). Funding for the DPAC is provided by national institutions, in particular the institutions participating in the {\it Gaia} Multilateral Agreement (MLA). The {\it Gaia} mission website is \url{https://www.cosmos.esa.int/gaia}. The {\it Gaia} archive website is \url{https://archives.esac.esa.int/gaia}. The detailed list of acknowledgements for the {\it Gaia} mission and data processing can be found in \citet{DR4-DPACP-297} and at \url{https://gea.esac.esa.int/archive/documentation/GDR4/Miscellaneous/sec_acknowl}. Instructions for how to acknowledge the use of {\it Gaia} data are given at \url{https://www.cosmos.esa.int/web/gaia-users/credits}.
This research has used NASA's Astrophysics Data System, and the VizieR catalogue access tool (CDS, Strasbourg, France).
This publication made extensive use of the online authoring Overleaf platform (\url{https://www.overleaf.com/}).
The data processing and analysis made use of
{\tt TOPCAT} \citep{Taylor2005},
{\tt R} \citep{RManual}, and
{\tt Astropy} \citep{astropy:2013, astropy:2018},
 In case of errors or omissions, please contact the \href{https://www.cosmos.esa.int/web/gaia/gaia-helpdesk}{\gaia\ Helpdesk}.
\end{acknowledgements}

\bibliographystyle{aa}
\bibliography{refs}

\begin{appendix}
\nolinenumbers

\section{Catalogue description}
\label{app:cat}

We included the following columns in the catalogue:

\begin{enumerate}
    \item Geometric distance posterior percentiles (16-th/Lo, 50-th/Med, and 84-th/Hi) calculated as described by \cite{2021AJ....161..147B};
    \item  Absolute magnitude calculated using the median of the geometric distance posterior (\linktogbmspar{mg_r_med_geo});
    \item  Excess flux $C^*$ defined in \cite{DR4-DPACP-281} and the standard deviation of its value for a reference set of sources ($\sigma_{C^*}$);
    \item  Astrometric quality index, $p$, output by the random forest classifier;
    \item  WD GMM probability density at the source location in the CAMDs; 
    \item \gdrthree source IDs obtained from the \linktodrthreeneightable table when there is one match with \linktodrthreeneighpar{probable_match} set to true\footnote{Sources without \gdrthree matches appear with a large negative value due to a problem in the ingestion of the catalogue.};
    \item Radial velocities (and associated uncertainties) adopted in this paper (\gaia and non-\gaia), together with the origin if not from \gdrfour;
    \item Kinegeometric posteriors (distance and transverse velocities) inferred as described in \cite{2023AJ....166..269B}, together with 1$\sigma$ intervals denoted Hi and Lo and posterior correlations (only for sources in the abridged catalogue);
    \item Cartesian Galactocentric coordinates ($X$, $Y$, $Z$) and velocities ($U$, $V$, $W$, just for the sources with radial velocity measurements), as well as tangential velocities, all with 1$\sigma$ intervals (we provide tangential velocities derived from the kinegeometric posteriors only for sources in the abridged version of the catalogue);
    \item Output from \texttt{BANYAN~$\Sigma$} \citep{2018ApJ...856...23G} for the membership analysis to stellar groups;
    \item Galactic orbit parameters inferred as described below;
    \item Boolean flags for quick selection of sources: abridged, clean, inconsistent\_aps (as described in Section \ref{ssec:cat_additionalfilters}), and scan\_angle\_spurious. 
\end{enumerate}

We used the \gdrthree source IDs to retrieve radial velocities from external archives. We added these external radial velocities to the \gdrfour RVs in the catalogue adopting an order of priorities. If a \gaia measurement is available it was preferred over all others. If absent, we searched for and added (if available) measurements from the following surveys in this order: RAVE DR6 \citep{Steinmetz_2020}, APOGEE DR17 \citep{APOGEE}, GALAH DR4 \citep{2025PASA...42...51B}, GES DR5 \citep{2024A&A...684A.148W}, and the value-added catalogue of M-type stars in LAMOST DR5 \cite{2019ApJS..244....8Z}. When several measurements were available in the RAVE survey we kept the one with the highest signal-to-noise ratio. For the APOGEE measurements we adopted the value for which a {\tt radial\_velocity\_error\_combined} was available; if there was more than one, we retained that with the smallest measurement uncertainty (error). For the LAMOST measurements, we included in the catalogue the uncertainty-weighted average of all measurements recommended for use (according to their validity flag). There are 493,807 sources in the full GBMS catalogue with radial velocities (not counting the \texttt{NSS} solutions that were not used in this work), 378,748 from \gaia and 115,059 from external surveys. Most of them correspond to sources in the abridged catalogue, as expected: 346,764 \gaia radial velocities and 108,079 non-\gaia radial velocities. In all cases, the percentage of sources with a radial velocity measurement is well below 1\%.

We internally used but did not publish one hundred samples of the three-dimensional kinegeometric posterior that we combined with radial velocity samples when a measurement was available. We assumed that the radial velocity uncertainties represent standard deviations of a Gaussian distribution and sampled from it. The 100 combined samples of distance, transverse velocity and radial velocity were used to derive Cartesian velocities in the Galactocentric reference frame, $U$, $V$, and $W$. We used $U_{\odot}=9.5$ km~s$^{-1}$ \citep{2018RNAAS...2..210D}, $V_{\odot}=250.7$ km~s$^{-1}$ \citep{2020ApJ...892...39R,2020A&A...636L...5G}, and $W_{\odot}=8.56$ km~s$^{-1}$ \citep{2018RNAAS...2..210D} to correct for the solar motion.

We calculated the Galactic orbits with the \texttt{GravPot} orbit integrator \citep{FernandezTrincado2017} as described in Sect. \ref{ssec:gal-orbs}. We adopted as Sun’s position $R = 8$~kpc and $Z=0$~kpc, and the same solar motion used in the derivation of the U, V, and W velocities. For each source with full six-dimensional phase-space information, we integrated the orbit backwards in time for 1\,Gyr and derived orbital parameters. 

\FloatBarrier

\section{Additional catalogue diagnostics}
\label{app:cat-add-diag}
\begin{figure*}[ht]
  \begin{subfigure}[b]{0.545\textwidth}
    \includegraphics[width=\textwidth]{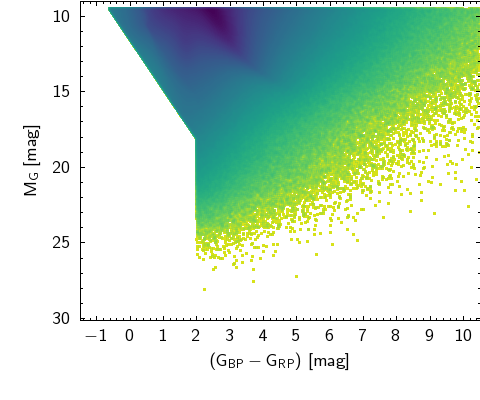}
  \end{subfigure}
  \hskip -1ex
  \begin{subfigure}[b]{0.454\textwidth}
    \includegraphics[width=\textwidth]{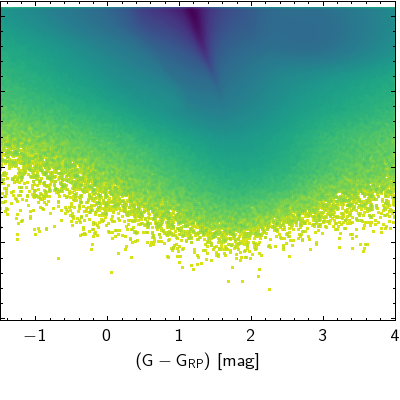}
  \end{subfigure}
  \caption[]{Decadic logarithm of the density of sources in the CAMDs of the full GBMS catalogue.}
  \label{fig:appcat-full-camds}
\end{figure*}

In this section, we include a selection of diagnostic plots needed to assess the quality of the catalogue as a function of the various filters applied. We start with Fig. \ref{fig:appcat-full-camds} which shows the CAMD of the full catalogue for the colour indices $G_{\rm BP}-G_{\rm RP}$ and $G-G_{\rm RP}$. We adjusted the ranges to show the main sequence, but the data show values of the colour indices and absolute magnitudes out of the expected ranges given the \gaia characteristics. 

\begin{figure}[ht]
  \includegraphics[width=0.5\textwidth]{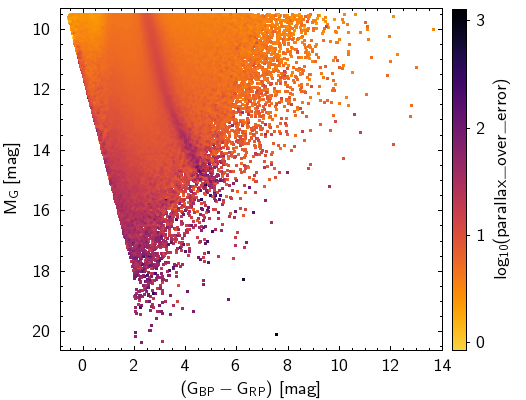}
  \caption[]{$G_{\rm BP}-G_{\rm RP}$ CAMD coloured by the logarithm of the mean parallax S/N ratio for sources in the full catalogue with astrometry from the {\tt SEAPipe} module in the \linktogstable table, identified as those having \linktogspar{astrometry\_origin} equal to gaia\_source\_environment.}
  \label{fig:appcat-seapipe-parallaxSNR}
\end{figure}

In Fig. \ref{fig:appcat-seapipe-parallaxSNR} we show the distribution of sources not included in the abridged catalogue because their astrometry in the \linktogstable table originated from {\tt SEAPipe} (2\% of the full GBMS catalogue) colour-coded by the decadic logarithm of the parallax S/N ratio. The vertical strip at $G_{\rm BP}-G_{\rm RP}\sim 1-2$~mag that extends down to $M_G\approx 20$ cannot be easily removed using the parallax S/N ratio because it is characterised by values in the top third, and typically above 100.

\begin{figure*}[ht]
  \begin{subfigure}[b]{0.545\textwidth}
    \includegraphics[width=\textwidth]{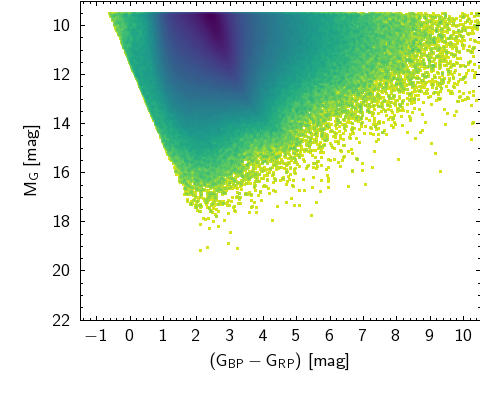}
  \end{subfigure}
 \hskip -1ex
  \begin{subfigure}[b]{0.454\textwidth}
    \includegraphics[width=\textwidth]{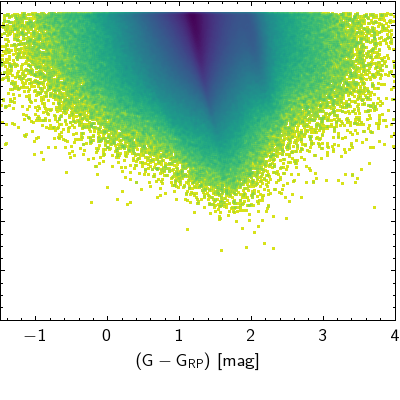}
  \end{subfigure}
  \caption[]{Decadic logarithm of the density in the \gaia CAMDs of sources in the abridged GBMS catalogue with \linktogspar{phot_proc_flag}=000100.}
  \label{fig:appcat-sel-ppf100}
\end{figure*}

\begin{figure}[ht]
  \includegraphics[width=0.45\textwidth]{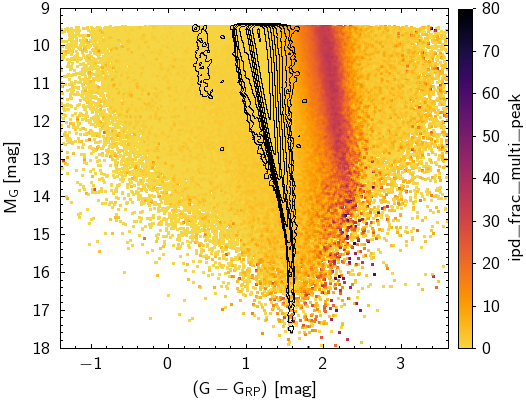}
  \caption[]{$G-G_{\rm RP}$ CAMD of the abridged version of the GBMS catalogue for \linktogspar{phot_proc_flag}=000100 colour-coded by \linktogspar{ipd\_frac\_multi\_peak}. Black contour lines denote the decadic logarithmic density of calibration sources (\linktogspar{phot_proc_flag}=000111) in the abridged GBMS catalogue.}
  \label{fig:appcat-ipd_frac_multi_peak}
\end{figure}

\begin{figure}[ht]
  \includegraphics[width=0.5\textwidth]{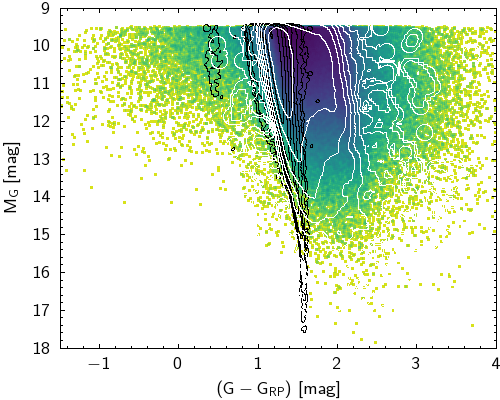}
  \caption[]{$G-G_{\rm RP}$ CAMD of the abridged version of the GBMS catalogue sources that would be removed by a filter defined by  \linktogspar{phot_proc_flag}=000100 and $abs(C^*) > 10\cdot\sigma_{C^*}$. Black contour lines denote the decadic logarithmic density of calibration sources (\linktogspar{phot_proc_flag}=000111) in the abridged GBMS catalogue. These calibration sources were chosen for the exquisite quality of their photometry, and are shown here as a reference of the position of the main sequence. White contour lines on the contrary, denote the decadic logarithmic density of the GCNS sources that would be removed with that filter (the overlap with the distribution of calibration sources indicates that the filter would remove good quality members of the main sequence). The black and white contour lines do not represent the same density levels and are adapted to the range of values for each set.}
  \label{fig:appcat-100-10sigma}
\end{figure}

In Fig. \ref{fig:appcat-sel-ppf100} we show the CAMDs corresponding to sources in the full catalogue with \linktogspar{phot_proc_flag} equal to 000100. They represent sources with nominal photometric processing that do not belong to the categories of primary or calibration sources, and is one of the major contributors to the extreme values of the colour indices visible in the CAMDs of the abridged catalogue. Figure \ref{fig:appcat-ipd_frac_multi_peak} shows the $G-G_{\rm RP}$ CAMD of sources with \linktogspar{phot_proc_flag}=000100, using the value of the \linktogspar{ipd_frac_multi_peak} as colour-code. It shows that the parallel sequence to the right of the main sequence is due to sources with values of \linktogspar{ipd_frac_multi_peak} greater than 20 and thus, probably with nearby companions, be they true physical companions or chance alignments. Finally, Fig. \ref{fig:appcat-100-10sigma} shows the effect of a filter that removes sources with \linktogspar{phot_proc_flag}=000100 and excess fluxes $abs(C^*) > 10\cdot\sigma_{C^*}$ on the GCNS catalogue. 

While for the abridged catalogue, the sources filtered out with this criterion fall mostly outside the fiducial main sequence marked by the calibration sources, when applied to the GCNS, it removes sources predominantly on this fiducial sequence. This undesired removal of nearby main-sequence sources worsens as the value of $n$ is decreased. Therefore, we recommend cautious consideration of this filter where completeness of these nearby sources is important.  

\FloatBarrier

\section{Membership classification}
\label{app:banyan}

We calculated the membership probability of the sources in GBMS using the 2026 version of the \texttt{BANYAN $\Sigma$} membership classification tool, a Bayesian classifier designed to identify candidate members of 8125 young moving groups and associations within 500\,pc. Astrometric details of the 37.9 million objects in the GBMS catalogue, such as position, proper motions, distance estimates from the distance posterior, and associated uncertainties, were provided as input for the classifier. Since only $1.1 \%$ of the sample has radial velocities (RV) and for the sake of consistency, we opted out of using it as input.

For each source, \texttt{BANYAN~$\Sigma$} determined the probability of membership in each of the associations included in the classifier, based on 6D multivariate Gaussian models in Galactic coordinates and velocities for known stars in those associations, and its probability of being a field star, based on a 10-component multivariate Gaussian model of field stars in the Solar neighbourhood. The latest \texttt{BANYAN~$\Sigma$} model accounts for heterogeneous and correlated errors and captures complex association shapes using GMMs. The catalogue column \linktogbmspar{banyan_best_hyp} contains the most probable classification, the abbreviation of the best group it belongs to or `FIELD' otherwise. For sources not with \linktogbmspar{banyan_best_hyp} `FIELD', we include \linktogbmspar{banyan_best_group_prob}, which gives the corresponding membership probability. 

Approximately $\ 2.1 \ \%$ of the GBMS sources, or 0.8 million objects, were classified as potential members of $\sim$ 3900 nearby groups. Of these, $ \sim 1 \ \%$ of the GBMS sources, or 0.4 million objects, have membership probability $\geq \ 90 \%$. 
The largest candidate-member samples are associated with Ursa Major corona ($\sim 24,000$ objects), the Theia 6046 moving group ($\sim 15,000$objects) and the Circinus molecular cloud ($\sim 12,000$ objects). 
\FloatBarrier

\section{Online tables}

Here we describe the two tables that are attached and will be distributed
via and CDS/VizieR that contain the extra sources added for the
faint end of the TBMS.

 \texttt{extra\_recovered}: A 2-column list of faint ($M_G>16$\,mag) additional targets source IDs recovered from the full GBMS catalogue with abridged=False,
in DR4 but not in the GBMS, and in DR3 with five-parameter solutions but in DR4 with only two-parameter solutions.
  
\begin{table}[h]
\centering
\caption{Content of the \texttt{extra\_recovered} table.}
\label{tab:extra_recovered}
\vspace{0.5em}
\begin{tabular}{ll}
\hline\hline
{Column Name} & {Description} \\
\midrule
\texttt{source\_id} & DR3/DR4 Source Identifier \\
\texttt{DATASET\_SOURCE} & Origin classification subset \\
\bottomrule
\end{tabular}
\end{table}

 \texttt{extra\_recalculated}: A 16-column table providing
  multi-epoch astrometric parameters, component parallax fits, proper
  motions, frame selection statistics, and other information.
  
\begin{table}[h]
\centering
\small
\caption{Content of the  \texttt{extra\_recalculated} table.}
\label{tab:spec_recalculated}
\begin{tabular}{ll}
\hline\hline
{Column Name} & {Description} \\
\hline
 \texttt{SOURCE\_ID}          &  Target identifier / Source ID \\
 \texttt{RA}                  &  Right ascension (J2000)                     [deg]    \\
 \texttt{DEC}                 &  Declination (J2000)                         [deg]     \\
 \texttt{PARALLAX}            &  Recalculated weighted parallax              [mas]     \\   
 \texttt{PARALLAX\_ERROR}     &  Parallax uncertainty                        [mas]    \\
 \texttt{PMRA}                &  Proper motion in $\alpha$ ($\mu_\alpha \cos\delta$) [mas yr$^{-1}$]\\
 \texttt{PMRA\_ERROR}         &  Proper motion $\alpha$ uncertainty                [mas yr$^{-1}$]    \\
 \texttt{PMDEC}               &  Proper motion in $\delta$ ($\mu_\delta$)         [mas yr$^{-1}$]           \\
 \texttt{PMDEC\_ERROR}        &  Proper motion $\delta$ uncertainty               [mas yr$^{-1}$]     \\
 \texttt{PHOT\_G\_MEAN\_MAG}  &  \gaia $G$-band mean magnitude                [mag]       \\
 \texttt{CHI2}                &  Astrometric fit chi-squared ($\chi^2$) \\
 \texttt{unWISE\_Epochs\_used}&  Number of unWISE epochs used \\
 \texttt{Gaia\_Epochs\_used}  &  Number of \gaia epochs used \\
 \texttt{SpT\_numeric}        &  Numeric spectral type ($70\equiv\text{L0}, 80\equiv\text{T0}$) \\ 
\hline
\end{tabular}
\end{table}

\end{appendix}

\label{LastPage}
\end{document}